# Study Of D-region Ionospheric Response To Solar Ionization Using Electron Continuity-based Modeling And Very Low Frequency Signal Propagation Analysis

Thesis submitted for the award of the degree of

**Doctor of Philosophy (Science)**

in

**Physics (Theoretical)**

by

**Sayak Chakraborty**

under supervision of

**Dr. Tamal Basak**

to the

UNIVERSITY OF CALCUTTA • ADVANCEMENT OF LEARNING

Department of Physics

University of Calcutta

2026

*To*
*Baba & Maa*

# Abstract

This thesis presents a comprehensive investigation of the Earth's lower ionosphere (D-region) through a unified, physics-based modeling framework developed from first principles. The study begins with the numerical solution of the D-region Electron Continuity Equation (ECE) to simulate electron density ($N_e$) variations under solar flare conditions, where solar X-ray radiation acts as the dominant ionizing source. By incorporating solar zenith angle ($\chi$) effects, the spatial and temporal evolution of $N_e$ is analyzed across different latitudes and seasonal conditions.

A key contribution of this work is the characterization of the lower ionospheric D-region electron density response time delay ($\Delta t$), defined as the time lag between the peak solar X-ray flux and the corresponding peak in $N_e$. The seasonal dependence of $\Delta t$ is examined, revealing the significant role of $\chi$ and slant radiation effects. A large-scale statistical analysis of 455 solar flares demonstrates that, although $\Delta t$ exhibits an inverse relationship with peak X-ray flux ($\phi_{xr,max}$), the dependence is not sharply defined but rather shows a dispersed negative gradient across different latitudes. The model is further extended to incorporate altitude dependence, enabling the investigation of $N_e$ and $\Delta t$ within the D-region altitude range of 60-80 km. A non-monotonic variation of $\Delta t$ with altitude is reported, with a transition near 74-75 km, indicating a critical region governing ionospheric response dynamics.

To examine long-term variability, the effects of Solar Cycle 24 (2008-2019) are studied by incorporating solar EUV radiation, particularly the Lyman-$\alpha$ component, as the dominant ionizing source under quiet solar conditions. The resulting $N_e$ profiles exhibit a distinct dual-peak structure during the solar maximum phase, consistent with the Gnevyshev gap observed in solar activity indices. This feature is also validated using the IRI model, representing the first reported evidence of such behavior in the D-region electron density.

An integrated autonomous modeling framework is subsequently developed by coupling the ECE-based ionospheric model with log-linear extraction of Wait's ionospheric parameters and the LWPC propagation model. This framework enables the simulation of sub-ionospheric VLF signal amplitudes without reliance on observational tuning. The model is validated using multiple solar flare events and VLF propagation paths, demonstrating strong agreement between simulated and observed signal amplitudes.

Finally, the model is extended to quiet-time conditions by incorporating EUV-driven ionization and is successfully applied to multi-station VLF observational data from the Indian Centre for Space Physics (ICSP). The framework effectively reproduces diurnal variations, seasonal trends, and geographical asymmetries in VLF signal behavior.

Overall, this thesis establishes a robust and autonomous modeling approach for studying D-region ionospheric dynamics and their impact on VLF radio wave propagation, providing new insights into both short-term disturbances and long-term solar cycle effects.

# Acknowledgment

> *“A dream is not that which you see while sleeping; it is something that does not let you sleep.”*
> — Dr. A. P. J. Abdul Kalam

It had long been a dream of mine to pursue a Ph.D., even before I fully understood what it truly meant. Today, as I submit this thesis, I realize that the dream which once kept me awake has reached a meaningful milestone, marking the culmination of years of learning, perseverance, and growth.

My father, a retired Assistant Teacher of Masat High School (H.S.), has been my first source of inspiration. Since childhood, I often saw his qualifications written as *“M.Sc. (Mathematics), B.Sc. (Physics Honours), B.Ed.”* and wondered what they meant. As I grew older and began to understand, I once asked him whether that was the highest qualification one could achieve. He smiled and said that a Ph.D. would be even higher, and that one could use “Dr.” before their name. That moment quietly shaped my aspirations. Today, while I have taken a step forward in my academic journey, my father will always remain my greatest inspiration.

I express my deepest gratitude to my mother, who has quietly shaped every step of my journey. Her strength, discipline, and unwavering support ensured that I remained committed to my studies and values. Her silent sacrifices have been as significant as any formal guidance I have received.

I cannot thank my parents enough. They are the foundation of everything I have achieved. I truly believe that parents are the earthly manifestation of God - for God cannot be everywhere, so He created parents. Their unconditional trust has been my greatest strength.

I express my heartfelt gratitude to my supervisor, **Dr. Tamal Basak**, who has been much more than a research guide. Since my Master’s days, he has supported me like an elder brother. Beyond academics, he has always been approachable, understanding, and encouraging, helping me discover my true potential in research. I also sincerely thank his wife, **Dr. Rakhi Paul**, my collaborator, for her guidance, cooperation, and constant encouragement.

I gratefully acknowledge the financial support provided by the Department of Science and Technology (DST), Government of India, under the INSPIRE Fellowship scheme (Fellowship Registration Number: IF200266). This support has been instrumental in carrying out the present research work.

I record my sincere thanks to the Honorable Director of ICSP, **Prof. Sandip Kumar Chakrabarti**, who also happens to be the Ph.D. supervisor of my own supervisor, thus connecting us through the same *Guru-Shishya Parampara*. I have rarely encountered a person of such vast knowledge and vision. It has been my privilege to work under his leadership. I am deeply grateful for the many things I learned from him ranging from the historical foundations of astrophysics to the art of scientific communication. I am also honoured to have received the award for *Best Student Promoter of the Museum of Astronomy and Space Science*, an initiative established under his leadership.

I extend my sincere thanks to **Dr. Sourav Palit**, faculty member of ICSP and a collaborator in my research work. I am deeply grateful to him for introducing me to the role of solar Extreme Ultraviolet (EUV) radiation in D-region ionospheric modeling, which became a crucial component of this study.

I also express my gratitude to the other esteemed faculty members of ICSP, **Dr. Devendra Bisht**, **Dr. Prantik Nandi**, and **Dr. Sovon Saha**, for their support and guidance.

My sincere gratitude extends to my Ph.D. colleagues **Mr. Taraknath Bera**, **Mr. Mohit Singh Bisht**, **Mr. Kuldeep Belwal**, **Ms. Shraddha Biswas**, and my seniors **Dr. Rupnath Sikder**, **Dr. Sujay Nath**, **Dr. Abhrajeet Bhattacharya**, **Dr. Riya Bhowmick**, and **Dr. Soujan Ghosh** for their valuable discussions, suggestions, and companionship. I especially thank **Mr. Taraknath Bera** for his friendship and for the many insightful and memorable exchanges we shared.

I also extend my sincere thanks to the Master's project students of my supervisor, **Mr. Kumar Aryan**, **Mr. Subham Mukherjee**, **Ms. Semontee Deb**, and **Mr. Anish Paul**, for their enthusiasm and contributions during my Ph.D. tenure.

I am grateful to **Mr. Debasish Bhowmick**, Engineer at ICSP, for his valuable discussions on VLF receiving systems and experimental setups. I also thank all staff members of ICSP-**Mr. Rajkumar Maity**, **Mr. Jyotishman Moitra**, **Mr. Hridoy Roy**, **Mr. Uttam Sardar**, **Mr. Bibhash Bhandari**, **Mr. Raghunath Paul**, **Mr. Vinod Singh**, **Mr. Kamalakanta Middya**, **Mr. Joydeb Shee**, and others for their support and for the many memorable interactions.

I gratefully acknowledge the data sources and tools that made this research possible. These include X-ray flux data from the GOES (Geostationary Operational Environmental Satellite) mission of NOAA, Extreme Ultraviolet (EUV) data from SOHO-SEM (Solar and Heliospheric Observatory Solar EUV Monitor), and sunspot number data obtained from NASA and the World Data Center-SILSO (Royal Observatory of Belgium). I also acknowledge the developers of the Long Wavelength Propagation Capability (LWPC) code, originally developed by the U.S. Navy, which was used extensively for VLF signal propagation simulations in this work. These resources were fundamental to the analyses presented in this thesis.

My heartfelt gratitude goes to all my teachers, from school to university, who have shaped my understanding and inspired my curiosity.

A very special note of love and appreciation for my grandmother, who may not fully understand the technical nature of my work, but proudly believes that her grandson has done something remarkable in the field of “Space”. Her genuine affection and blessings have always been precious to me.

I express my deepest gratitude to my wife, **Mrs. Soumili Chakraborty**, who has been my constant source of emotional support. During the uncertain period of the COVID-19 pandemic, when academic opportunities were disrupted, I faced a phase of uncertainty after completing my M.Sc. She stood firmly by my side and encouraged me to pursue my academic aspirations. Her patience, encouragement, and unwavering belief have been invaluable throughout this journey.

Finally, I thank all my friends, relatives, and well-wishers whose encouragement and blessings have supported me along the way.

*I remain deeply grateful to all of you.*

# List of Publications

## Publications in Peer-reviewed Journals

## Publications in Conference Proceedings

1. **Chakraborty, S.** and Basak, T., “Modelling of sub-ionospheric VLF signal propagation during a solar flare: an autonomous approach”, *Proceedings of the 6th URSI-Regional Conference in Radio Science 2024*, 2024, https://doi.org/10.46620/URSI_RSRC24/0275WXE4734

## Publications as Book Chapters

1. **Chakraborty, S.** and Basak, T., Brief Review on the Lower Ionosphere and the Effects of Solar Flare Thereon, *Advances in Modern and Applied Sciences: A collection of research reviews on contemporary research (Volume 1)*, Chapter 2: Atmospheric and Space Sciences, pp. 137-145 (Scientific Research Publishing, Inc., ISBN 978-1-64997-437-2). 2022

# Contents

# List of Figures

# List of Tables

# List of Abbreviations

| | |
|---|---|
| AGW | Atmospheric gravity wave |
| AI | artificial intelligence |
| | |
| CCC | Conductivity-controlled coupling |
| CME | Coronal mass ejections |
| | |
| ECE | Electron Continuity Equation |
| EDRTD | electron density response time delay |
| EHF | Extremely High Frequency |
| EIM | Eulerian interpolation method |
| EIWG | Earth-ionosphere waveguide |
| ELF | Extremely Low Frequency |
| EM | Electro-Magnetic |
| EUV | Extreme Ultraviolet |
| | |
| FAC | Field-Aligned Currents |
| | |
| GCP | Great Circle Path |
| GIC | Geomagnetically Induced Currents |
| GMD | Geomagnetic disturbances |
| GNSS | Global Navigation Satellite System |
| GOES | Geostationary Operational Environmental Satellite |
| GPS | Global Positioning Systems |
| | |
| HAARP | High-frequency Active Auroral Research Program |
| HANE | High-altitude nuclear explosions |
| HF | High Frequency |
| | |
| IGRF | International Geomagnetic Reference Field |
| IR | infrared |
| IRI | International Reference Ionosphere |
| | |
| L-$\alpha$ | Solar Lyman-$\alpha$ |
| LAIC | Lithosphere–atmosphere–ionosphere coupling |
| LASP | Laboratory for Atmospheric and Space Physics |
| LEP | lightning-induced electron precipitation |
| LF | Low Frequency |
| LWPC | Long Wave Propagation Capability |
| | |
| MF | Medium Frequency |
| MHD | Magneto-hydrodynamics |
| ML | machine learning |
| | |
| NASA | National Aeronautics and Space Administration |
| NOAA | National Oceanic and Atmospheric Administration |
| | |
| Rx | Radio signal Receiver |
| | |
| SDO | Solar Dynamics Observatory |
| SEM | Solar EUV Monitor |
| SHF | Super High Frequency |
| SID | sudden ionospheric disturbance |
| SLF | Super Low Frequency |
| SOHO | Solar and Heliospheric Observatory |
| SPN | sunspot number |
| | |
| TEC | Total Electron Content |
| TID | traveling ionospheric disturbances |
| TSI | total solar irradiance |
| Tx | Radio signal Transmitter |
| | |
| UHF | Ultra High Frequency |
| ULF | Ultra Low Frequency |
| UV | Ultraviolet |
| | |
| VHF | Very High Frequency |
| VLF | Very Low Frequency |

# List of Symbols

| | |
|---|---|
| $A_{obs}$ | Observed VLF signal amplitude |
| $A_{sim}$ | Simulated VLF signal amplitude |
| $C$ | Number of ions produced by absorbing unit quantity of solar incoming radiation |
| $d$ | Radio wave propagation distance along TRGCP |
| $DoY$ | Day of year |
| $g$ | Acceleration due to gravity |
| $g'$ | Number of sunspot groups |
| $H$ | Scale height |
| $h$ | Ionospheric altitude |
| $h'$ | D-region Effective reflection height |
| $k_1$ | Photo-ionization rate constant |
| $k_2$ | Photo-recombination rate constant |
| $k'$ | Correction factor accounting for the observer's equipment and observing conditions for sunspot number |
| $k_B$ | Boltzmann Constant |
| $K$ | Photo-chemical equilibrium constant |
| $m$ | Gradient of slope of the linear fitting of the D-region electron density response time delay vs peak X-ray flux curve |
| $m_{avg}$ | Average ionospheric molecular mass |
| $N_e$ | D-region Electron density |
| $N_{e,max}$ | Maximum D-region electron density |
| $P$ | Ionospheric pressure |
| $q$ | Ionization rate |
| $q_{Ne,max}$ | Maximum electron production rate |
| $q_{uv}$ | Rate of ionization due to contribution from solar extreme ultraviolet radiation |
| $q_{xr}$ | Rate of ionization due to contribution from solar X-ray radiation |
| $r_{ionz}$ | Rate of photo-ionization reaction |
| $r_{reco}$ | Rate of photo-recombination reaction |
| $R_s$ | Sunspot number |
| $R_s$ | Monthly mean sunspot number |
| $T$ | Absolute temperature of ionosphere |
| $\alpha$ | Recombination coefficient |
| $\alpha_d$ | Dissociative recombination coefficients |
| $\alpha_{eff}$ | Effective recombination coefficient |
| $\alpha_i$ | Ion-ion recombination coefficients |
| $\beta$ | D-region Sharpness parameter |
| $\chi$ | Solar zenith angle |
| $\Delta t$ | D-region electron density response time delay during solar flare |
| $\Delta t_{rms}$ | Root mean square (RMS) deviation of the D-region electron density response time delay |
| $\Delta_{lat}(\Delta t)$ | Latitudinal difference of the D-region electron density response time delays |
| $\Delta_{lat}(\Delta t)_{rms}$ | Root mean square (RMS) value of the latitudinal difference of the D-region electron density response time delays |
| $\gamma$ | Modal attenuation coefficient |
| $\lambda$ | Negative ion to electron number density ratio |
| $\mu$ | Ionospheric refractive index |
| $\rho$ | Ionospheric density |
| $\phi_{xr}$ | Solar X-ray flux |
| $\phi_{xr,max}$ | Maximum solar X-ray flux |
| $\phi_{uv}$ | Solar extreme ultraviolet flux |
| $\phi_{L\alpha}$ | Solar Lyman-$\alpha$ flux |

# 1. Introduction

The Earth's ionosphere is a highly dynamic region, constantly influenced by solar activity and its associated radiation. Among its various layers, the D-region (approximately 60–80 km altitude) presents unique scientific challenges due to its complex chemistry, sparse direct measurements, and high variability. Yet, it plays a crucial role in radio wave propagation, especially for Low Frequency (LF) and Very Low Frequency (VLF) signals.

This research is motivated by the need to better understand the temporal and spatial characteristics of D-region ionospheric perturbations resulting from diverse solar radiation events, including solar flares, daytime solar radiation, and other space weather phenomena. While the ionosphere's upper layers have been extensively studied using satellite-based and ground-based observations, the D-region remains relatively less explored, particularly in terms of quantitative modeling and high-resolution temporal diagnostics.

Through this thesis, a systematic approach is taken to model the D-region's response using numerical techniques, validated with observational data, primarily VLF radio wave signatures. The aim is to enhance our understanding of the physical processes that govern ionospheric variability during both quiet and disturbed solar conditions. By bridging the gap between theoretical modeling and experimental validation, this study aspires to contribute to space weather forecasting capabilities and to improve the reliability of communication systems dependent on ionospheric propagation.

In this context, VLF radio waves serve as an effective diagnostic tool for remotely sensing the lower ionospheric dynamics. The Indian Centre for Space Physics (ICSP) has established a network of VLF receiving stations at Kolkata and West Midnapore, which continuously record amplitude and phase data from multiple VLF transmitters (eg. VTX, NWC, JJI etc.). The data used in this work are predominantly drawn from this network and serve as the observational foundation for validating the modeled ionospheric responses.

This thesis integrates observational analyses with numerical simulations to examine how the D-region responds to various sources of solar radiation. The broader goal is to improve our understanding of ionospheric variability, develop reliable modeling techniques, and contribute to the space weather research community. The following sections provide a comprehensive overview of the Earth's atmospheric structure, plasma environment, and ionospheric composition, followed by a discussion on the behavior of the ionosphere under both quiet and disturbed solar conditions, the nature of VLF propagation, and the framework adopted for this study.

In what follows, the discussion is about the atmosphere of the Earth, formation and properties of the ionosphere, condition of ionospheric disturbances and their effects on the radio signal propagation.

## 1.1 Atmosphere of the Earth

The Earth's atmosphere is a complex and dynamic layer of gases that envelops the planet, primarily composed of nitrogen (about 78%) and oxygen (about 21%), with trace amounts of other gases such as argon, carbon dioxide, and water vapor. This gaseous envelope formed over billions of years through processes including volcanic outgassing, cometary impacts delivering volatile compounds, and biological activity, which collectively contributed to the composition and structure of the atmosphere. Unlike some other planets in the solar system, Earth retains a stable atmosphere largely due to its optimal mass and gravitational pull, which are sufficient to prevent significant atmospheric escape, as well as the presence of a magnetic field that shields it from the solar wind and cosmic radiation. The atmosphere plays a critical role in sustaining life by regulating surface temperatures through the greenhouse effect, enabling the water cycle, and providing essential gases for respiration. Additionally, the interaction of solar radiation with the upper atmosphere leads to the formation of the ionosphere, a plasma environment where ionized particles influence radio wave propagation and protect the surface from harmful solar and cosmic radiation. This plasma region is vital for modern communication systems and contributes to space weather phenomena that can impact both technological infrastructure and biological systems.

### 1.1.1 Layers of Atmosphere

The Earth's atmosphere is stratified into several distinct layers based on temperature gradients, chemical composition, and physical characteristics. Starting from the surface, the troposphere extends up to approximately 8–15 km altitude, with temperatures decreasing from around 15°C at sea level to about –60°C near the tropopause. This layer contains nearly 75% of the atmosphere's mass and is rich in nitrogen and oxygen, as well as water vapor, making it the primary region for weather phenomena. Above the troposphere lies the stratosphere, extending roughly from 15 km to 50 km, characterized by a temperature increase with altitude due to ozone absorption of Ultraviolet (UV) radiation; temperatures here rise from about –60°C to near 0°C at the stratopause. The ozone layer within the stratosphere plays a crucial role in filtering harmful solar UV radiation. Next is the mesosphere, ranging from 50 km to about 85 km, where temperatures again decrease sharply to as low as –90°C at the mesopause, the coldest part of the atmosphere. This region contains fewer particles and is where most meteors burn upon entering Earth's atmosphere. Above the mesosphere is the thermosphere, extending from roughly 85 km to 600 km or more, characterized by a steep temperature increase that can exceed 1000°C due to absorption of Extreme Ultraviolet (EUV) and X-ray solar radiation. The thermosphere hosts the ionosphere, where solar radiation ionizes atmospheric gases, creating a plasma environment vital for radio communication. Finally, the exosphere forms the outermost layer, beginning near 600 km and gradually fading into space, composed mainly of extremely sparse hydrogen and helium atoms that can escape Earth's gravity. The vertical layering of the atmosphere and its unique chemical and thermal properties are essential for protecting life, enabling climate regulation, and facilitating various atmospheric and space weather processes. A detail understanding of these layers are shown in Table 1.1.

Table 1.1: Summary of Earth's Atmospheric Layers

| **Layer** | **Altitude Range (km)** | **Temperature Range** | **Key Characteristics** |
| --- | --- | --- | --- |
| Troposphere | 0 – 8/15 | Decreases from $\sim 15^\circ C$ to $-60^\circ C$ | Contains $\sim$ 75% of atmospheric mass, composed mainly of $N_2$ and $O_2$, rich in water vapor, weather phenomena occur here. |
| Stratosphere | 15 – 50 | Increases from $-60^\circ C$ to $\sim 0^\circ C$ | Contains ozone layer which absorbs UV radiation, temperature inversion due to ozone heating. |
| Mesosphere | 50 – 85 | Decreases from $\sim 0^\circ C$ to $-90^\circ C$ | Meteors burn here, low particle density, coldest atmospheric layer. |
| Thermosphere | 85 – 600+ | Increases up to $> 1000^\circ C$ | Absorbs extreme UV and X-rays, contains ionosphere plasma, important for radio communication. |
| Exosphere | 600 – 10,000+ | Temperature varies, very sparse gas | Outermost layer, mainly hydrogen and helium atoms, gradual transition to space, particles can escape Earth's gravity. |

### 1.1.2 Hydrostatic Equilibrium Condition

The hydrostatic equilibrium condition is a foundational principle that describes the balance between the gravitational force acting on atmospheric gases and the vertical pressure gradient force. This equilibrium ensures that the atmosphere remains stably stratified and does not collapse under its own weight or dissipate into space. The fundamental equation connecting the pressure $P$ and the density $\rho$ at any height $h$ is,

$$dP = -g\rho dh, \tag{1.1}$$

where, $g$ is the acceleration due to gravity. Also, from the general gas equation we know that,

$$P = nk_BT, \tag{1.2}$$

where $T$ is absolute temperature, $n$ is number of molecules per cc, and $k_B$ is Boltzmann constant with the value $1.38 \times 10^{-23}$ J K$^{-1}$.

Under the hydrostatic equilibrium condition, both upward and downward pressures are same. Thus, from Eqs. (1.1) & (1.2) we have,

$$\frac{dP}{P} = -\frac{g\rho \, dh}{nk_BT} = -\frac{m_{avg}g}{k_BT}dh = -\frac{1}{H}dh, \tag{1.3}$$

where, $m_{avg}$ is the average molecular mass and $H$ $(= \frac{k_BT}{m_{avg}g})$ is referred as ‘Scale Height’(Mitra 1951; Mitra 1952).

Now, let $P_0$ and $T_0$ be the pressure and temperature respectively at the surface of the earth ($h$=0). Then the pressure at any height $h$ is obtained by integrating Eq. (1.3). Thus, integrating we get,

$$P = P_0 \exp(-\frac{m_{avg}g}{k_B} \int_0^h \frac{dh}{T}). \tag{1.4}$$

Now, let $\rho_0$ and $n_0$ be the density and the number of molecules respectively at the surface of the earth ($h$=0), and $\frac{P}{P_0} = \frac{\rho T}{\rho_0 T_0}$, where $\rho$ is the atmospheric density at any height $h$. Then $\rho$ is given by,

$$\rho = \frac{\rho_0 T_0}{T} \exp(-\frac{m_{avg}g}{k_B} \int_0^h \frac{dh}{T}). \tag{1.5}$$

Under isothermal equilibrium conditions, Eqs (1.4) & (1.5) for the $n$th molecule changes to respectively-

$$P_n = P_0 \exp(-\frac{h}{H}) \tag{1.6}$$

and

$$\rho_n = \rho_0 \exp(-\frac{h}{H}). \tag{1.7}$$

These two equations (1.6) & (1.7) suggests that both the atmospheric pressure and density decrease exponentially with increasing altitude. The assumption of hydrostatic equilibrium is valid in most regions of the atmosphere where vertical accelerations are negligible, particularly outside of convective or storm-dominated environments. It forms the basis for the barometric formula and is widely employed in atmospheric modeling, weather prediction, and the interpretation of satellite and radio wave propagation data. Understanding hydrostatic equilibrium is essential for analyzing the vertical distribution of atmospheric parameters, which in turn affects the structure and dynamics of the ionosphere and its interaction with solar and cosmic radiation.

## 1.2 Ionosphere of the Earth

The ionosphere is a region of Earth's upper atmosphere extending approximately from 60 km to more than 1000 km altitude, characterized by the presence of charged particles, ions and free electrons formed primarily due to the ionization of neutral atmospheric constituents by solar radiation (Kelley 2009). This ionization process occurs when high-energy solar photons, such as EUV, UV, and X-rays, collide with atmospheric gases, ejecting electrons and producing plasma. The ionosphere's formation is governed by the balance between ionization and recombination processes, modulated by solar flux, geomagnetic activity, and atmospheric composition (Hargreaves 1992).

The concept of the ionosphere was first proposed independently by Oliver Heaviside and Arthur E. Kennelly in 1902 to explain anomalous radio wave propagation that extended beyond the line of sight (Heaviside 1902; Kennelly 1902). This hypothetical conducting layer, known as the Kennelly-Heaviside layer, was experimentally verified in the 1920s using ionosondes and radio wave reflection experiments. These developments laid the foundation for modern ionospheric physics and radio communication science (Appleton 1927).

The primary constituents of the neutral atmosphere in this region include molecular nitrogen ($N_2$) and oxygen ($O_2$) at lower altitudes, while atomic oxygen ($O$) becomes dominant at higher altitudes. Correspondingly, the main ion species vary with altitude: molecular ions such as $NO^+$ and $O2+$ dominate the lower ionosphere (D and E regions), whereas atomic ions such as $O+$ prevail in the upper ionosphere (F region) (Banks and Kockarts 1973).

### 1.2.1 Formation of Ionosphere

The ionosphere mainly forms when highly energized photons from either sun or from other extra-celestial sources collides with the atoms and molecules of the upper atmosphere, it strips away electron from it. As a result free electron and positively charged ions are formed. Apart from the photo-ionization, photo-recombination processes also takes place simultaneously in this environment. This is a key process that counteracts ionization. It refers to the recombination of a free electron with a positive ion, resulting in the formation of a neutral atom or molecule and the emission of a photon. These two simultaneous processes of ionization and recombination leads to the formation of this partially ionized plasma environment. The interplay between these two mechanisms causes pronounced diurnal and seasonal variations in ionospheric electron density, which in turn influences the behavior of radio wave propagation and the overall structure of the ionospheric layers. Together, photo-ionization and photo-recombination form the foundational processes of ionospheric plasma chemistry and are essential to understanding the dynamic nature of the near-Earth space environment.

Let us take an example of an element A after being photo ionized becomes $\mathrm{A}^+$ as shown below-

$$\mathrm{A} \xrightleftharpoons[\text{Photo-recombination}]{\text{Photo-ionization}} \mathrm{A}^{+} + \mathrm{e}^{-} \tag{1.8}$$

Now, the rate of photo-ionization reaction ($r_{ionz}$) is directly proportional to the intensity of incident radiation ($I$). Whereas, the rate of photo-recombination reaction ($r_{reco}$) is directly proportional to the abundance of $\mathrm{A}^{+}$ ($[\mathrm{A}^{+}]$). Thus,

$$\begin{aligned} r_{\text{ionz}} &\propto I \\ \Rightarrow r_{\text{ionz}} &= k_1 I \end{aligned} \tag{1.9}$$

and,

$$\begin{aligned} r_{\text{reco}} &\propto [\mathrm{A}^{+}] \\ \Rightarrow r_{\text{reco}} &= k_2 [\mathrm{A}^{+}] \end{aligned} \tag{1.10}$$

where $k_1$ and $k_2$ are photo-ionization and photo-recombination rate constants respectively. Now, under photo-chemical equilibrium condition, which is a state in a reversible chemical reaction where the rates of the forward and backward reactions are equal, resulting in no net change in the concentrations of reactants and products over time, $r_{ionz} = r_{reco}$. So from Eqs (1.9) & (1.10) we get,

$$k_1 I = k_2 [\mathrm{A}^{+}]. \tag{1.11}$$

So, the photo-chemical equilibrium constant $K$, which is the ratio of $k_2$ & $k_1$ is given by,

$$K = \frac{I}{[\mathrm{A}^{+}]}. \tag{1.12}$$

This suggests that,

$$[\mathrm{A}^{+}] \propto I, \tag{1.13}$$

which means, in order to maintain the chemical equilibrium condition, the concentration of produced ion is directly proportional to the intensity of incoming radiation. So, as the incident radiation level increases due to any extra celestial reasons, ion and electron density in ionosphere also increases.

Also, from Eq. (1.8), the first order continuity equation for electrons can be expressed as,

$$\frac{dN_e}{dt} = q - \alpha [\mathrm{A}^{+}] N_e, \tag{1.14}$$

where, $N_e$ is the electron number density, $q$ denotes the ionization rate and $\alpha$ denotes the recombination coefficient. In this equation, the left hand side denotes rate of production of electrons, first and second terms of the right hand side denote electron products and loss respectively. Now, for almost all cases $N_e$ depends upon the abundance of $\mathrm{A}^{+}$ ($[\mathrm{A}^{+}]$). Also, $\alpha$ varies upon different types of ion species. So, it can be substituted as effective recombination coefficient ($\alpha_{eff}$) in Eq. (1.14). The $\alpha_{eff}$ is a parameter that quantifies the net rate at which free electrons recombine with positive ions in a plasma environment, such as the ionosphere. It encompasses the combined effects of various recombination processes, including dissociative recombination, ion-ion recombination etc depending on the prevailing atmospheric conditions.

Negative ions are also found in lower parts of the ionosphere. Let number of negative ions ($n_-$) be $\lambda$ times of electron numbers ($n_- = \lambda N_e$). So, $\lambda$ can be defined as the ratio of negative ions to electron number density. In higher altitudes, where number of negative ions are almost negligible in comparison with electron numbers, $\lambda$ becomes nearly zero.

Taking these into account, the Eq. (1.14) can be re-written as,

$$
\begin{aligned}
\frac{d}{dt}(N_e + n_-) &= q - \alpha_{eff}((N_e + n_-)N_e \\
\Rightarrow \frac{d}{dt}(N_e(1 + \lambda)) &= q - \alpha_{eff}((N_e(1 + \lambda))N_e.
\end{aligned} \tag{1.15}
$$

Assuming $\lambda$ to be time independent, Eq. (1.15) can be written as,

$$
\frac{dN_e}{dt} = \frac{q}{1 + \lambda} - \alpha_{eff} N_e^2. \tag{1.16}
$$

This Eq. (1.16) is an approximated form of the Electron Continuity Equation (ECE), which is solved by numerical method in D-region ionospheric condition under different ionospheric conditions in this thesis.

### 1.2.2 Vertical Profile of Ionosphere

Vertically, the ionosphere is stratified into several sub-layers based on the electron density profile and the dominant ionization mechanisms (Fig. 1.1). These include the D-region ($\sim$ 60-80 km), E-region ($\sim$ 80-150 km), and F-region, which is further subdivided into the F1 ($\sim$ 150-250 km) and F2 ($>$ 250 km) layers. There are no sharp boundaries between these layers, in stead the boundaries are highly diffused and also their altitude ranges slightly differed, based on different ionospheric conditions and different geographical locations.

**Chapman's Model of Ionospheric Layer Formation:** In 1931, Sydney Chapman came up with a simple mathematical model to establish the formation of different layers within the ionosphere. There are some basic assumptions, taken to develop this mathematical model, which are, (i) there is just one form of gas in the atmosphere, (ii) the atmosphere is stratified horizontally, (iii) incoming radiation is monochromatic, and (iv) the atmosphere is isothermal [1] (Chapman 1931). The model states that if $I$ amount of incoming radiation hits with zenith angle $\chi$ [2] at an altitude $h$ within the ionosphere, then the rate of absorption of that radiation within cross-section $\Lambda$ is,

$$\frac{dI}{dh} = \Lambda I \rho_0 \sec \chi \exp(-\frac{h}{H}). \tag{1.17}$$

[1] Under isothermal condition the ionospheric scale height is constant

Let, $I_0$ be the intensity of the incoming radiation before entering into the ionosphere (at $h \to \infty$), then by integrating the Eq. (1.17) we get,

$$\begin{aligned} \int_{I}^{I_0} \frac{dI}{I} &= \Lambda I \rho_0 \sec \chi \int_{h}^{\infty} \exp(-\frac{h}{H}) dh \\ \Rightarrow I &= I_0 \exp(-\Lambda I \rho_0 \sec \chi H \exp(-\frac{h}{H}). \end{aligned} \tag{1.18}$$

This equation denotes the absorption of incident radiation at different altitudes of the ionosphere depends upon several factors such as, intensity of incident radiation, zenith angle, atmospheric density etc. Now, the rate of ionization ($q$) can be expressed as,

$$q = C \frac{dI}{dh} \cos \chi, \tag{1.19}$$

where $C$ is the number of ions produced by absorbing unit quantity of $I$ amount of radiation. Now, substituting the value of $I$ in Eq. (1.19) from Eq. (1.18) we get,

$$q = C \Lambda I_0 \rho_0 \exp(-\frac{h}{H} - \Lambda \rho_0 H \sec \chi \exp(-\frac{h}{H}). \tag{1.20}$$

In order to achieve the altitude for maximum ionization, we consider the value of $q$ to be equal to $q_0$ for which $\frac{dq}{dh} = 0$ & $\frac{d^2q}{dh^2} < 0$. Satisfying this condition $q_0$ becomes,

$$q_0 = \frac{C I_0}{H \exp(1)} \cos \chi. \tag{1.21}$$

Substituting $q_0$ and imposing the condition of $\frac{dq}{dh} = 0$ the Eq. (1.20) can be written as,

$$q = q_0 \exp(1 - \zeta - \sec \chi \exp(-\zeta)), \tag{1.22}$$

where $\zeta = \frac{h - h_m}{H}$ for a reference height $h_m$. This Eq. (1.22) is the Chapman's ionization formula (Chapman 1931) that shows formation of different ionospheric layers in different ionospheric altitudes. According to this model, $q$ varies with $\chi$. This means the layers varies daily basis with the position of the source of radiation (mainly the Sun) and seasonally as well. When the Sun is at zenith, Chapman's layer experiences maximum ionization condition. Whereas, the layers those are formed by absorbing only the solar radiation (i.e. D-region), disappeared at night time (at $\chi > 85^\circ$). The Chapman's model lays the foundation of different ionospheric regions which are discussed in details in the next sub-sections.

[2] Zenith angle is the angle at which the incoming radiation is incidence with the zenith

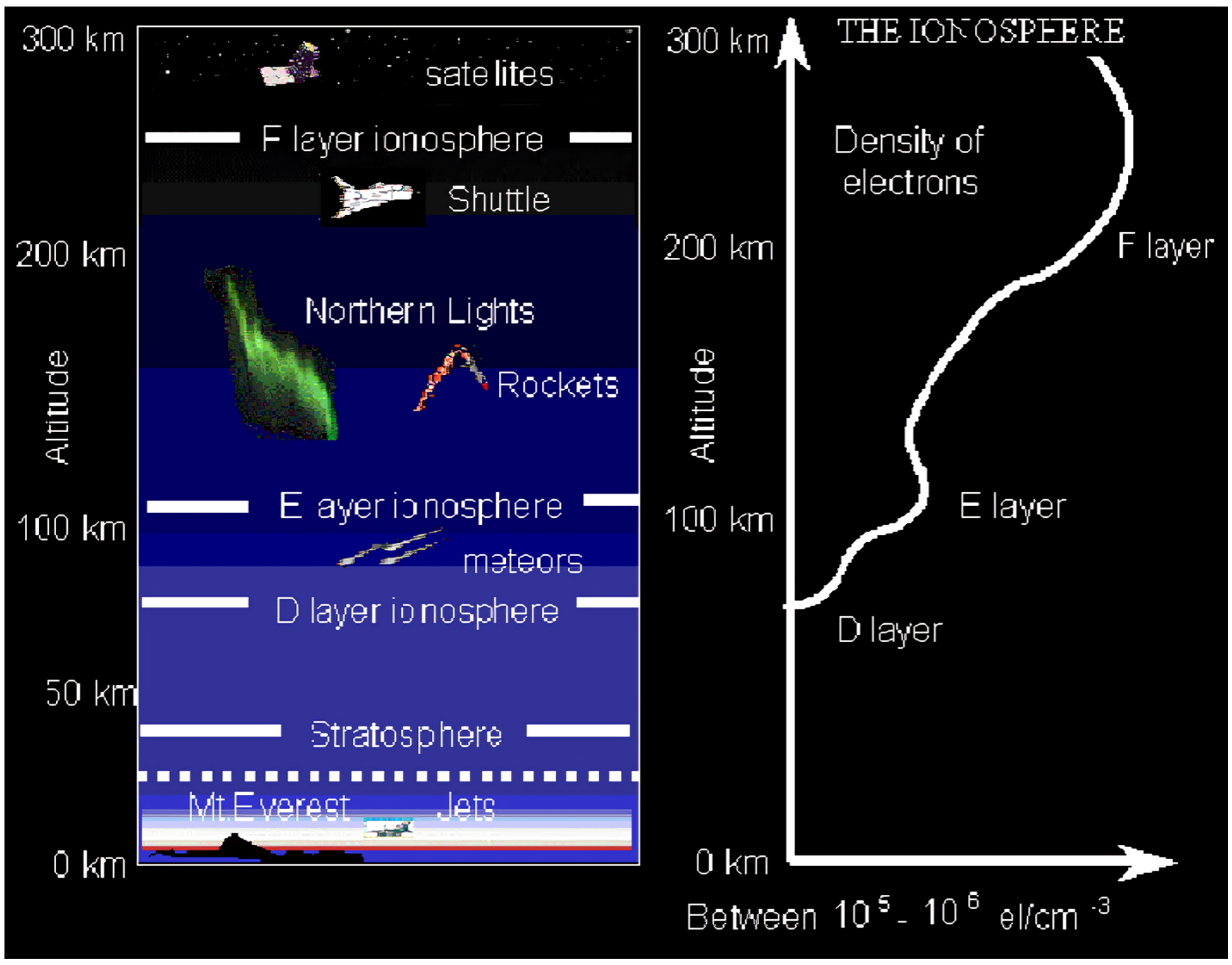

Figure 1.1: Illustration of ionospheric layers with their altitude ($h$) profile and approximate electron density (Bamford 2000).

### 1.2.3 Regions of Ionosphere

As mentioned earlier, the ionosphere is stratified into three main regions (Fig. 1.1), which are D-region, E-region and F-region. Another region, the C-region, exists underneath the D-region (Mitra 1952). The ionization level is so low that it does not influence radio signals or communications, so it is often disregarded as an ionospheric layer. Various regions of the ionosphere have various properties and have differences in the effects on radio communications. There are also differences in the methods of how they are formed and maintained. As a result, it is worth looking more closely at each one individually.

#### D-region

The D-region is the lowest part of the Earth's ionosphere, extending approximately from 60 km to 80 km above the Earth's surface. Unlike higher ionospheric layers (E and F regions), the D-region is notable for its complex ion chemistry and significant role in absorbing and modulating VLF and LF radio waves. This region is heavily influenced by solar radiation, particularly EUV and soft X-ray photons, which initiate a rich array of ionization and recombination processes. Despite being less ionized than upper layers, the D-region's dynamical response to solar activity and its unique ion composition make it a critical area of research in space weather and atmospheric sciences.

**Source of Ionization:** Ionization in the D-region primarily occurs due to the Solar Lyman-$\alpha$ (L-$\alpha$) (wavelength $\sim$ 121.6 nm), EUV, and soft X-ray radiation. During daytime, solar photons interact with neutral atmospheric constituents such as molecular nitrogen ($N_2$), molecular oxygen ($O_2$), and nitric oxide (NO), leading to primary ionization. NO is one of the principal constituents in the upper part of the D-region. It has an ionization potential of 9.25 eV. So, the L-$\alpha$ radiation is primarily responsible for ionizing the upper part of the D-region. The penetration and hence, the ionization by solar radiation at lower altitudes ($\sim$ 60-70 km) is mostly possible for solar radiation of wavelengths between 110-121.6 nm (Nicolet and Aikin 1960). Also, the soft X-rays (wavelength $\sim$ 1-10 nm) are particularly efficient in ionizing $N_2$ and $O_2$ at lower altitudes ($\sim$ 60-70 km), where their penetration is greatest due to lower atmospheric attenuation. Cosmic rays and energetic particle precipitation ( especially during geomagnetic storms or solar proton events) can also contribute to ionization, especially during nighttime or polar events.

**Chemistry:** The ion chemistry of the D-region is highly distinct due to its lower electron density and higher neutral density compared to the E and F regions. The types of ions present here include positive ions such as $N_2^+$ and $O_2^+$ which are formed via direct photo-ionization or charge exchange. $NO^+$ - a stable ion produced through photo-ionization reactions and cluster ions like $H_3O^+(H_2O)_n$, common below $\sim$ 75 km due to higher humidity. An unique feature of the D-region is the abundance of negative ions, which play a key role in recombination processes and influence the electron density profile ($N_e$). $O^-$, $O_2^-$, and $NO_2^-$, which are formed through electron attachment to oxygen or other electronegative molecules. Cluster ions, Such as $CO_3^-(H_2O)_n$ and $NO_3^-(H_2O)_n$, which form under humid conditions and temperatures typical of the lower D-region. These negative ions are especially significant at night or during low solar activity when free electrons recombine rapidly.

The D-region is governed by rapid recombination processes:

**(i) Dissociative recombination:**

$$NO^+ + e^- \longrightarrow N + O$$

**(ii) Ion-ion recombination:**

$$NO^+ + O_2^- \longrightarrow NO + O_2.$$

These reactions significantly reduce electron density, especially at night, and contribute to the high variability of the region. The $\alpha_{eff}$ is often used in modeling these processes, and its value changes with altitude and ion composition (Friedrich and Torkar 2011). The recombination coefficients which are associated with these two types of recombination are often referred as dissociative recombination coefficients ($\alpha_d$) and ion-ion recombination coefficient ($\alpha_{\mathrm{i}}$). $\alpha_{\mathrm{d}}$ is temperature-dependent and more effective at higher altitudes in the D-region where negative ions are less abundant. The $\alpha_{eff}$ in D-region of ionosphere is a combination of these two recombination coefficients. Following Žigman et al. (2007) and Basak and Chakrabarti (2013, etc) $\alpha_{eff}$ in D-region scenario is given by,

$$\alpha_{eff} = \alpha_{\mathrm{d}}(1 - \lambda) + \alpha_{\mathrm{i}}\lambda. \tag{1.23}$$

This signifies When $\lambda = 0$ (i.e., no negative ions present), we recover purely dissociative recombination i.e. $\alpha_{eff} = \alpha_d$. When $\lambda = 1$ (i.e., electron density and negative ion density are same), ion-ion recombination dominates i.e., $\alpha_{eff} = \alpha_i$. At any intermediate values ($0 < \lambda < 1$), the recombination process is a weighted average of the two, depending on how many free electrons are offset by negative ions.

**Diurnal and Seasonal Variability:** Electron densities ($N_e$) in the D-region vary diurnally, driven by solar zenith angle ($\chi$) and radiation flux. During the day, ion production dominates; at night, recombination and attachment processes cause a sharp drop in $N_e$. As a result the D-region almost vanishes during night time. Seasonal changes in solar radiation and atmospheric composition also modulate ion densities and chemistry. As a whole, we may comment about a strong $\chi$ dependency of the D-region ionosphere.

**Importance in Radio Wave Propagation:** The D-region is crucial for VLF and LF radio wave propagation, influencing communication and navigation systems. Solar flares can enhance $N_e$, increasing radio wave absorption and causing phase and amplitude perturbations. These perturbations form the basis of ionospheric monitoring techniques such as VLF remote sensing (Schunk and Nagy 2009; Žigman et al. 2007; Basak and Chakrabarti 2013; Palit et al. 2015; Chakrabarti et al. 2018, etc.). Effects of radio wave propagation through the earth-D-region ionosphere waveguide is discussed in details later in this chapter.

### E-region

The E-region of the ionosphere, situated approximately between 80 and 150 km altitude, plays a critical role in the ionospheric structure and radio communication processes. Historically, it holds a special place in atmospheric science as it was the first ionospheric layer to be discovered, largely through early radio propagation experiments. In 1902, Oliver Heaviside and Arthur E. Kennelly postulated the existence of a conducting atmospheric layer to explain long-distance radio communication. This layer was later confirmed through ionosonde measurements and named the E-region, where ’E’ refers to the presence of electric charge that significantly affects Electro-Magnetic (EM) wave propagation (Davies 1990). Later the layer underneath it was named as per alphabetical orders (i.e. D-region).

**Formation and Characteristics** The E-region is mainly ionized by soft X-rays and EUV radiation from the Sun. These photons possess sufficient energy to ionize molecular nitrogen ($N_2$) and molecular oxygen ($O_2$), the two most abundant neutral species in the middle atmosphere. Peak ionization in the E-region occurs during daytime, with maximum electron densities ranging between $10^{10}$ and $10^{11}$ $m^{-3}$. Electron density decreases rapidly at night due to recombination and lack of solar ionizing radiation (Strobel et al. 1974; Radicella and Leitinger 2001; Vittori et al. 2018, etc.).

**Ionic Composition and Chemistry** The ion composition in the E-region is relatively simpler than that of the D-region. The dominant positive ions are $O_2^+$, $NO^+$, $N_2^+$, $O^+$ (above $\sim$ 120 km) etc. The formation of these ions follows photo-ionization pathways such as:

$$O_2 \xrightarrow{h\nu} O_2^+ + e^-, \tag{1.24}$$

and

$$N_2 \xrightarrow{h\nu} N_2^+ + e^-. \tag{1.25}$$

$O_2^+$ and $NO^+$ dominate at lower E-region altitudes due to higher neutral densities and efficient production. In contrast, atomic oxygen ions ($O^+$) become more abundant toward the upper E-region and transition into the F-region. The dissociative recombination of these molecular ions with electrons is the primary loss mechanism. Recombinations are fast, particularly under night-time conditions, and lead to a sharp decline in electron density after sunset.

Unlike the D-region, the E-region contains very few negative ions due to the higher photo-detachment rates at this altitude. Consequently, ion-ion recombination plays a minor role here.

**Special Features: Sporadic E:** One intriguing phenomenon within the E-region is the sporadic E (Es) layer, which consists of thin, highly ionized layers formed by wind shear mechanisms and metallic ion convergence (Mathews 1998). These layers reflect higher frequency radio waves and vary in altitude, intensity, and persistence. The metallic ions (e.g., $Fe^+$, $Mg^+$, $Ca^+$) originate from meteoric ablation and contribute to transient ionospheric behavior.

### F-region

The F-region is the highest, widest and most significant layer of the ionosphere, extending roughly from 150 km to over 1000 km above Earth's surface. It plays a pivotal role in radio wave propagation, satellite drag, and space weather dynamics. It is the most ionized and is critically important for long-distance High Frequency (HF) radio communication.

The F-region is subdivided into F1 and F2 layers during the day. The F1 layer exists between $\sim$ 150–250 km and disappears after sunset due to recombination. The F2 layer, located above $\sim$ 250 km, remains present throughout the night because of the slow recombination of dominant atomic ions.

Although the E-layer was first inferred by Heaviside and Kennelly in 1902 (Heaviside 1902) and later confirmed by Appleton and Barnett (Appleton 1927), the F-region was characterized shortly thereafter, primarily through ionosonde experiments in the 1920s. Appleton observed a higher reflecting layer above the E-region, initially named the “Appleton layer”, which was later renamed as the F-region (Ratcliffe 1972).

**Ion Chemistry and Composition** The F-region’s chemical environment is influenced by (i) low neutral density, leading to fewer collisions, (ii) strong solar EUV and X-ray irradiation, and (iii) gravitational separation of lighter ions at higher altitudes.

Atomic oxygen ion ($O^+$) is the principal ion in the F2 region. This ion has a low recombination coefficient, making the F-region persist even during night. Molecular ions like $O_2^+$ and $NO^+$ are more common in the F1 region and are produced via direct photo-ionization or charge exchange. Light ions such as $H^+$ and $He^+$ become more prominent above $\sim 600$ km due to their lower mass and the gravitational filtering effect. The $\alpha_{eff}$ in the F-region is much smaller than in the D or E regions. This is because $O^+$ undergoes slow charge exchange before recombining:

$$\mathrm{O^+ + N_2^- \longrightarrow NO^+ + N}, \tag{1.26}$$

$$\mathrm{NO^+ + e^- \longrightarrow N + O}. \tag{1.27}$$

These steps significantly delay electron loss, resulting in a higher nighttime electron density. During daytime, intense solar EUV radiation enhances ion production, raising electron densities. At night, densities drop gradually due to slow recombination, especially in the F2 layer.

**Role in Radio Wave Propagation** The F-region enables long-distance HF communication by reflecting radio waves back to Earth. Its high electron content makes it an essential medium for shortwave broadcasting, aviation, maritime communication, and over-the-horizon radar. However, the F-region is also sensitive to geomagnetic disturbances. Storm-time ionospheric disturbances can cause significant fluctuations in electron content, leading to signal fading, GPS errors, and communication blackouts (Fuller-Rowell and Evans 1987).

## 1.3 Magnetosphere of the Earth

The Earth’s magnetosphere is a region of space shaped and dominated by the planet’s internal magnetic field, which interacts with the solar wind to create a protective cavity in the surrounding interplanetary space. It plays a vital role in shielding the Earth from harmful solar and cosmic particle radiation. The size and shape of the magnetosphere are dynamically controlled by the interaction between the Earth’s intrinsic magnetic field and the solar wind pressure. On the day-side, the magnetopause boundary is typically located around 10–12 Earth radii ($R_e$) from the center of the Earth, while on the nightside, it extends into a long magnetotail that may stretch beyond 200 $R_e$ (Kivelson and Russell 1995). The magnetopause, which forms the boundary between the magnetosphere and the shocked solar wind (magnetosheath), is shaped like a comet, compressed on the sunward side and elongated on the anti-sunward side due to the impinging solar wind. The magnetosphere serves as a crucial barrier against the continuous stream of charged solar wind particles. Without this protective field, solar wind interactions could strip away the Earth's atmosphere over geological timescales, as is believed to have occurred on Mars (Brain et al. 2010). Additionally, charged particles trapped within the magnetosphere contribute to the Van Allen radiation belts, while energetic precipitation into the upper atmosphere leads to the formation of auroras (Evans 1974).

### 1.3.1 Earth's Magnetic Field

The geomagnetic field responsible for the magnetosphere is primarily generated by the geo-dynamo process in the Earth's outer core, where convection of molten iron and nickel in the presence of Earth's rotation produces electric currents, which in turn generate magnetic fields (Glatzmaier and Roberts 1995). This process is governed by the equations of Magneto-hydrodynamics (MHD), which couple Maxwell's equations with fluid dynamics.

Near the Earth's surface, the magnetic field can be approximated using a dipole model with the dipole is positioned at the center of the Earth and it's axes are incline to $12^\circ$ of the Earth's rotation axis. The expression is given by,

$$\vec{B}(r, \theta) = \frac{B_0}{r^3}(2\cos\theta\hat{r} + \sin\theta\hat{\theta}). \tag{1.28}$$

Here, $B_0$ is the equatorial surface magnetic field strength ($\sim 3.12 \times 10^{-5}$ T), r is the radial distance from the Earth's center in Earth radii, and $\theta$ is the magnetic colatitude (i.e. $90^\circ$latitude). For more accurate global representations, models like the International Geomagnetic Reference Field (IGRF) and Tsyganenko models account for both internal and external magnetic sources (Tsyganenko 1995; Alken et al. 2021).

### 1.3.2 The Van Allen Radiation Belts

The Van Allen radiation belts are toroidal zones of energetic charged particles, primarily electrons and protons, trapped by the Earth's geomagnetic field. They are key structures in the near-Earth space environment, influencing satellite operations, astronaut safety, and the broader dynamics of space weather. The belts were first discovered in 1958 through instruments onboard the Explorer 1 satellite, under the leadership of James Van Allen (Van Allen et al. 1958), marking a pivotal milestone in the early space age.

The belts are traditionally divided into two primary regions. The inner belt, located roughly between 1000 and 12000 km in altitude, is composed mainly of high-energy protons. These protons are produced through the decay of secondary neutrons generated when galactic cosmic rays interact with the Earth's upper atmosphere (Singer 1958). The outer belt, extending from approximately 13000 to 60000 km, is dominated by high-energy electrons, which originate from the solar wind and are energized via mechanisms such as radial diffusion, whistler-mode chorus wave interactions, and sub-storm injections (Reeves et al. 2003; Thorne 2010).

The dynamics of particle motion within the belts are governed by three characteristic movements: gyration around magnetic field lines, bounce motion between mirror points in the northern and southern hemispheres, and drift motion longitudinally around the Earth due to gradients and curvature in the geomagnetic field (Roederer and Zhang 2014). These motions define the particle's residence time and contribute to the belts' structured distribution.

The belts are highly dynamic and respond to varying solar and geomagnetic conditions. During geomagnetic storms, the population and energy of trapped particles can increase substantially, leading to the so-called “killer electrons” which pose a severe hazard to satellite electronics (Baker et al. 2004). Conversely, certain solar wind conditions can cause temporary depletion of belt populations, followed by recovery through subsequent particle injections.

Understanding the Van Allen belts is critical for space mission design. Prolonged exposure to enhanced radiation environments can degrade spacecraft subsystems, solar panels, and onboard electronics. Modern satellite missions like National Aeronautics and Space Administration (NASA)'s Van Allen Probes (formerly RBSP) have provided unprecedented insights into the belts' structure, dynamics, and variability, aiding in the development of improved radiation belt models and mitigation strategies (Mauk et al. 2013).

### 1.3.3 Geomagnetic Disturbances

Geomagnetic disturbances (GMD)s are temporary variations in the Earth's magnetic field caused by dynamic interactions between the solar wind and the Earth's magnetosphere. These disturbances result from enhanced coupling of energy, mass, and momentum from the solar wind, particularly during events such as Coronal mass ejections (CME), high-speed solar wind streams and Interplanetary Shocks and Magnetic Clouds, which is often associated with CME (Tsurutani et al. 2006). When these solar phenomena interact with Earth's magnetosphere, they induce currents and magnetic field perturbations, observed globally and at specific geomagnetic latitudes.

GMDs can persist for several hours to days and significantly influence ionospheric currents, radiation belt populations, and ground-level geomagnetic field variations (Gonzalez et al. 1994). These changes can disrupt technological systems such as power grids, satellite operations, radio communications, and navigation systems.

The consequences of geomagnetic disturbances are broad and can affect both natural systems and technological infrastructure such as- (i) magnetosphere–Ionosphere Coupling: Induces Field-Aligned Currents (FAC), enhances auroral activity, and intensifies ionospheric electrojets, (ii) Geomagnetically Induced Currents (GIC): cause voltage spikes in long conductors like power lines and pipelines, leading to transformer damage and pipeline corrosion (Pulkkinen et al. 2012), (iii) Satellite Drag and Radiation Hazards: increased atmospheric density at low Earth orbit enhances drag, while energetic particle injections can damage electronics, (iv) Navigation and Communication Disruptions: HF radio blackouts and Global Positioning Systems (GPS) signal degradation occur due to ionospheric irregularities and scintillations.

To monitor and quantify geomagnetic activity, several standardized indices have been developed. These indices are essential for space weather forecasting, scientific studies and operational risk management.

- **K Index:** It is a quasi-logarithmic local index that quantifies geomagnetic activity at a specific observatory. It measures the maximum fluctuations in the horizontal component of the Earth's magnetic field over a 3-hour interval, reflecting disturbances caused by solar wind and magnetospheric currents (Bartels 1957). The index ranges from 0 (quiet) to 9 (extremely disturbed), with each step representing a higher level of geomagnetic activity.

- **Kp Index:** It is a global index that quantifies planetary geomagnetic activity over 3-hour intervals, based on measurements from mid-latitude magnetometers (Bartels 1957). It is derived by averaging the standardized K indices from a network of mid-latitude geomagnetic observatories distributed around the world. It is also expressed on a quasi-logarithmic scale from 0 (quiet) to 9 (extremely disturbed).

- **Dst Index:** The Dst (Disturbance Storm Time) index represents the average depression in the horizontal component of the geomagnetic field at low latitudes, primarily caused by the ring current during magnetic storms (Sugiura 1964). Negative values (in nT) indicate storm strength. A Dst $< -100$ nT typically marks a major storm.

- **AE index:** It is derived from the difference between the upper and lower envelopes of geomagnetic variations at auroral latitudes. It reflects sub-storm activity and the intensity of auroral electrojets (Davis and Sugiura 1966).

Real-time information about the geomagnetic indices can be obtained from the National Geophysical Data Center (`http://www.ngdc.noaa.gov`).

## 1.4 Sub-ionospheric Radio Wave Propagation

Radio waves are electro-magnetic waves with lowest frequency range, mostly used in communication purpose. Based on frequency bands, radio waves are classified into these 12 major types, which are- Extremely Low Frequency (ELF), Super Low Frequency (SLF), Ultra Low Frequency (ULF), VLF, LF, Medium Frequency (MF), HF, Very High Frequency (VHF), Ultra High Frequency (UHF), Super High Frequency (SHF) and Extremely High Frequency (EHF). Their frequency and wavelength ranges and usability in different communication systems are shown in Table 1.2.

## 1.4.1 Ionospheric Radio Propagation

The ionosphere, with its stratified plasma structure and varying electron densities, plays a critical role in reflecting, refracting, and absorbing radio signals. However, the science behind such behavior of the ionosphere is quiet interesting. A comprehensive theoretical framework for understanding radio wave propagation through the Earth's ionosphere, emphasizing the interaction between electromagnetic waves and the ionized medium is discussed below.

A peculiar and powerful feature of EM radiation lies in its ability to exhibit characteristics of both waves and particles, depending on the context of observation and the spatial scale of interaction. For macroscopic problems such as radio wave propagation in the Earth's atmosphere and ionosphere, this duality simplifies into the wave model and the ray model, both of which provide unique but complementary insights. In ionospheric radio communication, where EM waves travel over long distances by interacting with the atmospheric layers, both models play critical roles. This sub-section explores the wave–ray duality of EM waves, and how each framework helps explain the reflection, refraction, and bending of radio waves in the ionosphere. In the following write-ups we shall explain the ionospheric radio propagation phenomena using ‘Ray Model’

EM radiation, according to classical Maxwellian theory, is a transverse wave comprising mutually perpendicular electric and magnetic field vectors, oscillating in phase and propagating through space at the speed of light ($c$). In the following sections the propagation of EM wave through the Earth-ionosphere waveguide (EIWG) is explained. First we shall begin with the simplified approach of computation in absence of any external magnetic field, which is not the real scenario, later we move into the real scenario i.e., the presence of magnetic field.

### Absence of Magnetic Field:

Movement of a charge in ionosphere means moving inside a electric and magnetic field environment. However, for simplify, the following calculation is shown with the scenario, assuming the Earth's magnetic field to be absent. This theory is known as the ‘Eccles-Larmor Theory’ (Eccles 1912; Larmor 1924).

Let us consider the the ionospheric layers to be horizontally stratified and the ionization density increases with altitude ($h$). Also, for simplicity we assume the wavefronts to be plane and wave plane-polarised. The electrons of each of their masses to be $m_e$ will found themselves at time $t$ in an electric field of fluctuating intensity, which is,

$$E = E_0 \sin \omega t, \tag{1.29}$$

where $E_0$ is the amplitude of $E$ and $p$ is angular frequency of the wave.

Table 1.2: Radio frequency bands with their corresponding wavelength and frequency ranges, common communication uses, and the ionospheric regions from which they may be reflected. Frequency bands which are primarily analyzed in this thesis are highlighted.

| **Frequency Band** | **Frequency Range** | **Wavelength Range** | **Applications** | **Ionospheric Region (if reflected)** |
| --- | --- | --- | --- | --- |
| ELF | 3–30 Hz | 100,000–10,000 km | Submarine communication | Not reflected |
| SLF | 30–300 Hz | 10,000–1,000 km | Submarine communication | Not reflected |
| ULF | 300–3,000 Hz | 1,000–100 km | Geophysical probing, earthquake studies | Not reflected |
| *VLF* | *3–30 kHz* | *100–10 km* | *Submarine communication, navigation beacons* | *D-region* |
| *LF* | *30–300 kHz* | *10–1 km* | *LORAN navigation, AM longwave broadcasts* | *D/E-region* |
| MF | 300 kHz–3 MHz | 1,000–100 m | AM radio broadcasting | D-region (day), E-region (night) |
| HF | 3–30 MHz | 100–10 m | Shortwave broadcasting, amateur radio | E and F-region |
| VHF | 30–300 MHz | 10–1 m | FM radio, VHF TV, aviation | F-region |
| UHF | 300 MHz–3 GHz | 1–0.1 m | Mobile phones, TV, GPS, WiFi | Not reflected (passes through) |
| SHF | 3–30 GHz | 10–1 cm | Satellite communication, radar, microwave links | Not reflected |
| EHF | 30–300 GHz | 1 cm–1 mm | Space research, experimental radar, advanced satellite systems | Not reflected |

Neglecting the force excreted on the electrons due to collisions with other neutral atoms and molecule, we can say the force excreted on a single electron of charge $e$ for being inside the electric field $\vec{E}$ is,

$$\vec{F_e} = e\vec{E}. \tag{1.30}$$

So,

$$m_e \frac{d\vec{v}_e}{dt} = e\vec{E}, \tag{1.31}$$

where $\vec{v_e}$ is the instantaneous velocity of the electron at time $t$. From the Eq. (1.29) & (1.31) assuming all the unit vectors be 1, we can write,

$$\vec{v_e} = -\frac{eE_0}{m_e p} \cos \omega t. \tag{1.32}$$

The convection current ($I_c$), which refers to the flow of electrons in a non-conductive medium (e.g., vacuum or dielectric) due to an applied electric field or movement of the medium itself, for the electron, is given by,

$$I_c = eN_e v_e = -N_e \frac{e^2 E_0}{m_e \omega} \cos \omega t, \tag{1.33}$$

where $N_e$ is in $\mathrm{m}^{-3}$. Now, the displacement current ($I_d$), which accounts the time-varying electric field in regions where no physical charge flow occurs, for the electron, is given by (using Eq. (1.29)),

$$I_d = \epsilon_0 \frac{\partial \vec{E}}{\partial t} = \epsilon_0 E_0 \omega \cos \omega t, \tag{1.34}$$

where the $\epsilon_0$ is the permittivity in free space. Now, using Eqs. (1.33) & (1.34), the total current $I_{tot} = I_c + I_d$ is given by,

$$I_{tot} = E_0 \omega \cos \omega t (\epsilon_0 - \frac{N_e e^2}{m_e \omega^2}) = \epsilon E_0 \omega \cos \omega t. \tag{1.35}$$

As this Eq. (1.35) suggests, the presence of free electrons reduces the permittivity of the ionosphere from $\epsilon_0$ to $\epsilon$, which implies, $\epsilon = (\epsilon_0 - \frac{N_e e^2}{m_e \omega^2})$. Hence, the relative permittivity / dielectric constant $\epsilon_r$ is given by,

$$\epsilon_r = \frac{\epsilon_0}{\epsilon} = 1 - \frac{N_e e^2}{\epsilon_0 m_e \omega^2} = 1 - \frac{\omega_p^2}{\omega^2}. \tag{1.36}$$

Here, $\omega_p$ is refereed as ‘plasma frequency’, which is the natural oscillation frequency of electrons in a plasma when they are displaced from their equilibrium position, assuming immobile ions. It defines a cutoff frequency i.e., radio waves with frequencies below $\omega_p$ cannot propagate through the plasma and are reflected. It is expressed as,

$$\omega_p = \frac{N_e e^2}{\epsilon_0 m_e}. \tag{1.37}$$

In empty space $\epsilon_r = 1$, there the EM waves travels at a phase velocity $c = 3 \times 10^8$ m s$^-1$. So, in ionosphere, with the presence of electrons, with no magnetic field present (permeability is zero),the phase velocity of the EM waves becomes,

$$v_p = \frac{c}{\sqrt{\epsilon_r}} = \frac{c}{\sqrt{1 - \frac{\omega_p^2}{\omega^2}}}. \tag{1.38}$$

This Eq. (1.38) implies, for $\omega > \omega_p$ i.e. the angular frequency of the radio wave is greater than the plasma frequency, then wave propagates (real $v_p$). For $\omega < \omega_p$ wave is evanescent (no propagation). Now, the refractive index of the ionosphere ($\mu$), in presence of free electrons is given by,

$$\mu = \frac{c}{v_p} = \sqrt{1 - \frac{\omega_p^2}{\omega^2}}, \tag{1.39}$$

This Eq. (1.39) suggests that in presence of free electrons, the refractive index of that particular medium is affected. More precisely, $\mu$ decreases with increasing of $\omega_p$ as well as $N_e$. Now, as per Snail's Law (Hecht 2002), $\mu \sin\theta = constant$ for an incident angle $\theta$. This means, as $\mu$ decreases with increasing of $N_e$, $\theta$ increases and the wave bends horizontally and eventually turns back down towards Earth (Fig. 1.2).

Now, let us assume a ray incidences on the imaginary sharp boundary of the ionosphere, which is equally ionized everywhere, and just below which $\mu = 1$, with incident angle $i$ and refracted into the ionosphere with angle $\psi$, then according to Snail's Law,

$$\frac{\sin i}{\sin \psi} = \frac{\mu_\psi}{1}, \tag{1.40}$$

where, $\mu_\psi$ is the refractive index of ionosphere at that point. Let say at $\mu_\psi = \mu_0$ when $\sin\psi = \pi/2$, i.e. the incidence wave is totally reflected back. At that condition, $\mu_o = \sin i$

If $\omega_{p,0}$ is the value of plasma frequency for $\mu_0$, then the expression for $\mu_0$ becomes,

$$\mu_0 = \sqrt{1 - \frac{\omega_{p,0}}{\omega^2}}. \tag{1.41}$$

The presence of frequency term $\omega$ in the expressions of $\mu$ & $\mu_0$ signifies that EM waves different frequencies reflects from different altitude ($h$) levels of the ionosphere, since the $\omega_p$ varies with $h$.

### Presence of Magnetic Field:

Edward Victor Appleton & Douglas R. Hartree were first to describe the refractive index of radio waves propagating in the ionosphere, taking into account electron density, magnetic field, and wave frequency together. Their theory is known as ‘Appleton-Hartree Theory’ (Appleton and Hartree 1932).

Just like previous case, assuming similar scenario for electron, just in presence of a magnetic field $\vec{B_0}$, the equation of motion becomes,

$$m_e \frac{d\vec{v_e}}{dt} = e(\vec{E} + \vec{v_e} \times \vec{B_0}). \tag{1.42}$$

Considering the magnetic field along $z$ direction and solving the equation of motion we end up getting the relative permittivity / dielectric constant in tensor form, which is given by,

$$\epsilon_r = \begin{pmatrix} S & -jD & 0 \\ jD & S & 0 \\ 0 & 0 & P_1 \end{pmatrix}, \tag{1.43}$$

where $j = \sqrt{-1}$ and

$$S = 1 - \frac{\omega_p^2}{\omega^2 - \omega_B^2}, \quad D = \frac{\omega_B \omega_p^2}{\omega(\omega^2 - \omega_B^2)}, \quad P_1 = 1 - \frac{\omega_p^2}{\omega^2}.$$

Here $\omega_B$ is referred as the gyro frequency, which is the frequency at which an electron spirals around the Earth's magnetic field lines due to the Lorentz force. It introduces anisotropy in the medium, i.e., wave behavior depends on the angle between the wave vector and the magnetic field. The refractive index is given by,

$$\mu = \sqrt{1 - \frac{X}{1 - jZ - \frac{Y_T^2}{2(1-X-jZ)} \pm [\frac{Y_t^4}{4(1-X-jZ)^2} + Y_L^2]^{1/2}}}, \tag{1.44}$$

where, the dimensionless complex numbers are:

$X = \omega_p^2/\omega^2$, $Y = \omega_B/\omega$ $Z = f_c/\omega^2$ $Y_L = \omega_B \cos\theta/\omega$ $Y_T = \omega_B \sin\theta/\omega$ where (i)$f_c$ is the effective electron collision frequency, that represents the average rate at which electrons undergo collisions with neutral molecules, ions, or other electrons. It causes absorption of VLF waves and affects the imaginary part of the refractive index, leading to attenuation and (ii) $\theta$ is the angle between the wave propagation direction and ambient magnetic field.

At high radio frequencies, typically above 8 MHz, the influence of electron-neutral collisions on wave propagation becomes minimal. As a result, the refractive index, which is generally complex in lower frequency regimes due to collisional damping, tends to become either entirely real (indicating wave propagation) or purely imaginary (indicating evanescence).

The Appleton–Hartree equation has two important limiting cases that simplify its interpretation. The first is known as the Quasi-Longitudinal (QL) approximation, applicable when the wave vector is nearly aligned with the Earth's magnetic field ($\theta \sim 0^\circ$), resulting in a negligible transverse component of the magnetic influence ($Y_T \sim 0$). The second is the Quasi-Transverse (QT) approximation, relevant when the wave propagates nearly perpendicular to the magnetic field ($\theta \sim 90^\circ$), making the longitudinal component ($Y_L$) negligible.

Under the quasi-longitudinal condition, the Appleton–Hartree expression simplifies to:

$$\mu_L = \sqrt{1 - \frac{X}{1 \pm Y_L}}. \tag{1.45}$$

Here, the positive sign corresponds to the ordinary wave (left-hand circular polarization), while the negative sign represents the extraordinary wave (right-hand circular polarization).

For the quasi-transverse case, the equation reduces further. The refractive index for the ordinary wave becomes:

$$\mu_T = \sqrt{1 - X}. \tag{1.46}$$

Indicating that this wave mode is unaffected by the magnetic field. However, the extraordinary wave remains influenced by the magnetic field, and its refractive index is given by:

$$\mu_T = \sqrt{1 - \frac{X(1 - X)}{1 - X - Y_T^2}}. \tag{1.47}$$

This distinction highlights that while the ordinary mode propagates independently of the geomagnetic field in the QT case, the extraordinary mode remains sensitive to its influence, due to magneto-ionic effects.

Together, these theoretical models enable a detailed interpretation of radio wave behavior across different ionospheric regions and serve as a basis for analyzing experimental observations and developing practical communication systems. The mathematical derivations and physical interpretations presented in this chapter lay the groundwork for subsequent modeling and simulation of ionospheric radio wave propagation in varying geophysical conditions.

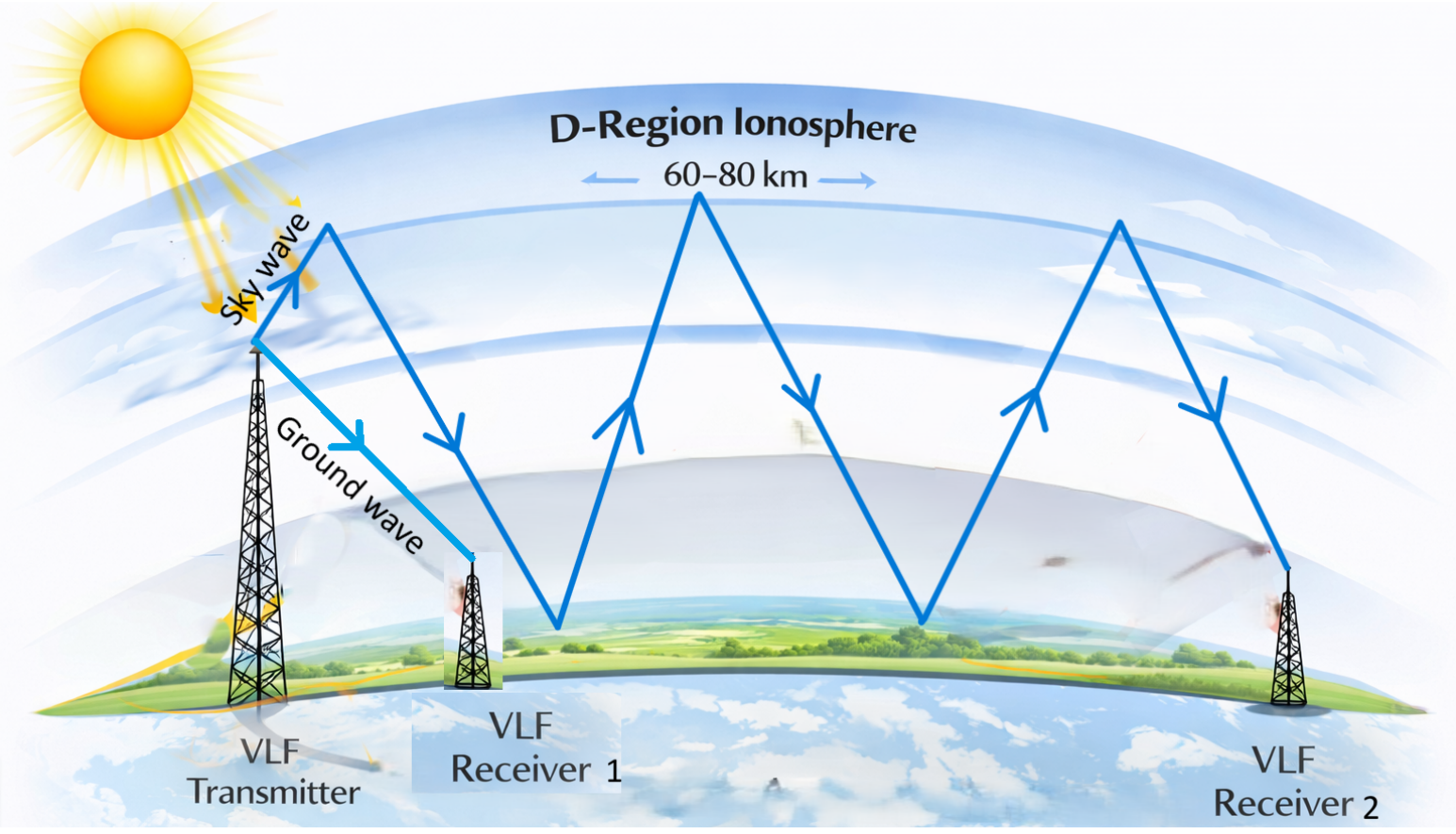

Figure 1.2: Schematic diagram of VLF radio wave propagation through the EIWG.

### 1.4.2 Earth-Ionosphere Waveguide

Radio wave propagation through the EIWG is a fundamental mechanism that facilitates long-distance communication. The waveguide is formed between the Earth's surface and the the ionosphere, which reflect or refract radio waves back toward the ground. The reflection phenomena from ionosphere is discussed in earlier sub-section. The Earth surface acts as the lower boundary and ionosphere as the upper boundary of the waveguide. When a radio wave is transmitted from a Radio signal Transmitter (Tx), a portion travels as a ground wave along the Earth's surface, which is referred as ‘ground wave’, while another portion is radiated upward as a ‘sky wave’. The sky wave is reflected by the ionosphere and returns to the Earth, where it may be received at a Radio signal Receiver (Rx) or undergo multiple reflections between the ionosphere and the ground, allowing the signal to travel beyond the horizon. However, there exists a region known as the ‘skip zone’, where no direct ground wave or first-order reflected sky wave is received, creating a gap in coverage. Radio signal can propagate through the EIWG for thousands of kilometers with lesser attenuation (Soloviev and Agapov 1997). In the Fig. 1.2, a schematic diagram is shown with a Tx and two Rxs at different locations, Rx1 at the skip zone and Rx2 where the radio signal is received after being propagated through the earth-ionospheric waveguide.

Also, in the EIWG, radio wave propagation is greatly influenced by absorption mechanisms, predominantly within the lower ionospheric layers such as the D-region. This absorption is primarily caused by collisions between free electrons and neutral particles, which convert the energy of the propagating wave into heat, leading to signal attenuation. The collision frequencies varies with $h$ (Wait and Spies 1964). So, the radio waves, reflected from different reflecting regions of the ionosphere, show difference in signal attenuation. The degree of absorption is more significant at VLF and Low Frequency LF ranges, where the longer wavelengths are more susceptible to collisional losses (Barr 1970; Barr et al. 2000). Diurnal variation also plays a critical role. During daytime, increased solar radiation enhances ionization in the D-region, resulting in greater absorption; whereas at night, reduced ionization leads to a more reflective and less absorptive environment (Thomson et al. 2007). Additional factors such as solar flares and geomagnetic storms further modify electron density and collision frequency, thereby affecting the propagation path and intensity of the signal (Schmitter 2013).

The efficiency of this waveguide propagation depends on factors such as ionospheric electron density, time of day, season, solar activity, and geomagnetic conditions. Understanding this propagation mechanism is crucial for optimizing communication systems, navigation, and remote sensing applications that rely on ionospheric reflection. Understanding the absorption characteristics within this natural waveguide is essential for improving the reliability of long-distance radio communication and remote sensing applications.

### 1.4.3 Transmitter-Receiver Great-Circle Path (TRGCP)

The propagation of VLF signals between a transmitter and receiver occurs primarily along the great-circle path (GCP), which represents the shortest path on the Earth's surface. Since VLF waves propagate within the Earth–ionosphere waveguide, the ionospheric conditions along this path govern the observed signal characteristics.

To describe the geometry of the propagation path, spherical coordinates are used. The angular separation $\Theta$ between the transmitter and receiver is given by the spherical law of cosines:

$$\cos\Theta = \sin(lat_{Tx})\sin(lat_{Rx}) + \cos(lat_{Tx})\cos(lat_{Rx})\cos(lon_{Rx} - lon_{Tx}), \quad (1.48)$$

where $(lat_{Tx}, lon_{Tx})$ and $(lat_{Rx}, lon_{Rx})$ represent the geographical coordinates of the transmitter and receiver, respectively. The corresponding propagation distance along the GCP is expressed as:

$$d = R_E \cdot \Theta, \quad (1.49)$$

where $R_E$ is the Earth's radius.

For our electron continuity-based ionospheric modeling, the GCP is discretized into multiple segments, allowing the spatial variation of ionospheric parameters along the path to be incorporated. This is particularly important for capturing variations due to $\chi$ changes, day–night transitions, and localized ionospheric disturbances. Such segmentation plays a crucial role in accurately simulating VLF signal propagation in the subsequent modeling framework.

## 1.5 The Sun

The Sun is a G2V[3] main-sequence star located at the center of the solar system and acts as the primary driver of ionospheric variability on Earth. Through its continuous emission of electromagnetic radiation and episodic energetic events, the Sun governs the ionization processes in the upper atmosphere. Solar radiation across different wavelength bands, including X-rays and EUV, plays a crucial role in controlling electron density and its temporal evolution therein. Structurally, the Sun consists of a central core where nuclear fusion generates energy, surrounded by layers that transport this energy to the surface and beyond. The outer atmospheric layers, especially the photosphere, chromosphere, and corona, are of particular importance as they are the sources of radiative and particle emissions that influence geospace. Variability in solar output, arising from processes such as magnetic activity and plasma dynamics, leads to both short-term disturbances (e.g., solar flares) and long-term modulation associated with the solar cycle. Given its dominant role as the source of ionizing radiation, an understanding of solar emissions and their variability forms the basis for modeling the D-region ionosphere. The following subsections briefly describe the relevant aspects of solar radiation, solar cycle variability, and energetic solar events that are directly connected to the investigations carried out in this thesis.

[3] ‘G2’ specifically means the star's surface temperature is around 5800 kelvins, placing it in the yellow-white portion of the color spectrum. ‘V’ designates that the star is a dwarf star, meaning it is in the main sequence phase of its life, actively fusing hydrogen into helium in its core

### 1.5.1 Solar Energy and Radiation

The core of the Sun is the seat of its energy production, powered by nuclear fusion reactions. Under extreme temperatures ($\sim$ 15 million K) and pressures, hydrogen nuclei undergo fusion to form helium through the proton-proton (pp) chain reaction and, to a lesser extent, the CNO (carbon-nitrogen-oxygen) cycle. These processes convert a fraction of the mass into energy, in accordance with Einstein's equation, $E = mc^2$. The energy produced in the core diffuses outward via radiative transport in the radiative zone, eventually reaching the convective zone where it is carried to the surface by convection (Bahcall 1989). The entire process results in the steady emission of solar radiation that supports life on Earth.

The Sun emits a vast spectrum of electromagnetic radiation, which constitutes the primary source of energy for the Earth and the solar system. This radiation spans from long-wavelength radio waves to short-wavelength gamma rays, with the bulk of the energy concentrated in the visible, UV, and infrared (IR) regions. The origin of this energy lies in thermonuclear fusion reactions occurring in the solar core, where hydrogen nuclei fuse into helium, releasing energy in the form of gamma rays. These high-energy photons gradually lose energy through scattering and absorption processes as they traverse the radiative and convective zones, finally emerging from the photosphere as a broad spectrum of radiation (Phillips 1995).

The solar spectrum is complex and consists of three major components: (i) continuous spectrum, (ii) absorption lines (commonly known as Fraunhofer lines), and (iii) emission lines. The continuous spectrum, closely approximating that of a blackbody at about 5778 K, arises from the thermal radiation of the dense photospheric plasma (Basu and Antia 2008). The absorption lines are produced when light from the photosphere passes through the cooler outer layers, where atoms and ions absorb photons at specific wavelengths corresponding to electronic transitions. In contrast, the emission lines are generated predominantly in the chromosphere and corona, regions where the low-density plasma emits radiation due to electron transitions in excited atoms and ions.

One of the most important features in the solar UV spectrum is the L-$\alpha$ emission at 121.6 nm, resulting from the transition of an electron in a hydrogen atom from the second to the first energy level. This line is a dominant contributor to the solar UV irradiance and plays a significant role in ionizing and heating the upper atmosphere of the Earth, especially the D and E regions of the ionosphere (Woods et al. 2000). Its variability during solar flares and throughout the solar cycle makes it a critical parameter in space weather modeling.

The Sun also emits EUV radiation in the range of approximately 10–121 nm, and X-rays with wavelengths less than 10 nm. These emissions originate primarily from the hot, magnetically active corona and are closely tied to solar activity such as flares, active regions, and coronal mass ejections. EUV and X-ray fluxes exhibit high temporal and spatial variability and significantly influence Earth's ionospheric and thermospheric dynamics by enhancing ionization rates, heating the upper atmosphere, and altering satellite drag and radio wave propagation (Tobiska et al. 2008). Observations from space-based instruments such as those aboard the Solar Dynamics Observatory (SDO), Solar and Heliospheric Observatory (SOHO), and the Geostationary Operational Environmental Satellite (GOES) series of satellites provide continuous monitoring of solar EUV and X-ray emissions, which are crucial for forecasting space weather. Real-time information about the solar energy fluxes can be obtained from the National Geophysical Data Center (http://www.ngdc.noaa.gov).

The total electromagnetic radiation emitted by the Sun and received at the top of Earth's atmosphere is called the solar constant, which averages around 1361 $Wm^{-2}$. However, this value is not truly constant and exhibits variations due to the solar activity cycle. The total solar irradiance (TSI) varies by about 0.1% over an 11-year cycle. This irradiance is critical for maintaining Earth's climate and energy balance. Variations in TSI are now recognized as one of the factors influencing climate variability.

### 1.5.2 Solar Cycle and Sunspot Numbers (SPN)

The solar cycle is a quasi-periodic variation in the Sun's magnetic activity, manifesting most prominently through changes in the number and distribution of sunspots over time. This cycle spans approximately 11 years, during which solar activity increases from a minimum to a maximum and then returns to a minimum. The variability associated with the solar cycle influences solar radiation output, the occurrence of solar flares and coronal mass ejections, and the structure of the heliospheric magnetic field, all of which have significant effects on space weather and the Earth's upper atmosphere (Hathaway 2015).

The systematic counting of solar cycles began in the year 1755, which is designated as the start of Solar Cycle-1. Although sunspot observations date back to the early 17th century-credited largely to the telescopic work of Galileo Galilei and his contemporaries-the regular and quantitative monitoring of solar activity did not commence until the mid-18th century. This transition toward formalized observation led to the establishment of a numbered cycle system, which was later standardized by Johann Rudolf Wolf in the 19th century through his development of the Wolf sunspot number (SPN), an empirical formula used to quantify solar activity (Hathaway 2015).

The fundamental driver behind the solar cycle lies in the Sun's MHD dynamo process. This process involves the generation and regeneration of magnetic fields within the solar interior due to the interaction between differential rotation and convective flows. In the solar tachocline, an interface layer between the radiative and convective zones strong shearing motions twist and amplify magnetic field lines. These fields eventually emerge through the photosphere, appearing as sunspots: dark regions of reduced surface temperature formed by concentrated magnetic flux that inhibits convective heat transport (Charbonneau 2010).

A key observational parameter for quantifying solar activity is the SPN (Fig. 1.3), which has been continuously recorded since the early 17th century, making it one of the longest running scientific datasets. The international SPN, also known as the Wolf SPN, is defined as (Wolf 1861; Clette et al. 2014b):

$$R_s = k'(10g' + s), \tag{1.50}$$

where $R_s$ is the SPN, $g'$ is the number of sunspot groups, $s$ is the total number of individual sunspots, and $k'$ is a correction factor accounting for the observer's equipment and observing conditions (Clette et al. 2014b). This formula reflects the empirical observation that sunspots often appear in groups and that the number of groups provides a more stable estimate of solar activity than individual spot counts alone.

During the solar maximum phase, SPNs reach their peak, accompanied by increased emissions in the UV, EUV, and X-ray regions of the spectrum, as well as a higher frequency of energetic solar events. Conversely, the solar minimum is characterized by a reduced number of sunspots, lower radiation fluxes in high-energy bands, and a quieter heliospheric environment. The cyclic behavior of the Sun is not perfectly periodic, and the amplitude and duration of each cycle can vary significantly. Long-term studies of sunspot records have revealed extended periods of anomalously low or high activity, such as the Maunder Minimum (1645–1715), which had profound climatological implications on Earth (Usoskin et al. 2007).

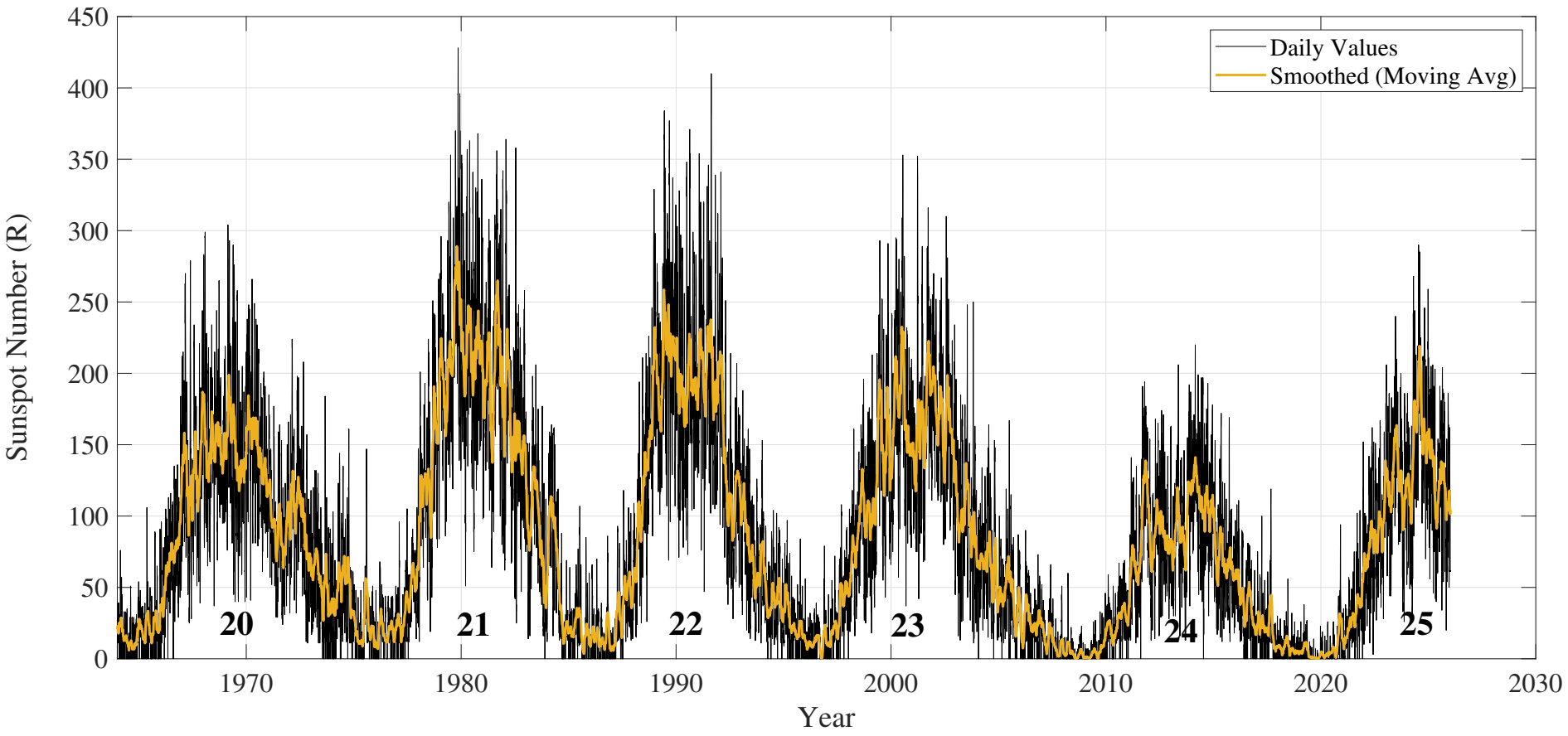

Figure 1.3: SPN progression as a parameter of solar cycle progression from cycle-20 to cycle-25 (partial). Data courtesy: NASA.

As of now, we are in Solar Cycle-25, which officially began in December 2019, as announced by National Oceanic and Atmospheric Administration (NOAA) and NASA in September 2020. Solar Cycle-25 followed a relatively weak Cycle-24, and current observations suggest that Solar Cycle-25 is exhibiting higher activity than the previous one (Fig. 1.3).

### 1.5.3 Solar Energetic Events

The Sun periodically emits bursts of energy through various high-intensity events, collectively termed solar energetic events. Among these, solar flares, CME, and transient phenomena such as solar eclipses are particularly significant due to their profound effects on the Earth's ionosphere and radio wave propagation. These disturbances are collectively responsible for a wide range of space weather effects, including ionospheric ionization enhancements, signal delays, absorption, and even radio blackouts.

#### Solar Flare

Table 1.3: Classification of solar slares with typical energy release and X-ray flux

| **Flare Class** | **Energy Released (J)** | **Effects on Earth** | **Maximum X-ray Flux ($\phi_{xr,max}$) in W m$^{-2}$** |
| --- | --- | --- | --- |
| C-class | $10^{20}$–$10^{21}$ | Minor; usually no significant Earth effects | $10^{-6} \leq \phi_{xr} < 10^{-5}$ |
| M-class | $10^{21}$–$10^{22}$ | Moderate radio blackouts; minor radiation storms | $10^{-5} \leq \phi_{xr} < 10^{-4}$ |
| X-class | $10^{22}$–$10^{25}$ | Major radio blackouts; radiation and geomagnetic storms | $\phi_{xr} \geq 10^{-4}$ |

Solar flares are sudden and intense releases of electromagnetic radiation from active regions of the Sun, usually associated with sunspots and magnetic reconnection in the solar corona. They emit across the entire electromagnetic spectrum, from radio waves to X-rays and gamma rays. The most immediate terrestrial effect arises from X-ray and EUV emissions, which rapidly ionize the the ionosphere, leading to shortwave fadeouts or HF radio blackouts (Tsurutani et al. 2009). These effects are classified by the NOAA space weather scale based on the X-ray peak flux measured by GOES satellites, ranging from C-class (minor) to X-class (extreme). Classifications of solar flares along with approximated energies and their effects on Earth are shown in Table 1.3. A typical all-day soft X-ray flux response curve as observed by GOES with C, M and X classes of solar flares are shown in Fig. 1.4

#### Coronal Mass Ejection (CME)

CMEs are large expulsions of magnetized plasma from the solar corona into the heliosphere. Unlike solar flares, CMEs are more likely to induce geomagnetic storms upon interacting with Earth's magnetosphere, particularly if the CME carries a southward-directed magnetic field component ($B_z < 0$). These storms can disturb the F-region of the ionosphere, altering the Total Electron Content (TEC) and disrupting satellite-based communication and navigation systems such as GNSS and GPS (Pulkkinen 2007). Additionally, energetic particles from CME-driven shocks enhance ionization in polar regions, leading to Polar Cap Absorption (PCA) events.

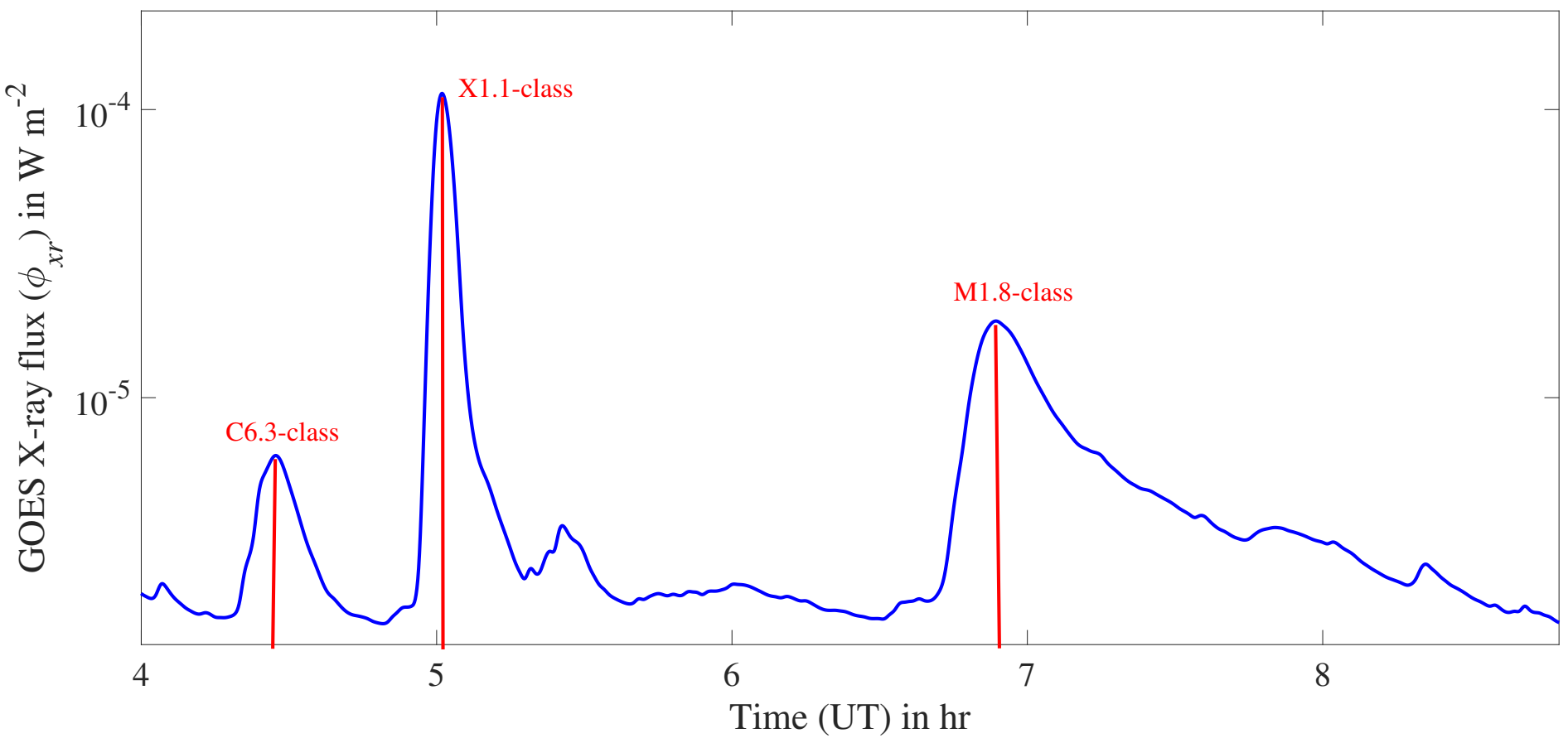

Figure 1.4: GOES satellite recorded soft X-ray response of 8th December, 2025 with C, M and X classes of solar flares

### Solar Eclipse

Solar eclipse is not a solar energetic event, rather it is a condition when the solar radiation, reaching the Earth, is obscured by the lunar disc due to their planetary alignment. Solar eclipses do not emit energy themselves, they produce a transient reduction in solar radiation reaching Earth's atmosphere, primarily in the UV and EUV bands. This causes a temporary drop in ionization, especially in the E and F regions, allowing researchers to study the ionosphere's dynamic response to rapid changes in solar flux. Eclipses serve as natural experiments for ionospheric modeling and validation of radio propagation theories (Afraimovich et al. 2002).

### Solar Storms

Solar storms refer to a suite of eruptive solar phenomena, primarily including solar flares and CMEs, which eject large amounts of energetic particles and magnetic fields into interplanetary space. When these disturbances interact with Earth's magnetosphere, they can trigger geomagnetic storms, leading to widespread ionospheric disruptions, increased auroral activity, and potential impacts on power grids, satellites, and communication systems. The severity of a solar storm depends on several factors such as the speed of the CME, its density, and the orientation of its embedded magnetic field, especially its southward component, which facilitates magnetic reconnection with Earth's field (Gonzalez et al. 1994). These storms are also known to amplify ionospheric currents and induce rapid fluctuations in the TEC, severely degrading Global Navigation Satellite System (GNSS) accuracy and disrupting HF and VLF radio propagation. Thus, the monitoring and forecasting of solar storms are critical for mitigating space weather hazards.

Collectively, these solar phenomena contribute to complex and variable ionospheric conditions that can degrade the performance of terrestrial and satellite communication systems. Therefore, real-time monitoring and forecasting of solar energetic events are crucial for mitigating space weather risks in both civilian and defense communication infrastructures.

# 1.6 Ionospheric Disturbances

The ionosphere is not always stable; it frequently experiences disturbances due to a variety of natural causes. These ionospheric disturbances can severely affect communication, navigation, and remote sensing systems. Understanding their origin, characteristics, and effects is essential for both theoretical studies and applied technologies in space weather forecasting.

## 1.6.1 Natural Causes of Ionospheric Disturbances

Several natural causes the disturbances in ionosphere. A few of them are discussed here.

### Solar-Ionospheric Interaction

Solar radiation and transient solar activity constitute the primary external drivers of ionospheric variability, particularly in the D-region. The ionization state of the lower ionosphere is strongly controlled by the incident solar spectrum, where soft X-rays and extreme ultraviolet (EUV) radiation play dominant roles. While EUV radiation governs the background ionization under quiet conditions, solar flares produce rapid and intense enhancements in soft X-ray flux, leading to abrupt changes in electron density. The soft X-ray response for representative flare events is shown in Fig. 1.4.

During solar flare events, the sudden increase in X-ray and EUV radiation enhances ionization rates in the D-region on timescales of seconds to minutes, resulting in sudden ionospheric disturbance (SID)s. These events are characterized by a lowering of the effective reflection height and a corresponding increase in electron density, which directly modifies the Earth-ionosphere waveguide. Such rapid ionospheric changes strongly affect radio wave propagation, often causing HF radio blackouts on the sunlit side of the Earth. The corresponding VLF amplitude ($A_{obs}$) response for both quiet and flare-active days is presented in Fig. 1.5, illustrating the sensitivity of sub-ionospheric signals to D-region perturbations. The period during which this thesis is being written coincides with the solar maximum phase, during which the occurrence of multiple solar flares is significantly enhanced. In addition to electromagnetic radiation, solar activity also produces energetic particle events. During strong solar flares and CME-driven events, high-energy protons can penetrate the Earth's magnetosphere, particularly at high latitudes, leading to polar cap absorption[4] events. These particles enhance ionization in the lower ionosphere, especially in the D-region, resulting in increased radio wave absorption that can persist from several hours to days. Such conditions severely impact both VLF (Žigman et al. 2007; Basak and Chakrabarti 2013; Nina et al. 2012) and HF (Yasyukevich et al. 2018; Frissell et al. 2019) communication systems and degrade polar navigation capabilities.

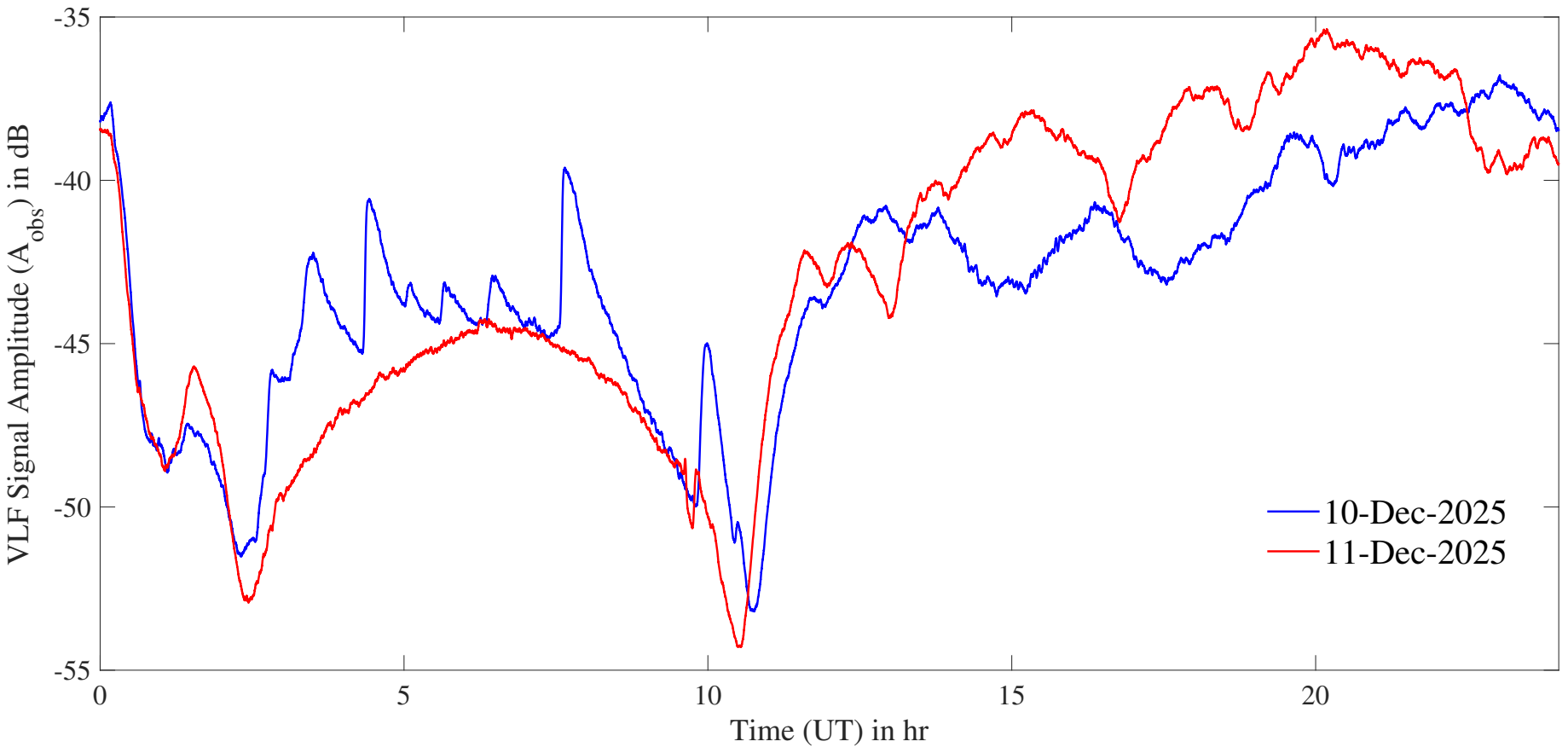

Figure 1.5: Diurnal profiles of VLF signal amplitudes ($A_{obs}$) recorded at ICSP (Integrated campus, Kolkata) for solar quiet day (red) and a day with multiple solar flares (blue).

On longer timescales, CMEs interacting with the Earth's magnetosphere can initiate geomagnetic storms when the interplanetary magnetic field has a southward component ($B_z < 0$). These storms primarily affect the F-region ionosphere by altering plasma transport and composition (Rishbeth 1975), leading to significant variations in TEC (Mendillo 2006). The resulting changes influence radio propagation conditions, including reductions in maximum usable frequency, signal fading, and phase instabilities. Geomagnetic storm effects can persist for several days and impact HF, VLF, and satellite-based communication systems (Marusek 2007; Choudhury et al. 2015; Tatsuta et al. 2015; Redmon et al. 2018).

Solar eclipses provide a unique natural experiment for studying ionospheric response, as they temporarily reduce solar radiation and mimic rapid transitions between daytime and nighttime conditions. The resulting decrease in ionization leads to recombination and cooling in the D and E-regions, offering valuable

[4] Polar Cap Absorption is a phenomenon observed in the Earth's polar ionosphere, particularly in the D-region. This effect is primarily caused by the increased ionization due to high energy solar protons and cosmic rays, which are funneled into the polar regions by the Earth's geomagnetic field during solar proton events

constraints for ionospheric modeling studies (Clilverd et al. 2001; Pal et al. 2012; Cohen et al. 2018; Basak et al. 2024).

Overall, solar-ionospheric interaction represents a multi-scale coupling process in which variations in solar radiation and particle flux directly control ionospheric electron density, particularly in the D-region. The sensitivity of sub-ionospheric VLF signals to these variations provides a powerful diagnostic tool for investigating ionospheric dynamics. The modeling framework developed in this thesis is built upon this fundamental interaction, linking solar radiation inputs to D-region electron density evolution and subsequently to observable radio wave propagation characteristics.

### Seismo-Ionospheric Disturbances

Seismo-ionospheric disturbances refer to anomalous variations in ionospheric parameters that are temporally associated with seismic activity. These perturbations are often interpreted within the framework of the Lithosphere–atmosphere–ionosphere coupling (LAIC) mechanism, wherein processes occurring in the earthquake preparation zone can influence the overlying atmospheric and ionospheric regions.

These disturbances are commonly interpreted within the framework of the LAIC mechanism, wherein processes occurring in the earthquake preparation zone influence the overlying atmospheric and ionospheric regions. One of the proposed pathways involves the generation of anomalous electric fields near the Earth's surface due to enhanced radon emanation and ionization in the boundary layer. This leads to increased atmospheric conductivity and the formation of vertical electric fields that can penetrate into the ionosphere. This mechanism is often described as a Conductivity-controlled coupling (CCC), where changes in near-surface conductivity modulate the global electric circuit and facilitate the upward transmission of electric fields. In addition to electrodynamic coupling, atmospheric gravity waves generated due to tectonic stress and ground motion provide another pathway for energy transfer. These waves can propagate upward and induce perturbations in ionospheric plasma density and dynamics.

Among the various observational techniques, sub-ionospheric VLF radio signal monitoring has emerged as one of the most sensitive and widely used methods for detecting such perturbations. Variations in VLF signal amplitude and phase are directly influenced by changes in the D-region electron density, making them effective probes of LAIC coupling processes. Long-term observational studies carried out by the Indian Centre for Space Physics (ICSP) have demonstrated that anomalous changes in nighttime VLF signal characteristics and modifications in the day-night terminator behavior can serve as potential precursors to seismic events. In particular, deviations in nighttime signal amplitude profiles and shifts in terminator times have been reported prior to several earthquakes, suggesting that these perturbations may be linked to pre-seismic ionospheric modifications (Chakraborty et al. 2018b; Ghosh et al. 2019; Biswas et al. 2022; Choudhury et al. 2025, etc.). Such observations indicate that continuous monitoring of VLF signals can provide valuable insights into impending seismic activity, although the predictive capability remains an area of active investigation.

Apart from VLF-based observations, such disturbances are also detected as anomalies in TEC and fluctuations in ionospheric plasma parameters. Several studies have reported statistically significant ionospheric anomalies occurring hours to days prior to strong earthquakes, although the reliability and reproducibility of these signatures continue to be subjects of ongoing research (Molchanov and Hayakawa 1998; Liu et al. 2004; Pulkkinen 2007).

### Lightning-Induced Ionospheric Perturbations

Lightning discharges, particularly those associated with intense thunderstorms, can significantly perturb the lower ionosphere, especially the D-region. These perturbations are commonly detected as abrupt changes in the amplitude ($A_{obs}$) and phase of sub-ionospheric VLF radio signals (Rodger 1999; Inan et al. 2010; Chowdhury et al. 2021b, etc.). The two primary manifestations of such disturbances are early/fast events and lightning-induced electron precipitation (LEP) events, both of which arise from the interaction of lightning-generated electromagnetic pulses (EMPs) with the ionosphere and magnetosphere.

Early or fast events are produced when the electromagnetic pulse radiated by a lightning discharge propagates upward and directly modifies the ionospheric conductivity at altitudes of approximately 70-90 km. These disturbances occur on very short timescales (milliseconds) and are characterized by prompt perturbations in VLF signal amplitude and phase. The underlying mechanism involves rapid heating and ionization of the lower ionosphere, leading to a temporary lowering of the effective reflection height.

In contrast, LEP events are associated with magnetospheric processes. Lightning-generated whistler mode waves can propagate along geomagnetic field lines into the magnetosphere, where they interact resonantly with trapped radiation belt electrons. This interaction leads to pitch angle scattering of energetic electrons, causing them to precipitate into the upper atmosphere. The resulting increase in ionization occurs at higher altitudes compared to early events and evolves over longer timescales (seconds to minutes) (Inan et al. 1995; Chakraborty et al. 2014; Chakraborty et al. 2018a, etc.). This enhanced ionization modifies the electron density profile and consequently affects the propagation characteristics of VLF/LF signals.

Both mechanisms lead to localized and transient enhancements in electron density, which alter the Earth-ionosphere waveguide conditions. These changes are readily detected in sub-ionospheric radio signals, making VLF monitoring a powerful diagnostic tool for studying lightning-ionosphere coupling processes. The spatial and temporal characteristics of these perturbations depend on factors such as lightning intensity, geomagnetic field configuration, and background ionospheric conditions.

#### Atmospheric Gravity Waves and Volcano Eruption

Atmospheric gravity wave (AGW)s, generated by tropospheric processes such as deep convection, topographic forcing, and severe weather systems, can propagate upward through the atmosphere and significantly influence ionospheric dynamics. As these waves travel into regions of decreasing neutral density, their amplitudes grow, enabling them to modulate ionospheric plasma parameters, particularly in the E and F-regions. These perturbations are commonly observed as traveling ionospheric disturbances (TID)s[5] (Hunsucker 1982). Depending on their spatial and temporal scales, TIDs are generally classified as large-scale TIDs or medium-scale TIDs, each associated with different source mechanisms and propagation characteristics.

The physical coupling between AGWs and the ionosphere occurs through the modulation of neutral winds, temperature, and composition, which in turn influence ion-neutral collision frequencies and plasma transport processes. These effects lead to periodic variations in electron density, plasma drifts, and ionospheric layer heights. The resulting wave-like structures can propagate horizontally over large distances, often exhibiting characteristic phase velocities and wavelengths that reflect their source origin.

Volcanic eruptions represent a comparatively less frequent but highly energetic source of AGWs. Explosive eruptions inject large quantities of ash, gases, and thermal energy into the atmosphere, generating strong pressure disturbances that can propagate upward as AGWs. As these waves reach ionospheric altitudes, they can induce measurable perturbations in electron density and ionospheric structure. Observational studies have reported such disturbances in both ground-based and satellite measurements, including perturbations in TEC and VLF signal characteristics (Zablocki 1978; Zlotnicki et al. 2006; Rozhnoi et al. 2014).

Although volcanic-induced ionospheric disturbances are spatially localized compared to global-scale drivers such as geomagnetic activity, they provide important insights into vertical coupling processes between the lower atmosphere and the ionosphere. The study of AGW-driven ionospheric variability, whether originating from meteorological or volcanic sources, is therefore essential for understanding the complex dynamical interactions governing ionospheric behavior.

### 1.6.2 Man-made Causes of Ionospheric Disturbances

While natural phenomena such as solar flares and geomagnetic storms are primary sources of ionospheric disturbances, various human activities can also perturb the ionosphere. High-altitude nuclear explosions (HANE)s, for example, inject large amounts of ionized material and electromagnetic radiation into the upper atmosphere, creating artificial radiation belts and long-lasting ionospheric irregularities (Al'Pert et al. 1963; Carlsten et al. 2019; Frolov et al. 2022). Similarly, the use of high-power radio wave transmitters, such as those at ionospheric heating facilities like High-frequency Active Auroral Research Program (HAARP) can artificially modify the electron density in localized regions of the ionosphere (Robinson 1989; Gurevich 2007). Rocket launches and re-entry vehicles produce exhaust plumes that can lead to temporary depletion or enhancement of ionospheric electron content (Mendillo 1981; Zinn et al. 1982). Additionally, the growing number of satellite constellations and radio-frequency interference from ground-based systems contribute to localized ionospheric disturbances that affect satellite-based communication and navigation systems. These anthropogenic effects, although often smaller in scale compared to solar-driven events, are significant for controlled experiments and understanding the dynamic response of the ionosphere to external perturbations.

[5] Traveling Ionospheric Disturbances (TIDs) are wave-like perturbations in the ionospheric electron density that propagate through the ionosphere over large distances. They are typically caused by atmospheric gravity waves originating from lower atmospheric processes such as strong weather systems, volcanic eruptions, earthquakes, or geomagnetic activity.

### 1.6.3 Methods of Studying Ionospheric Disturbances

The ionosphere, being a dynamic plasma environment, is subject to a wide range of disturbances caused by both natural and anthropogenic sources. Understanding and characterizing these ionospheric disturbances require a multi-pronged modeling and observational approach that spans various altitudes, spatial scales, and time domains.

#### Ionospheric Modeling

- **Electron Continuity-Based Numerical Model:** The electron continuity-based numerical model, which is discussed in detail in the subsequent chapters of this thesis, is primarily founded on the numerical solution of the standard ECE (Eq. (1.16)). This approach enables the simulation of ionospheric electron density variations under different solar ionizing conditions by accounting for the balance between electron production and recombination processes. In Chakraborty and Basak (2020), a numerical framework based on the ECE was developed to describe the temporal evolution of electron density ($N_e$). In that work, the electron production rate ($q$) was computed using solar soft X-ray flux data obtained from the GOES-15 satellite, with modulation by $\chi$ to incorporate latitudinal, longitudinal, and seasonal dependencies. The recombination process was represented through an $\alpha_{eff}$, parameterized empirically as a function of solar flare intensity. Subsequently, the model was further advanced in Chakraborty et al. (2022b) by incorporating altitude-dependent profiles of $q$, $\alpha_{eff}$, and $N_e$, thereby extending its applicability across varying ionospheric conditions. This progression established a more generalized and flexible framework capable of simulating the D-region response under diverse solar forcing scenarios. The development, refinement, and application of this electron continuity-based numerical model form the central methodological foundation of the present thesis.

- **Long Wave Propagation Capability (LWPC) Model:** The Long Wave Propagation Capability (LWPC) model is a widely used numerical tool for simulating the propagation of VLF radio waves within the Earth-ionosphere waveguide (Ferguson and Snyder 1998). It computes the amplitude and phase of VLF signals along a specified transmitter-receiver path by solving the waveguide mode equations under given ionospheric and ground conditions. The ionosphere in the LWPC framework is typically parameterized using Wait's exponential model, characterized by the effective reflection height ($h'$) and sharpness parameter ($\beta$), which define the vertical electron density profile. By incorporating these ionospheric parameters, along with ground conductivity and path geometry, the LWPC model evaluates modal propagation characteristics such as attenuation, phase velocity, and field strength along the propagation path. Due to its robustness and computational efficiency, LWPC has been extensively employed to study VLF signal perturbations associated with ionospheric disturbances, including solar flares and other space weather phenomena. A detailed description of the LWPC model and its implementation is presented in a later section of this thesis.

- **Empirical Models:** Empirical models such as (i) the International Reference Ionosphere (IRI) provide climatological values of electron density, temperature, and composition based on long-term observations. Although the IRI model is constructed using extensive observational datasets from ground and space-based instruments, it remains an empirical model as it provides climatological averages of ionospheric parameters rather than solving the underlying physical processes in real time. These models are particularly useful for understanding typical ionospheric behavior as well as deviations under disturbed conditions (Bilitza et al. 2017). (ii) Wait's ionospheric model is another well-known empirical representation, widely used in VLF propagation studies (Wait 1962). In this model, the D-region electron density profile is parameterized using an exponential form described by two key parameters, namely the effective reflection height ($h'$) and the sharpness parameter ($\beta$). Despite its simplicity, Wait's model has proven to be highly effective in characterizing the lower ionosphere and serves as a standard input for wave propagation models such as LWPC.

- **Chemical Model:** The ionospheric chemical models also plays a crucial role in characterizing electron density variations in the D-region during solar energetic events. Palit et al. (2013a) simulated the electron-ion production due to high-energy solar X-rays is first computed using the GEANT4 Monte Carlo simulation, which tracks secondary electron production in a model atmosphere. This ionization data is then fed into a simplified but robust chemical model, known as the Glukhov–Pasko–Inan (GPI) model, that simulates the time evolution of key charged species: electrons, positive ions (primarily $O_2^+$ and $NO_2^+$), negative ions (e.g., $O_2^-$, $NO_3^-$), and positive cluster ions (like $H^+(H_2O)_n$). The model uses a system of coupled differential equations to capture the dynamic interplay of ionization, attachment, recombination, and cluster formation processes under flare-induced perturbations. Although originally developed for nighttime ionospheric conditions, the GPI model has been successfully adapted to analyze the daytime D-region under strong flare conditions, where X-ray-driven ionization dominates over background processes.

- **Machine Learning Approach:** The application of machine learning (ML) techniques to ionospheric studies has emerged as a modern and rapidly evolving approach in recent years. Unlike conventional physics-based models, ML methods rely on learning patterns from large volumes of observational and simulated data to predict ionospheric behavior. These approaches are particularly useful in capturing complex and nonlinear relationships among various controlling parameters such as solar radiation, geomagnetic activity, and atmospheric conditions. In the context of the lower ionosphere, machine learning techniques have been explored for modeling sub-ionospheric VLF signal variations and associated ionospheric responses. For instance, Giri et al. (2021) demonstrated the capability of ML-based methods to simulate the diurnal variation of VLF transmitter signals, highlighting the potential of data-driven approaches in reproducing ionospheric effects on radio wave propagation. Despite their advantages, machine learning models are inherently dependent on the quality and extent of the training data and often lack direct physical interpretability. Therefore, while ML-based approaches provide a powerful complementary framework, physics-based models, such as those based on the ECE, remain essential for understanding the underlying ionospheric processes.

### Sub-ionospheric Radio Signal Propagation

- **VLF/LF Remote Sensing:** VLF and LF radio signals are sensitive to electron density changes in the lower ionosphere (D-region). By monitoring VLF signal amplitude ($A_{obs}$) and phase variations, researchers can detect disturbances caused by solar flares, lightning, and geomagnetic storms. This technique is essential to studying D-region responses (Žigman et al. 2007; Clilverd et al. 2009; Basak and Chakrabarti 2013; Chakrabarti et al. 2018, etc). During 2008-2009, the Indian Centre for Space Physics (ICSP) conducted a multi-station VLF campaign across several locations in India to investigate spatial variations in sub-ionospheric VLF signal behavior (Chakrabarti et al. 2012). The details of this campaign are discussed in a later section of this thesis.

### Other Ground-Based Observation Methods

- **HF Doppler and Backscatter:** High Frequency Doppler sounding involves measuring frequency shifts in backscattered radio waves to study ionospheric dynamics. Coherent scatter radars like those in the SuperDARN network provide 2D maps of plasma convection and TIDs in the high-latitude ionosphere (Greenwald et al. 1995).

- **Ionosndes:** Ionosondes are HF radar systems that transmit radio pulses vertically into the ionosphere. By recording the time delay and frequency at which the signals are reflected back, ionosondes provide vertical electron density profiles and critical frequencies like foF2 [6], which are indicative of ionospheric conditions. These profiles are particularly useful in identifying disturbances such as SID and TID (Reinisch and Galkin 2011).

- **GNSS-Based TEC Monitoring:** GNSS, such as GPS, allows for continuous monitoring of TEC along the signal path between satellites and ground receivers. Disturbances in the ionosphere affect the propagation speed of GNSS signals, causing measurable changes in TEC values. TEC monitoring is highly effective in detecting medium and large-scale TIDs and storm-time irregularities (Mendillo 2006).

- **Magnetometers:** Ground-based magnetometers measure variations in Earth's magnetic field, which can be indicative of ionospheric current systems such as the auroral electrojets. During geomagnetic storms or sub-storms [7], sudden enhancements or depressions in the magnetic field strength may signal ionospheric current system changes (Yumoto and MAGDAS Group 2007).

### Satellite-Based Observations

- **Ionospheric Sounders and Radio Occultation:** Low-Earth Orbit (LEO) satellites equipped with ionospheric sounders or radio occultation instruments can provide high-resolution vertical electron density profiles. The COSMIC/FORMOSAT-3 mission is an example of a satellite constellation that has enabled global ionospheric monitoring using GNSS radio occultation techniques (Anthes et al. 2008).

- **In-situ Plasma Probes:** Satellites like Swarm and DMSP carry instruments that directly measure plasma parameters such as electron density, temperature, and composition. These measurements are invaluable for studying fine-scale structures in the F-region and understanding the electrodynamics during geomagnetic storms (Lühr et al. 2015).

The study of ionospheric disturbances employs a diverse suite of observational and modeling techniques. Each method contributes uniquely to the understanding

[6] foF2 refers to the critical frequency of the F2 layer of the ionosphere. It represents the highest radio frequency (in megahertz, MHz) that can be reflected vertically by the F2 layer back to Earth under normal ionospheric conditions.

[7] Geomagnetic sub-storms are short-duration disturbances in the Earth's magnetosphere that result in the rapid release of stored energy from the magneto-tail into the high-latitude ionosphere and auroral regions. Unlike geomagnetic storms, which are global and often prolonged, sub-storms are localized and typically last for a few hours.

of different altitudinal layers and temporal-spatial characteristics of disturbances. The synergy between ground-based and satellite systems, along with increasingly sophisticated modeling frameworks, enables comprehensive monitoring and forecasting of ionospheric behavior-critical for mitigating the impact of space weather on modern communication and navigation technologies.

## 1.7 Major Scientific Outcomes Mentioned in This Thesis

The highlights of the major scientific outcomes achieved during the course of the doctoral research presented in this thesis are mentioned herein. The results are based on a series of peer-reviewed publications and reflect a sustained effort toward understanding the complex interplay between solar irradiance and ionospheric dynamics-especially the D-region response during solar flares and under long-term solar cycle influences. The method of solving the ECE (Eq. (1.16)) by numerical iterative method plays a crucial role in understanding the D-rgion ionospheric dynamics.

The present thesis is built upon the progressive development of a physics-based numerical framework rooted in the solution of the ECE (Eq. (1.16)). The initial stage of this work focused on solving the ECE under solar flare conditions, where solar X-ray radiation acts as the dominant ionizing source. This enabled the successful simulation of the temporal evolution of D-region electron density ($N_e$), which was benchmarked against similar classes of solar flare events reported in the literature.

Subsequently, the model was extended to incorporate the variability of $\chi$, allowing a detailed investigation of seasonal, latitudinal, and longitudinal effects on the $N_e$ profiles for different classes of solar flares. A natural outcome of this temporal evolution was the emergence of a finite delay between the peak of solar X-ray flux and the corresponding peak in electron density during solar flare, defined as the D-region electron density response time delay (EDRTD) ($\Delta t$). This delay was systematically analyzed for different flare classes, revealing distinct seasonal dependencies. (**Published in:** Chakraborty & Basak, *Astrophysics and Space Science*, 2020.)

Building upon this, a comprehensive quantitative characterization of $\Delta t$ was carried out using a substantially large dataset of 455 solar flares spanning multiple classes. This analysis provided new insights into the relationship between $\Delta t$ and solar flare intensity, demonstrating a dispersed negative gradient rather than a sharply defined dependence. The study was further extended to examine the latitudinal variability of this relationship, revealing systematic variations in both the slope and dispersion of $\Delta t$ across different latitude belts. (**Published in:** Chakraborty et al., *Acta Geodaetica et Geophysica*, 2022.)

In the next phase, the model was significantly enhanced by removing the restriction of a fixed altitude ($h$=74 km) and incorporating full altitude-dependent calculations across the D-region (60-80 km). This advancement enabled a detailed analysis of the altitude profiles of both $N_e$ and $\Delta t$, revealing a non-monotonic behavior of $\Delta t$ with altitude and identifying critical altitude ranges where ionospheric response characteristics change significantly. (**Published in:** Chakraborty et al., *Frontiers in Environmental Science*, 2022.)

While the earlier investigations were primarily focused on solar X-ray-driven ionization, the scope of the model was further broadened to include solar ionizing conditions in the absence of flares. In this context, the effects of solar EUV radiation were incorporated into the electron continuity-based framework, enabling the study of long-term D-region variability over Solar Cycle 24. The findings helped establish a direct link between SPN and lower ionospheric (D-region) ionization. Also, this analysis revealed the presence of a dual-peak structure in the temporal evolution of $N_e$ during the solar maximum phase, analogous to the well-known Gnevyshev gap observed in solar activity indices. (**Published in:** Chakraborty et al., *Journal of Geophysical Research: Space Physics*, 2024.)

The altitude-dependent electron density profiles obtained from the model were then utilized to derive Wait's ionospheric parameters ($h'$ and $\beta$) through a log-linear extraction method. By integrating these parameters with the LWPC propagation framework, an autonomous modeling system was developed to simulate sub-ionospheric VLF signal amplitudes under both disturbed (solar flare) and quiet-time conditions. This integrated model was validated using observations from multiple propagation paths, including VTX-IERCOO, GQD-NTZ and NSY-NTZ, where simulated VLF amplitudes showed strong agreement with observed signal variations for several solar flare events. Furthermore, the model was successfully applied to reproduce diurnal VLF signal behavior during quiet conditions using data from the ICSP multi-station campaign. This allowed a detailed investigation of east-west asymmetries and seasonal variations in VLF signal propagation across different geographical locations. (**Published in:** Chakraborty et al., *AP-RASC SPC*, 2024; *Astrophysics and Space Science*, 2026)

Overall, this thesis demonstrates the systematic evolution of an electron continuity-based modeling framework into a comprehensive and physically consistent tool capable of linking solar radiation inputs to D-region ionospheric dynamics and observable VLF signal responses, thereby bridging several previously unexplored aspects of lower ionospheric physics. Collectively, the scientific contributions presented herein represent a substantial advancement in the modeling and characterization of the D-region under varying solar forcing conditions. From detailed investigations of electron density ($N_e$) across spatial and temporal domains to the development of an integrated autonomous framework for VLF signal simulation, this work establishes a foundational and scalable approach with potential applications in both academic research and operational space weather modeling.

# 2. D-Region Electron Density Response to Solar Flares

## 2.1 Introduction

Solar flares, which produce sudden bursts of enhanced soft X-ray and extreme ultraviolet (EUV) radiation, act as natural experiments that perturb the D-region on timescales of seconds to minutes. These makes solar flares an excellent natural probe to study ionospheric dynamics. Solar soft X-rays (0.1-0.8 nm) are the dominant source of D-region ionization during flares. Their enhanced flux increases rate of ionization ($q(t)$) dramatically, especially in D-region altitude, where absorption cross-sections are significant. L-$\alpha$ (121.6 nm) and EUV photons contribute to baseline ionization but those are very insignificant in terms of X-ray burst during a solar flare.

Most earlier studies employed empirical parameterizations, such as Wait's Empirical model (Wait and Spies 1964), which describes the electron density profile $N_e(h)$ using two parameters: effective reflection height ($h'$) and sharpness factor ($\beta$). Although a very much successful and important model to study D-region dynamics, but it had some limitations such as, (i) the model does not explicitly include solar forcing mechanisms, (ii) it lacks information about ion-chemistry balance, (iii) it provides only phenomenological fits, not predictive capability and so on. Another important model is the IRI model, which is mostly an observation based model and not much efficient in lower ionospheric regions (eg. D-region). To address these limitations, Chakraborty and Basak (2020) introduced an electron continuity-based numerical model to explore the unexplored of the D-region dynamics. Unlike empirical approaches, this model explicitly considers (i) production terms from solar X-ray, (ii) loss processes due to recombination and attachment, and (iii) time dependence of $q(t)$ and $N_e(t)$.

## 2.2 Modeling Framework

The D-region $N_e(t)$ profile is governed by the ECE (Eq. (1.16)). During a solar flare, X-ray is much more dominant in ionizing the D-region than EUV radiation. Hence, we solved the ECE for X-ray flux ($\phi_{xr}(t)$) at a fixed altitude of $h$=74km. Since, our approach is to study the response of the D-region ionosphere during the entire time period of the solar flare, we need a time varying ECE, which is given by,

$$\frac{dN_e(t)}{dt} = \frac{q(t)}{1+\lambda(t)} - \alpha_{eff}(t)N_e(t)^2. \tag{2.1}$$

Since during a solar flare the X-ray energy is dominant enough to overcome the contribution of L-$\alpha$ and EUV, we take only the contribution of solar X-ray flux to ionize the D-region durig solar flare for this ab-initio model. Now, using Eq. (1.21) from Chapman's ionization formula for X-ray flux ($\phi_{xr}$), the expression for ionization rate due to contribution from solar X-ray ($q_{xr}(t)$) can be written as,

$$q_{xr}(t) = \frac{C\phi_{xr}(t)}{eH}\cos\chi(t). \tag{2.2}$$

So, supplying the temporal profiles of $\chi(t)$ and $\phi_{xr}(t)$ from geometry and satellite data respectively can simply produce the $q_{xr}(t)$.

Now, in the time varying ECE (Eq. (2.1)), the quadratic term $-\alpha_{eff}N_e^2$ introduces nonlinearity, meaning solutions cannot generally be written in closed form when $q_{xr}(t)$ varies with time. This motivates a numerical approach. So, in order to solve the Eq. (2.1), we used the Eulerian interpolation method (EIM). For it, let $t_j = t_0 + j\delta t$ and $N^j \approx N(t_j)$. So, the explicit Euler update for Eq. (1.16) is

$$N_e^{j+1} = N_e^j + \delta t\left[\frac{q_{xr}^j}{1+\lambda^j} - \alpha_{eff}^j\,(N_e^j)^2\right], \tag{2.3}$$

with $q_{xr}^j \equiv q_{xr}(t_j)$ & $N_e^j \equiv N_e(t_j)$ and $j = 0, 1, 2, ...$ etc. Since the time resolution of $\phi_{xr}$ data available for scientific use is $\delta t = 2$ sec, EIM is capable of some good quality output. Here the initial $N_e(t_0)$ condition is adopted from typical quiet-day profile, however the model output hardly depends on this value. Now, the EIM ensures rapid computation of $N_e(t)$ for different case studies.

## 2.3 Selection of Solar Flares and Inputs to the Model

In order to construct the model inputs and examine the D-region electron density ($N_e$) response, three solar flares from different intensity classes were selected. Details of those chosen three solar flares are listed in Table 2.1. The solar X-ray data and D-region ionospheric input parameters are obtained accordingly.

Table 2.1: Details of the solar flares with the starting, peak and ending times are from GOES soft X-ray observations (0.1-0.8 nm).

| Flare Class | Date | Start (UT) | Peak (UT) | End (UT) |
|---|---|---|---|---|
| C5.2 | 24 February 2014 | 21:20 | 21:37 | 22:24 |
| M5.2 | 4 February 2014 | 04:51 | 05:17 | 05:36 |
| X4.9 | 25 February 2014 | 00:02 | 00:24 | 00:40 |

### 2.3.1 Solar X-ray Data

Solar soft X-ray flux data, $\phi_{xr}(t)$ (in $\mathrm{W\,m^{-2}}$), were obtained from the X-ray Sensor (XRS) onboard the GOES satellites operated by NOAA. The present model uses the band-integrated GOES soft X-ray flux (0.1-0.8 nm) as the solar-flare input rather than resolving the incident spectrum into individual wavelength bins. Consequently, spectral-hardness-dependent changes in atmospheric absorption and ionization are not explicitly represented. The adopted formulation provides a first-order description of flare-driven ionization, while detailed spectral modelling remains a possible extension.

In the present work, the GOES X-ray flux serves as the primary input for computing the ionization rate $q_{xr}(t)$ in the D-region. The temporal variation of $\phi_{xr}(t)$ directly governs the production term in the Electron Continuity Equation (ECE), thereby controlling the evolution of electron density $N_e(t)$ during solar flare events. Thus, the accuracy of $N_e$ profiles critically depends on the fidelity of the X-ray flux measurements.

### 2.3.2 D-region Ionospheric Parameters

Since the negative ion contribution is negligible at the chosen altitude ($h$=74 km), we assume $\lambda(t) = 0$. The effective recombination coefficient ($\alpha_{eff}$) profile is adopted from Basak and Chakrabarti (2013), where it was derived using sub-ionospheric VLF signal amplitude observations. Although $\alpha_{eff}$ is known to exhibit annual and geographical variability, this first-order approximation is considered adequate for the present analysis. The values of scale height ($H$) and number of ions produced by absorbing unit quantity of solar incoming radiation ($C$) are taken from Chapman (1931) and Mitra (1952).

We carefully avoided the low and high latitudes and focused on studying the mid-latitudes only since the mid-latitude is much more stable and our electron continuity-based model was absolutely initial stage at this point. Hence our study was confined in between $30^\circ$ and $60^\circ$ latitudes in both the hemispheres. For simplified understanding, we have used $60^\circ$N latitude as N60, $60^\circ$S latitude as S60 and so-on in the figures throughout the thesis.

## 2.4 Temporal Evolution of D-region Electron Density

We started with computation of the temporal evolution of the $N_e$ profiles during these three chosen solar flares (C, M and X class) over the mid-latitudes of northern and southern hemispheres at a fixed altitude of $h$=74 km. Figure 2.1 presents the temporal evolution of $N_e$. We carefully selected those longitudes where the corresponding solar flare maxima has occurred at 12 noon local time in order to maintain similarity, however, it is possible to study the $N_e$ response over any longitude wherever the solar flare occurred in day time. The results clearly demonstrate that both the magnitude and temporal profile of $N_e$ enhancements are strongly dependent on the flare intensity ($\phi_{xr}$) and latitude.

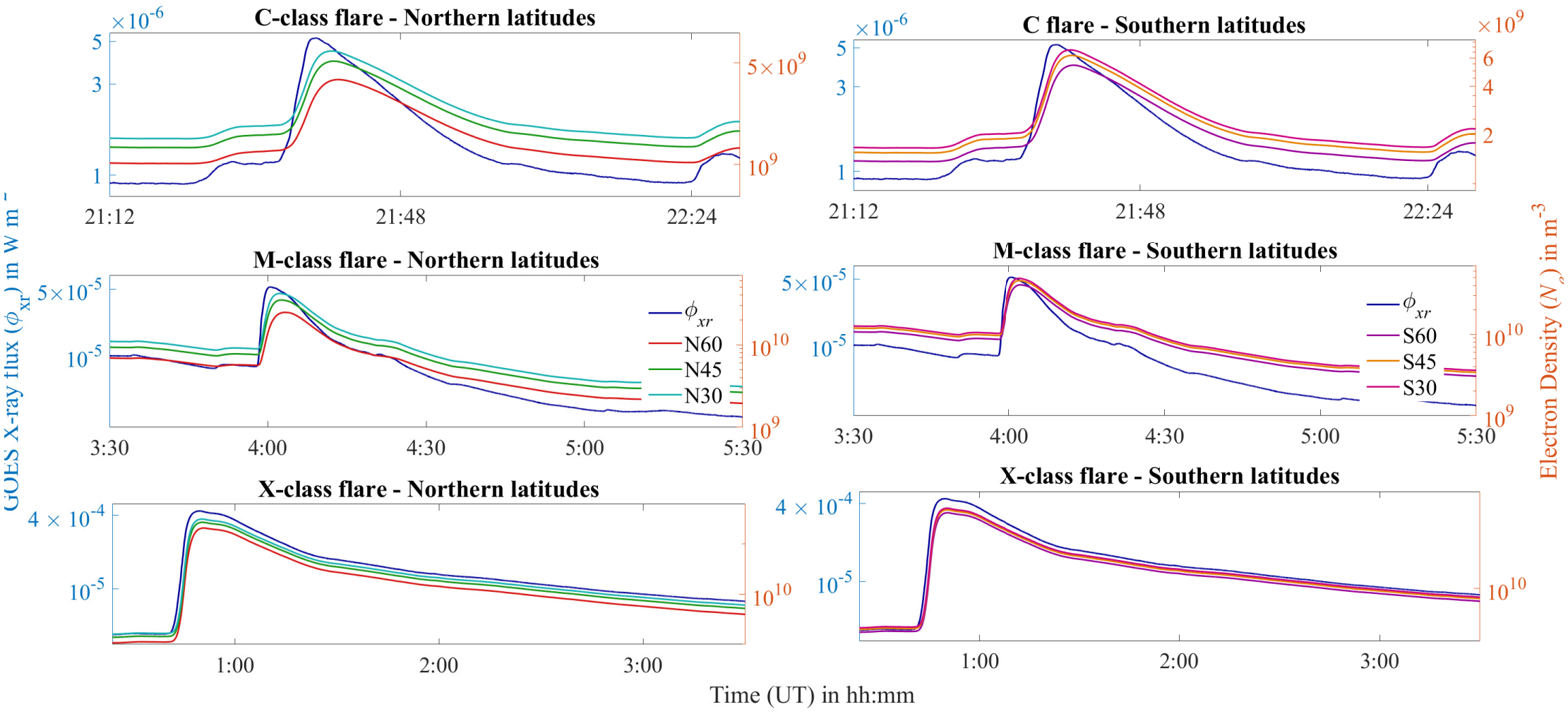

Figure 2.1: Temporal profiles of D-region electron density ($N_e$) during three different classes of solar flares over six chosen latitudes (adopted from Chakraborty and Basak (2020)).

For the C-class flare event, the background $N_e$ is $\sim 10^8$ $m^{-3}$. At flare maximum, $N_e$ increases by nearly an order of magnitude, reaching $\sim 10^9$ $m^{-3}$. The maximum peak $N_e$ value ($N_{e,max}$) is recorded at 30°S, which is $7 \times 10^9$ $m^{-3}$. At 60°N the peak value is about $4 \times 10^9$ $m^{-3}$, whereas at 60°S it remains closer to $5 \times 10^9$ $m^{-3}$. Hence a gradual decay in $N_{e,max}$ is observed with moving away from 30°S in both northern and southern directions Similarly, for the M5.2 flare, the quiet-time $N_e$ of $\sim 7 \times 10^9$ $m^{-3}$ rises sharply to $\sim 5 \times 10^{10}$ $m^{-3}$. At southern mid-latitudes, the maximum reaches at 30°S, compared with $\sim 2 \times 10^{10}$ $m^{-3}$ in the 60°N. For the X4.9 flare, the enhancement is strongest. From a quiet-time baseline of $\sim 1 \times 10^9$ $m^{-3}$, the peak density increases by nearly two orders of magnitude, reaching $\sim 3 \times 10^{10}$ $m^{-3}$. Again at 30°S, the maximum $N_e$ is recorded, while at 60°S and 30°N it is reduced to $\sim 2.5 \times 10^{10}$ $m^{-3}$ and $\sim 2 \times 10^{10}$ $m^{-3}$. The recovery is also faster than for weaker events, as ionization dominates over recombination and attachment. Also, the time at when the $N_{e,max}$ took place is different among latitudes.

All three solar flares were selected from events occurring in the month of February in order to minimize annual asymmetries. During this period, solar radiation is incident at a larger $\chi$ in the northern high latitudes compared to the corresponding southern latitudes. This difference in $\chi$ accounts for the systematic variation observed in the electron density with latitude.

These results confirm two key trends: (i) peak $N_e$ scales with flare class, and (ii) the enhancement is modulated by $\chi$, producing latitudinal and hemispherical asymmetries. The modeled values agree well with previous reports of flare-driven

D-region densities in the range $10^8$-$10^{10}$ $m^{-3}$ (e.g., Thomson et al. 2007; Žigman et al. 2007; Basak and Chakrabarti 2013; Palit et al. 2015, etc. ).

## 2.5 Annual Variations of D-region Electron Density

Our earlier investigation of the temporal evolution of $N_e$ profiles revealed a strong dependence on the $\chi$, highlighting its significant role in ionospheric behavior. As the $\chi$ (Sun closer to zenith), the ionization rate increases, leading to higher $N_e$, whereas larger $\chi$s reduce the effective solar irradiance reaching the ionosphere Mitra (1974) and Ratcliffe (1972).

To systematically investigate the annual and hemispherical dependence of $N_e$, we assumed the occurrence of the same solar flare every day at a fixed time throughout the year at the longitude corresponding to the maximum observed flare intensity recorded at 12 noon local time. This approach isolates the effects of longitudinal variation while computing the annual and temporal variability of $N_e$. To visualize these effects we plotted the $N_e$ as a function of time of day ($t$) and day of year ($DoY$) for northern and southern hemispheric latitudes in Figs. 2.2 and 2.3 respectively for the three chosen solar flares. The blank parts on those figures represents the nighttime ($\chi(t) > 85^\circ$[1]), when $N_e$ is not computed due to D-regiom being vanished at night.

The results show a pronounced hemispherical asymmetry. In the northern hemisphere (Fig. 2.2), the same solar flare produces the highest $N_e$ values around the middle of the year (June-July) ($\sim 7 \times 10^9, 5 \times 10^{10}, 3 \times 10^{10}$, $m^{-3}$ for C, M and X classes of flares respectively), coinciding with the period of summer season ( i.e., minimum $\chi$) at northern latitudes. Conversely, at the beginning (January-February) and end of the year (November-December), $N_e$ is significantly lower ($\sim 4 \times 10^9, 2.5 \times 10^{10}, 1.7 \times 10^{11}$, $m^{-3}$ for C, M and X classes of flares respectively) due to the larger $\chi$s during winter season. In contrast, the southern hemisphere (Fig. 2.3) exhibits the opposite trend. $N_e$ peaks at the beginning and end of the year when the solar radiation is more perpendicular to the southern latitudes and is lower during the mid-year months. This pattern reflects the geometric and annual modulation of $N_e$ for a similar solar solar flares on each hemisphere.

Latitudinal variations further modulate $N_e$. Higher latitudes experience greater annual fluctuations due to larger $\chi$ variations, while lower latitudes show smaller annual dependence. For example, in $60^\circ$N & $60^\circ$S latitude, $N_e$ varies from $\sim 3 \times 10^9$ to $6 \times 10^9$ $m^{-3}$ from winter to summer season. The same at $30^\circ$N & $30^\circ$S is from $\sim 4 \times 10^9$ to $7 \times 10^9$ $m^{-3}$. Thus, the $N_e$ peaks values are also similar in both the hemisphere, just their timmings are different. This study reports that the annual amplitude of $N_e$ variations increases with latitude and that the ionosphere responds asymmetrically in the two hemispheres due to the tilt of Earth's axis.

[1] In ionospheric studies, a solar zenith angle ($\chi$) greater than $85^\circ$ is effectively treated as nighttime conditions. Therefore, $N_e$ calculations are restricted to $\chi < 85^\circ$.(Mitra 1974)

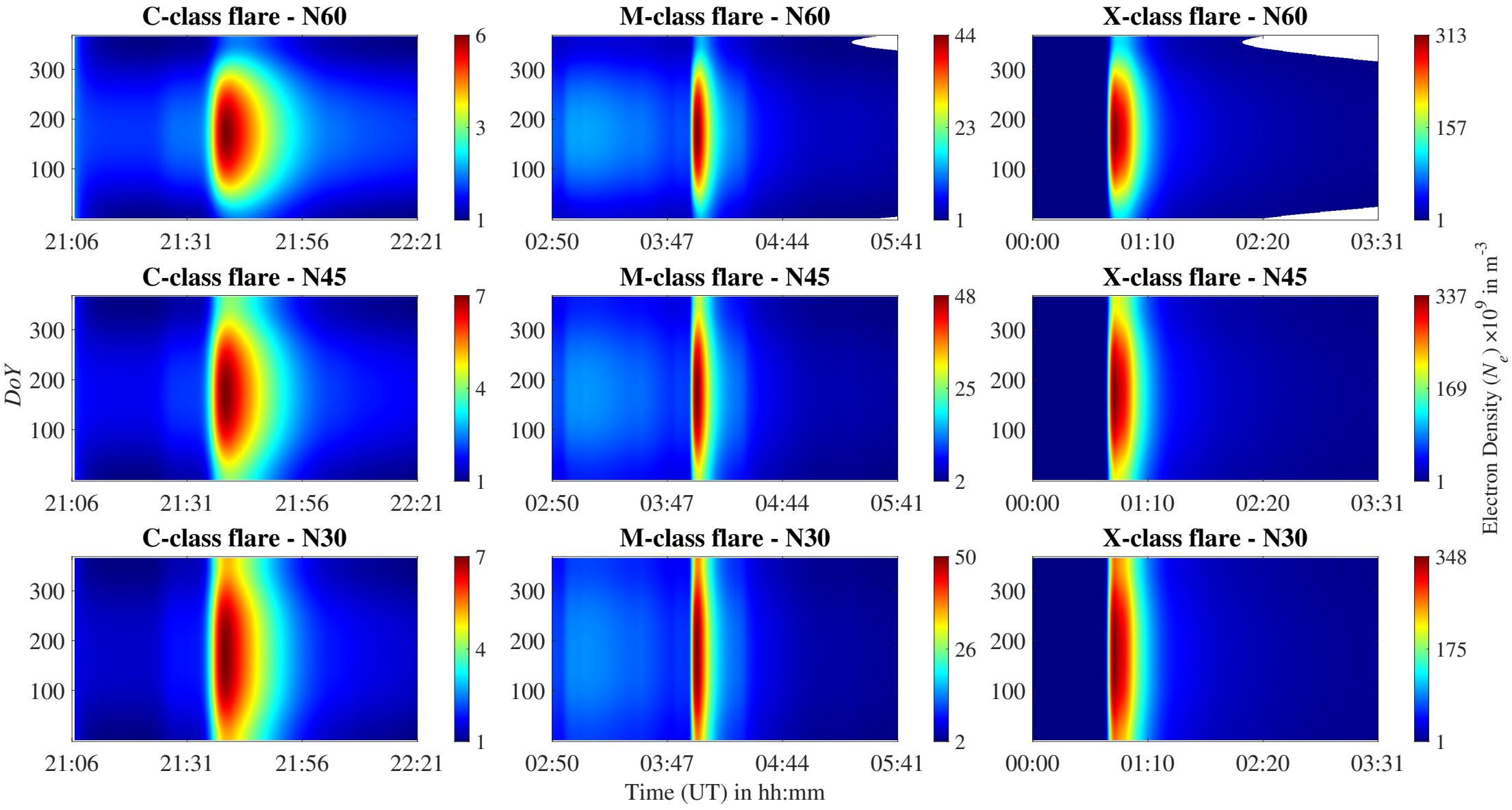

Figure 2.2: Annual variations of D-region electron density ($N_e$) during three different classes of solar flares over northern hemispheric latitudes (adopted from Chakraborty and Basak (2020)).

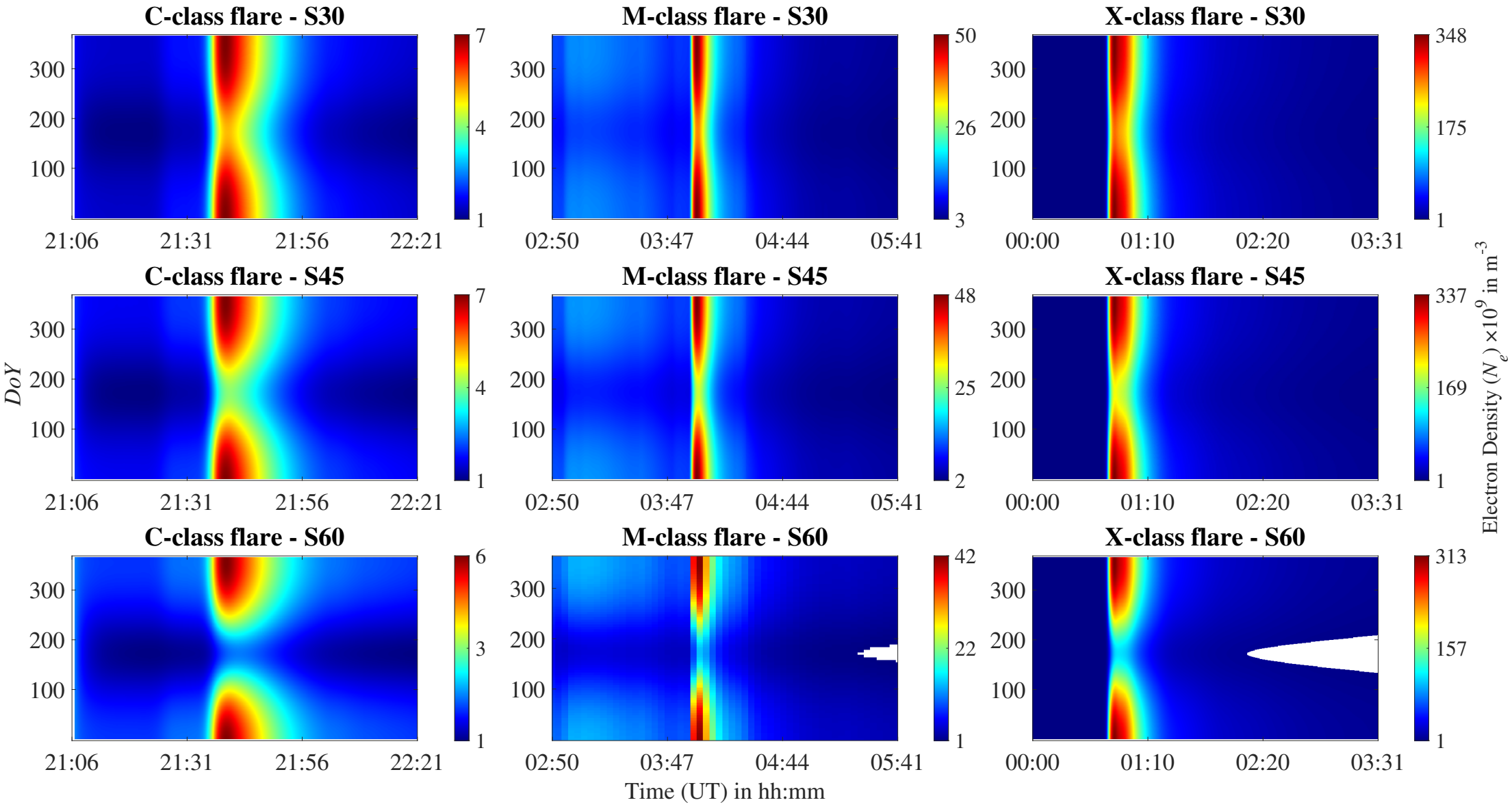

Figure 2.3: Annual variations of D-region electron density ($N_e$) during three different classes of solar flares over southern hemispheric latitudes (adopted from Chakraborty and Basak (2020)).

## 2.6 Global Profiles of D-region Electron Density

The global profile of $N_e$ reveals clear spatial variations in response to solar flare activity. We plotted global profiles of $N_e$ at the time when maximum solar X-ray outburst occurred ($\phi_{xr} = \phi_{xr,max}$) for the three chosen solar flares in Fig. 2.4. It is observed that, over the longitudes where the maximum X-ray outburst occurred around local noon, $N_e$ values attained their highest magnitudes. For example, the C-class flare records $N_{e,max} = 5 \times 10^9$ $m^{-3}$ over $\sim 135^\circ$W longitude, where the $\phi_{xr,max}$ is recorded at around 12 noon local time, and the same at $\sim 45^\circ$W is $2 \times 10^9$ $m^{-3}$. This trend is cnsistant for all the three solar flares of different classes. This phenomena of $N_{e,max}$ being recorded over such longitude is in consistent with the minimal $\chi$ and maximum direct solar irradiance. Moving progressively eastward and westward from this longitude, $N_e$ gradually decreased, reflecting the increase in $\chi$ and the consequent reduction in ionizing photon flux.

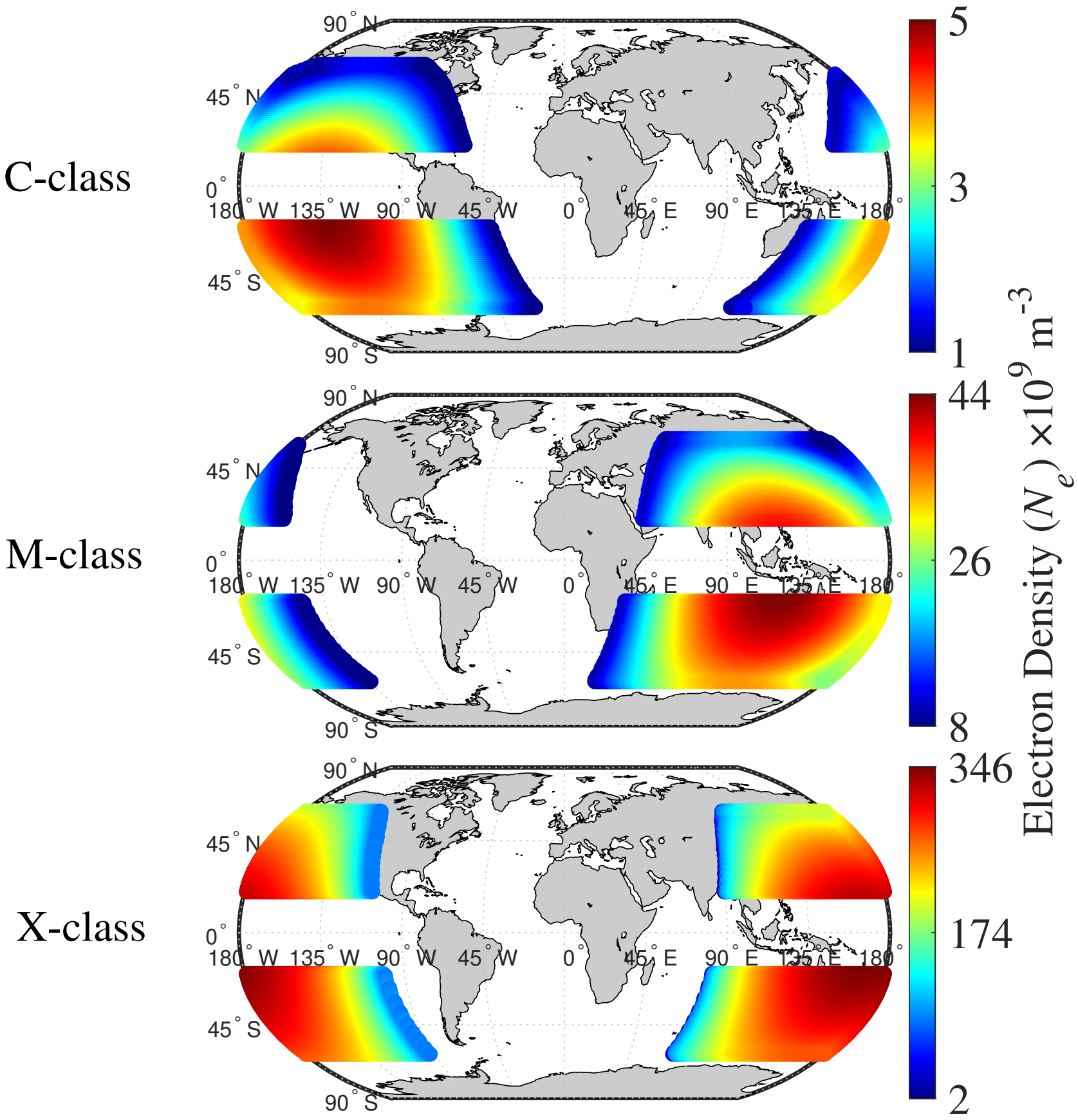

Figure 2.4: Global profiles of D-region electron density ($N_e$) during three different classes of solar flares at the time of maximum X-ray outburst (adopted from Chakraborty and Basak (2020)).

Latitudinal variations were also evident, aligning with earlier results. The maximum $N_e$ was recorded near $30^\circ$S latitude. This is because during February (when these three chosen solar flares occurred), when solar radiation is nearly perpendicular at those latitudes, it enhances ionization efficiency. Similar trends are also observed in this global profile as well. $60^\circ$N recorded $N_{e,max} = 2 \times 10^9$ $\mathrm{m}^{-3}$ over mid noon lngitude, whereas the same over $60^\circ$S is $3.5 \times 10^9$ $\mathrm{m}^{-3}$ for the C-class solar flare. Hence, because of this more perpendicular solar radiation over southern mid latitudes, northern high latitudes records less $N_e$ during solar flares.

As discussed earlier, for the purposes of this study, we intentionally neglected the lower latitudes, owing to its more complex chemical and dynamical processes. Nonetheless, the observed global trends allow for qualitative prediction, given the relatively negligible ionization sources other than the sun compared to mid-latitudes.

The results presented in this chapter constitute the first set of outcomes obtained from the electron continuity-based numerical model developed in this thesis. By solving the time-dependent ECE under solar flare conditions, we have successfully reproduced the temporal, annual, and global variability of $N_e$, highlighting the dominant role of solar X-ray flux and $\chi$ in governing ionospheric response. The analysis demonstrates that the model is capable of capturing key physical characteristics of the D-region, including flare-induced enhancements, hemispherical asymmetries, and latitude-dependent variations. The agreement of the simulated $N_e$ values with previously reported observational and theoretical results further validates the robustness of the modeling approach at this stage. More importantly, this chapter establishes the fundamental framework upon which the subsequent developments of this thesis are built. The ability to reliably compute $N_e(t)$ from first principles provides the essential basis for exploring more complex aspects of D-region ionospheric dynamics, including response time delays, altitude-dependent behavior, and coupling with radio wave propagation models. Thus, this chapter not only presents the initial validation of the electron continuity-based model but also lays the groundwork for the advanced and integrated modeling efforts discussed in the following chapters.

# 3. D-Region Electron Density Response Time Delay During Solar Flares ($\Delta t$)

## 3.1 Introduction

The ionosphere exhibits a characteristically laggy response to sudden changes in solar forcing, particularly during solar flares. This delayed behavior arises because different ionospheric constituents such as electrons, positive ions, and negative ions respond to enhanced ionization at distinct reaction time scales, depending on their densities and recombination rates. Consequently, even though the incident solar X-ray flux increases almost instantaneously, the ionospheric electron density does not follow immediately but instead evolves with a measurable delay.

Many researchers have studied the response delay in VLF amplitude or phase perturbations caused by solar flares. For example, Basak and Chakrabarti (2013) quantified how the peak of VLF amplitude occurs later than the peak X-ray flux, and showed that the response delay is correlated with $\chi$ and flare magnitude. Hayes et al. (2021) carried out a large statistical study (334 solar flare events) using GOES X-ray observations and VLF amplitudes, investigating the characteristic time delay between X-ray peaks and VLF response. These studies consistently reported measurable delays, typically ranging from a few seconds to several minutes, between the onset of solar flare X-rays and the maximum ionospheric response.

In this chapter we adopt a different, more direct approach, rather than inferring delays from VLF amplitude or phase signals, which are proxies with complications (propagation effects, reflection height shifts, etc.). We compute for the first time the time delay in the electron density response itself during solar flares. This is accomplished by solving the ECE (Eq. 2.1) during solar flare events. The ECE balances ionization (source) and loss (recombination, attachment) terms, allowing us to calculate how rapidly the electron density increases toward its new flare-driven steady (or quasi-steady) state. This method yields a more physically explicit estimate of the response delay, reducing uncertainties associated with signal propagation and providing insight into the kinetics of ionization and recombination in the D-region ionosphere.

## 3.2 Concept of Electron Density Response Time Delay

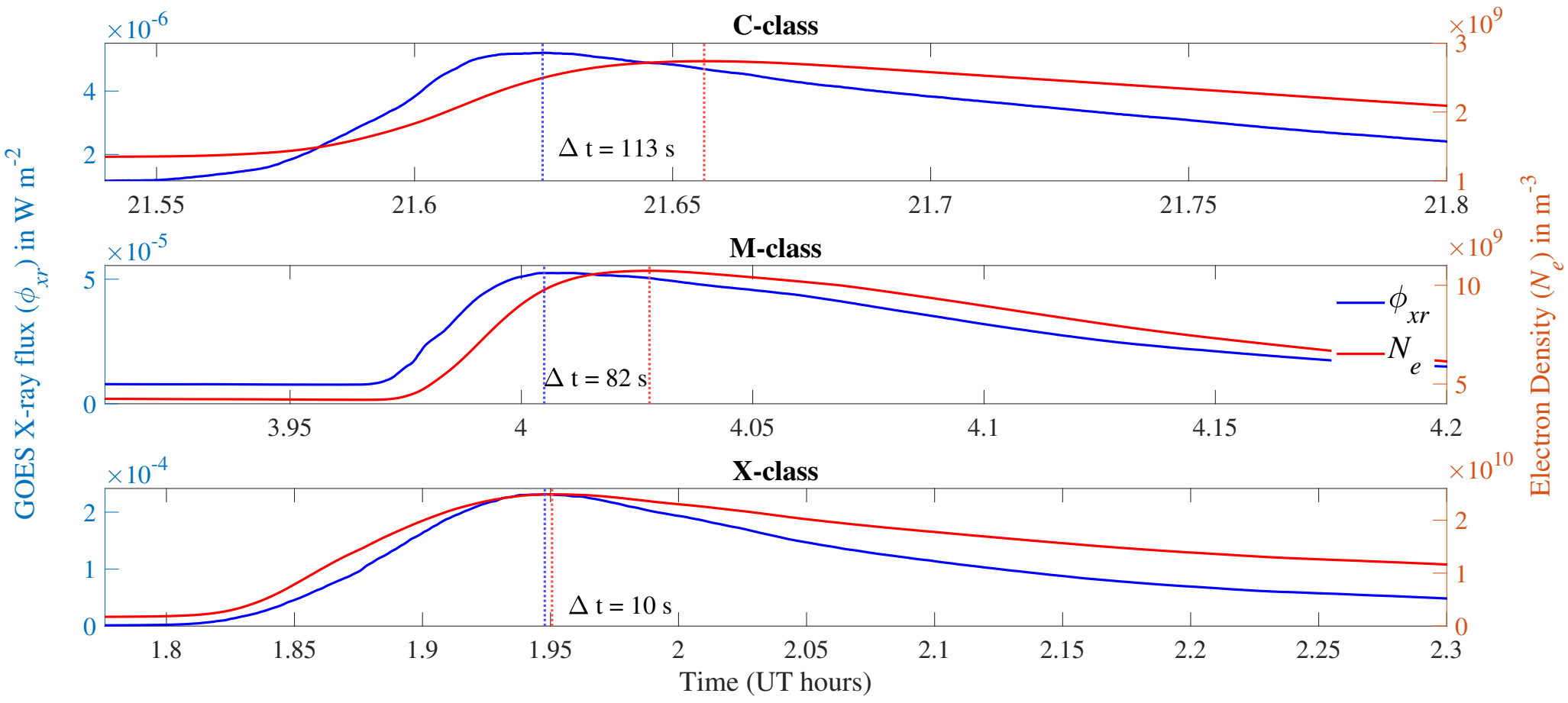

Figure 3.1: Concept of $\Delta t$ ($\Delta t$) during three different classes of solar flares over a fix latitude of $60°$N at $h$=74km.

During solar flare, the $N_e$ profile closely follow the same of $\phi_{xr}$. But their time of occurrence is not instantaneous. For better understanding we have chose three solar flares of different classes and plotted their $N_e$ values at a fixed latitude of $60°$N alongside their corresponding $\phi_{xr}$ in Fig. 3.1. As shown in that Fig. 3.1, the occurrence time of the peak solar X-ray flux ($t_{\phi_{xr,max}}$) does not coincide with the time of the peak electron density ($t_{N_{e,max}}$) in any of the studied cases. It is consistently observed that the peak in $N_e$ lags behind the corresponding peak in $\phi_{xr}$. To quantify this behavior, we define the D-region electron density response time delay during solar flare ($\Delta t$) as the difference between these two peak times:

$$\Delta t = t_{N_{e,max}} - t_{\phi_{\mathrm{xr,max}}}. \tag{3.1}$$

It is also worth mentioning that the $\Delta t$ changes with the intensity of the flare. As it is shown in the Fig. 3.1, values of $\Delta t$ are 113 s, 82 s and 10 s for the chosen C, M and X-classes of solar flares respectively and this trend is consistent. We have a detailed discussion follows about this trend later in this thesis.

In a similar context, earlier studies have predominantly characterized ionospheric response delays by examining perturbations in VLF signal amplitudes (e.g., Žigman et al. 2007; Basak and Chakrabarti 2013; Palit et al. 2015, etc.), which act as indirect diagnostics of electron density changes in the D-region. While this approach has been widely adopted, the VLF response is influenced not only by variations in electron density but also by propagation effects, waveguide conditions, and mode interference, which can obscure the direct plasma processes at play. In contrast, the present study introduces, for the first time, a definition and analysis of the time delay parameter in terms of the simulated $N_e$ response itself. Since $N_e$ directly reflects the balance between ionization and recombination processes, this approach provides a more fundamental and physically grounded measure of the ionospheric response time, independent of propagation-related artifacts. Consequently, the electron-density-based delay offers clearer insight into the intrinsic dynamics of the D-region during solar flares.

## 3.3 Possible Reasons of Delay in D-Region Electron Density Response

The lag between the peaks of $N_e$ and $\phi_{xr}$ arises from the complex kinetics in the ionosphere, especially the D-region, where multiple ionization and loss processes each have their own characteristic time scales. When a solar flare boosts the X-ray flux, photo-ionization of neutral atmospheric constituents (e.g. $N_2$, $O_2$, and minor species) increases nearly instantaneously, producing free electrons and ions. However, $N_e$ does not jump immediately to its maximum because losses (recombination, attachment, detachment) act to remove or neutralize these charged particles, and these loss processes proceed at finite rates.

For example, the dissociative recombination, wherein molecular ions such as $O_2^+$ or $NO^+$ recombine with electrons, has rate coefficients dependent on ambient electron density, electron temperature, and composition. At D-region altitudes, recombination rates can be limiting, so $N_e$ builds up only gradually after ionization increases. Empirical modeling shows delays on the order of seconds to minutes depending on altitude and ambient densities, consistent with findings on electron loss rates in the D-region after flares Nina and Čadež (2021).

Similarly, the attachment to neutrals removes free electrons by binding them into negative ions; detachment processes (which release electrons back from negative ions) also occur. These processes depend strongly on neutral gas density, which is high at lower altitudes. Thus attachment/detachment slows the growth of the free electron population following an ionizing event, as confirmed by recombination and loss rate studies Nina and Čadež (2021).

Mitra (1974), Schunk and Nagy (2009), Nina et al. (2012), Basak and Chakrabarti (2013), and Briand et al. (2022) etc. have shown explicitly that electron loss processes introduce a “sluggishness” or relaxation time in the D-region response, and under simplified assumptions derive an approximate expression for the delay-

$$\Delta t \approx \frac{1}{2\alpha_{eff} N_e}. \tag{3.2}$$

Nina and Čadež (2021) also examines how recombination dominates the decay phase of the electron density increase, deriving loss rate coefficients and their temporal variations that show recombination becomes the limiting term for how fast $N_e$ can rise to or fall from its peak.

In summary, even though the flare’s photon input is nearly instantaneous, the ionospheric response is mediated by slower removal processes. These set the characteristic lag between the photon flux peak and the electron density peak, which we quantify via $\Delta t$.

## 3.4 Electron Density Response Time Delay from Simulated Electron Density Profiles

In the preceding chapter, the temporal evolution of the electron density ($N_e$) across different geomagnetic mid-latitudes during solar flare events was examined in order to investigate the dynamical behavior of the lower ionosphere. As evident from Fig. 2.1, the time corresponding to the maximum electron density ($t_{N_{e,max}}$) varies appreciably with latitude for the same solar flare, indicating a distinct latitudinal dependency of $\Delta t$. Such a dependency arises due to variations in $\chi$, background ionization rate, and recombination efficiency, all of which influence the ionization-recombination balance within the D-region plasma.

Table 3.1: Values of $\Delta t$ in seconds across different latitudes for three solar flares of different classes.

| **Flare Class** | $60^\circ$**N** | $45^\circ$**N** | $30^\circ$**N** | $30^\circ$**S** | $45^\circ$**S** | $60^\circ$**S** |
| --- | --- | --- | --- | --- | --- | --- |
| C5.2 | 168 | 142 | 117 | 106 | 115 | 127 |
| M5.2 | 172 | 127 | 96 | 80 | 86 | 93 |
| X4.9 | 48 | 32 | 22 | 16 | 21 | 26 |

The computed values of $\Delta t$ for the three representative solar flare events listed in Table 2.1 are presented in Table 3.1. Quantitatively, $\Delta t$ increases systematically with latitude, rising from approximately 106 s near the $30^\circ$S to about 127 s at higher latitudes ($\sim 60^\circ$S) for the C5.2 class of flare. Same in northern hemisphere varied from 117 s to 168 s in between $30^\circ$N and $60^\circ$S. However, for the X4.9 class flare these changes were from 16 s to 26 s in southern hemisphere and 22 s to 48 s in northern hemisphere. Hence, it was evident that depending on the flare class and seasonal (to be more precise; annual) illumination $\Delta t$ value varies significantly . The X4.9-class flare exhibits the smallest $\Delta t$ due to its intense ionizing radiation, whereas the C5.2-class flare shows comparatively larger delays, particularly during winter when the solar zenith angle ($\chi$) is high and photo-ionization efficiency is reduced.

This observed pattern implies that the lower ionosphere at higher latitudes responds more gradually to flare-induced radiation, as the reduced solar flux and enhanced ion-molecule recombination processes retard the attainment of ionization equilibrium.

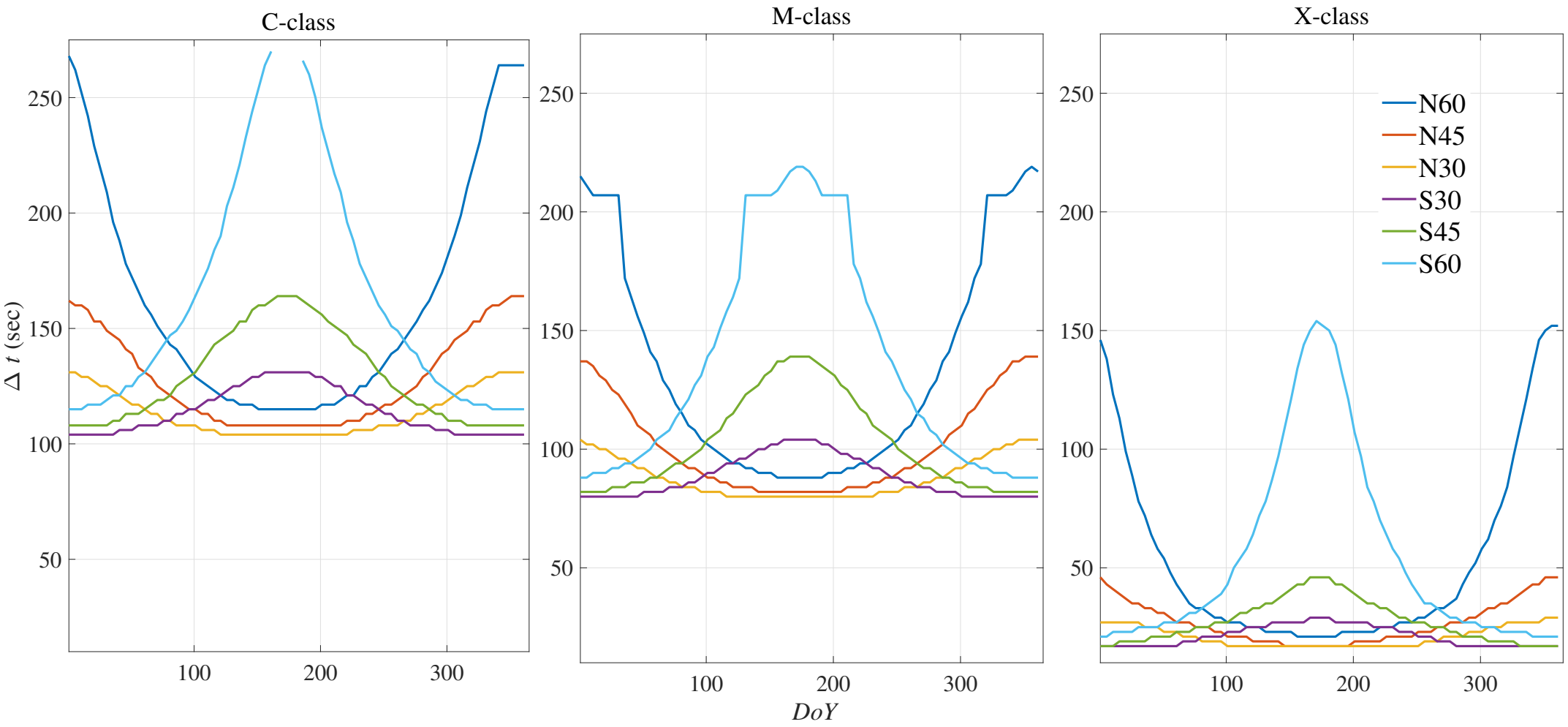

Figure 3.2: Annual variations of $\Delta t$ during three different classes of solar flares over six chosen latitudes (adopted from Chakraborty et al. (2022a)).

## 3.5 Annual Variation of Electron Density Response Time Delay

From the previous discussion, it was clear that $\Delta t$ has a notable amount of dependency on $\chi$, which led us to investigate the annual behavior of $\Delta t$. We found that the annual dependency of $\Delta t$ exhibits a distinct hemispheric pattern, as shown in Fig. 3.2. The values of $\Delta t$ are found to be higher during local winter and lower during local summer across all three flare classes. This behavior arises primarily due to the annual modulation of $\chi$, which controls the intensity of ionizing radiation incident on the lower ionosphere. During the winter months, when the solar radiation is more oblique, the effective ionizing flux is considerably reduced, resulting in slower photo-ionization and longer relaxation times. Consequently, $\Delta t$ attains its maximum values near mid-year for southern hemispheric latitudes and near the beginning or end of the year for northern hemispheric latitudes.

The magnitude of annual modulation becomes more prominent with increasing latitude. For example, in the C-class and M-class flare cases, $\Delta t$ varies from approximately 100-120 s during summer to more than 250 s during winter at $60^\circ$ S and $60^\circ$ N, respectively. In contrast, equatorial and low-latitude regions exhibit only minor annual fluctuations, typically within 15-30 s. For the X-class flare, the annual contrast in $\Delta t$ is comparatively weaker owing to the dominant ionizing flux of the event, which compensates for the variation in solar illumination.

## 3.6 Quantitative Analysis of Electron Density Response Time Delay vs Peak X-Ray Flux

From our earlier analysis, it was evident that $\Delta t$ exhibits a notable dependence on both latitude and the peak solar X-ray flux intensity ($\phi_{xr,max}$). However, with only three solar flares considered previously, it was not possible to establish a statistically reliable relationship between $\Delta t$ and $\phi_{xr,max}$. Earlier investigations, such as Basak and Chakrabarti (2013), reported a negative correlation between the VLF amplitude response time delay and $\phi_{xr,max}$, though their findings were limited to 20 solar flares observed along a fixed signal propagation path. In contrast, our present simulation framework allows computation of $\Delta t$ at any chosen geographic coordinate, enabling a broader and more comprehensive evaluation of the $\Delta t$–$\phi_{xr,max}$ relationship. For this purpose, a total of 455 solar flares belonging to three different classes were selected, occurring during the months of January and February between the years 2011 and 2016. Among those 455 solar flares 378 belong to C-class, 74 belong to M-class and 3 belong to X-class. It is well known that C-class solar flares occur far more frequently than higher-intensity events, while the probability of an X-class flare is comparatively very low. This inherent difference in occurrence likelihood accounts for the significant variation in the number of solar flares recorded across the different classes. The selection of these two months was deliberate, aiming to minimize the influence of annual variability on the $\Delta t$–$\phi_{xr,max}$ relationship. All $\Delta t$ values were computed at 12:00 local noon to maintain temporal uniformity across the data set. The initial outcomes, representing the variation of $\Delta t$ with $\phi_{xr,max}$ for all 455 solar flares across six latitudinal points, are presented in Fig. 3.3.

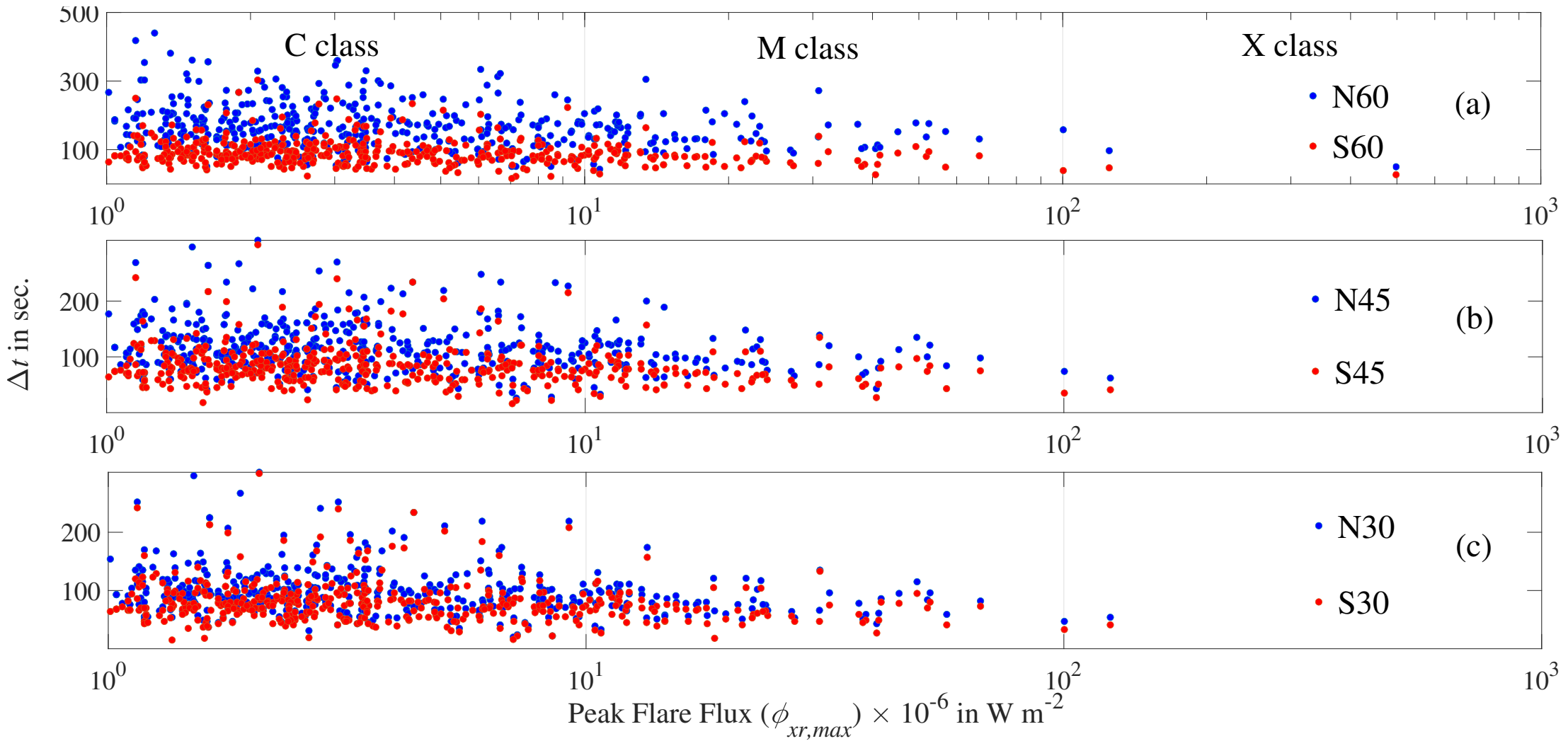

Figure 3.3: Variations of $\Delta t$ with peak solar X-ray flux ($\phi_{xr,max}$) during 455 solar flares of three different classes of over six chosen latitudes (adopted from Chakraborty et al. (2022a)).

We report that the $\Delta t$ values exhibit a nearly stochastic nature and appear dispersed for a given latitude, i.e., $\Delta t$ values corresponding to similar $\phi_{xr,max}$ often span a range of magnitudes. However, the degree of this dispersion decreases with increasing $\phi_{xr,max}$. For instance, $\Delta t$ varies between approximately 50–440 s for a C1.2-class flare, while it reduces to about 50–240 s for an M2.1-class flare at $60^\circ$N (Fig. 3.3). A similar trend in the $\Delta t$–$\phi_{xr,max}$ relationship was also observed by Basak and Chakrabarti (2013), though their study included far fewer solar flares. The $\Delta t$ values reported by Žigman et al. (2007) are also consistent with these findings. This dispersed $\Delta t$–$\phi_{xr,max}$ profile persists across all considered latitudes. Nonetheless, $\Delta t$ values remain measurably distinct for a given solar flare observed at different latitudes. For example, for a C9.0-class flare, $\Delta t$ is found to be 71 s, 84 s, and 129 s over $30^\circ$N, $45^\circ$N, and $60^\circ$N, respectively. The $\Delta t$ values at $60^\circ$N, $45^\circ$N, and $30^\circ$N are generally higher than those at their southern counterparts ($30^\circ$S, $45^\circ$S, and $30^\circ$S, respectively). Earlier, in Chakraborty and Basak (2020) we have reported similar latitudinal asymmetry in $\Delta t$, though our analysis was limited to only three flares occurring in January and February. The difference between the $\Delta t$–$\phi_{xr,max}$ profiles of $60^\circ$N & $60^\circ$S is the largest, whereas that for $30^\circ$N & $30^\circ$S is the smallest. For instance, 78 s and 21 s, respectively, for an M3.2-class flare. We thus note that the difference between $\Delta t$–$\phi_{xr,max}$ profiles increases with the latitudinal separation of observation, a trend that holds consistently across C, M, and X class flares.

We observe a dispersed $\Delta t$–$\phi_{xr,max}$ profile rather than a fixed trajectory across all six chosen latitudes. To quantitatively describe this dispersion and its latitudinal dependence, we computed two key parameters: the root mean square (RMS) deviation of $\Delta t$-$\phi_{xr,max}$ profile ($\Delta t_{rms}$) and the gradient of slope of $\Delta t$-$\phi_{xr,max}$ profile ($m$). These parameters provide quantitative insight into the degree of scattering in $\Delta t$ values and how the ionospheric response dynamics vary with latitude. The detailed results and interpretations of $\Delta t_{rms}$ and $m$ are discussed in the following sections.

### 3.6.1 RMS Analysis of Electron Density Response Time Delay vs Peak X-Ray Flux Profiles

To evaluate the overall statistical behavior of $\Delta t$, we followed the standard definition of the root mean square (RMS). For each latitude, all $\Delta t$ values corresponding to the selected solar flares were first squared and summed, then divided by the total number of flares ($n = 455$), and finally the square root of the result was taken. Mathematically, the RMS value of $\Delta t$ for $n$ solar flares is given by

$$\Delta t_{rms} = \sqrt{\frac{1}{n}\sum_{i=1}^{n}(\Delta t_i)^2} \tag{3.3}$$

The same procedure was repeated separately for C- and M-class solar flares across all the chosen latitudes. Due to the extremely low occurrence rate of X-class flares, only three such events were available during the study period; therefore, $\Delta t_{rms}$ was not computed exclusively for this class.

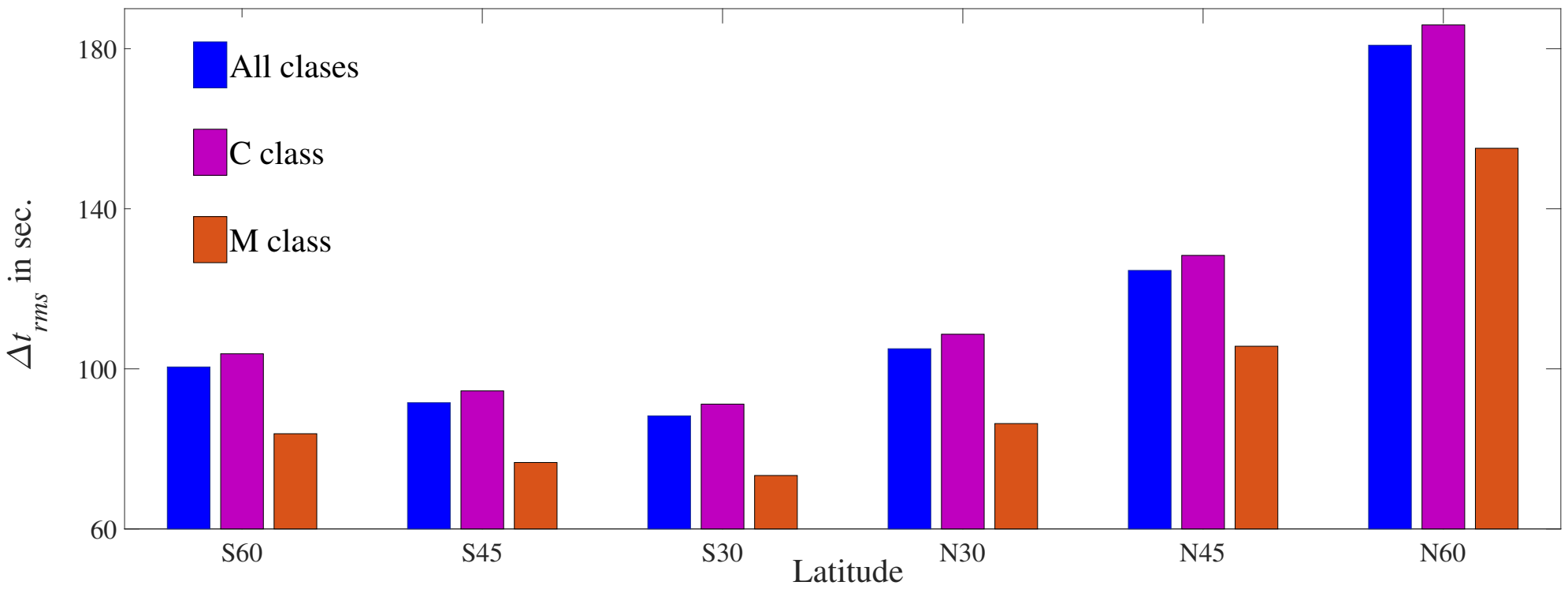

Figure 3.4: RMS values of $\Delta t$ ($\Delta t_{rms}$) for all the solar flares, C-class solar flares and M-class solar flares computed from the $\Delta t$–$\phi_{xr,max}$–profiles (Fig. 3.3) over six chosen latitudes (adopted from Chakraborty et al. (2022a)).

We report the following key observations regarding the variation of $\Delta t_{rms}$ with latitude: (i) $\Delta t_{rms}$ decreases from $60^\circ$S to $30^\circ$S and then increases gradually toward $60^\circ$N. Specifically, for M-class flares, the values are 83.8 s, 76.6 s, 73.3 s, 86.3 s, 105.6 s, and 155.1 s over $60^\circ$S, $45^\circ$S, $30^\circ$S, $30^\circ$N, $45^\circ$N, and $60^\circ$N, respectively. (ii) The rate of increase of $\Delta t_{rms}$ with latitude is relatively higher in the Northern Hemisphere. For instance, the ratios of $\Delta t_{rms}$ between symmetric latitudes (N/S) are 1.8, 1.4, and 1.2 for $60^\circ$, $45^\circ$, and $30^\circ$, respectively, for C-class flares. (iii) The maximum $\Delta t_{rms}$ is observed at $60^\circ$N (180.9 s overall, 185.9 s for C-class, and 155.1 s for M-class flares), while the minimum occurs at $30^\circ$S (88.3 s overall, 91.2 s for C-class, and 73.3 s for M-class flares). (iv) The trends described in (i)–(iii) hold true not only for the overall set of flares but also when C- and M-class flares are analyzed separately. (v) Interestingly, at every latitude, $\Delta t_{rms}$ is found to be higher for C-class flares and lower for M-class flares. For example, over $30^\circ$N, the values are 105.0 s (overall), 108.6 s (C-class), and 86.3 s (M-class). Thus, $\Delta t_{rms}$ provides a quantitative representation of the dispersion pattern in the $\Delta t$–$\phi_{xr,max}$ relationship discussed earlier.

### 3.6.2 Gradient of Slope Analysis of Electron Density Response Time Delay vs Peak X-Ray Flux Profiles

While $\Delta t_{rms}$ provides a gross quantitative measure of the dispersion in the $\Delta t$–$\phi_{xr,max}$ profiles and their latitudinal dependence, it does not fully capture the gradual sparsening of these profiles with increasing $\phi_{xr,max}$ across all latitudes. This sparsening occurs because the lower limit of $\Delta t$ remains nearly constant throughout the range of $\phi_{xr,max}$, whereas the upper limit decreases progressively for higher radiation intensities. To quantify this rate of sparsening, we calculated the gradient of the slope ($m$) of the linear fit to the $\Delta t$–$\log_{10}(\phi_{xr,max})$ profile for each latitude. The slope parameter $m$ was obtained by performing a standard linear regression using an automatic fitting algorithm. In addition to the overall computation using all 455 solar flares, $m$ was also determined separately for C-class and M-class flare subsets to examine class-specific trends.

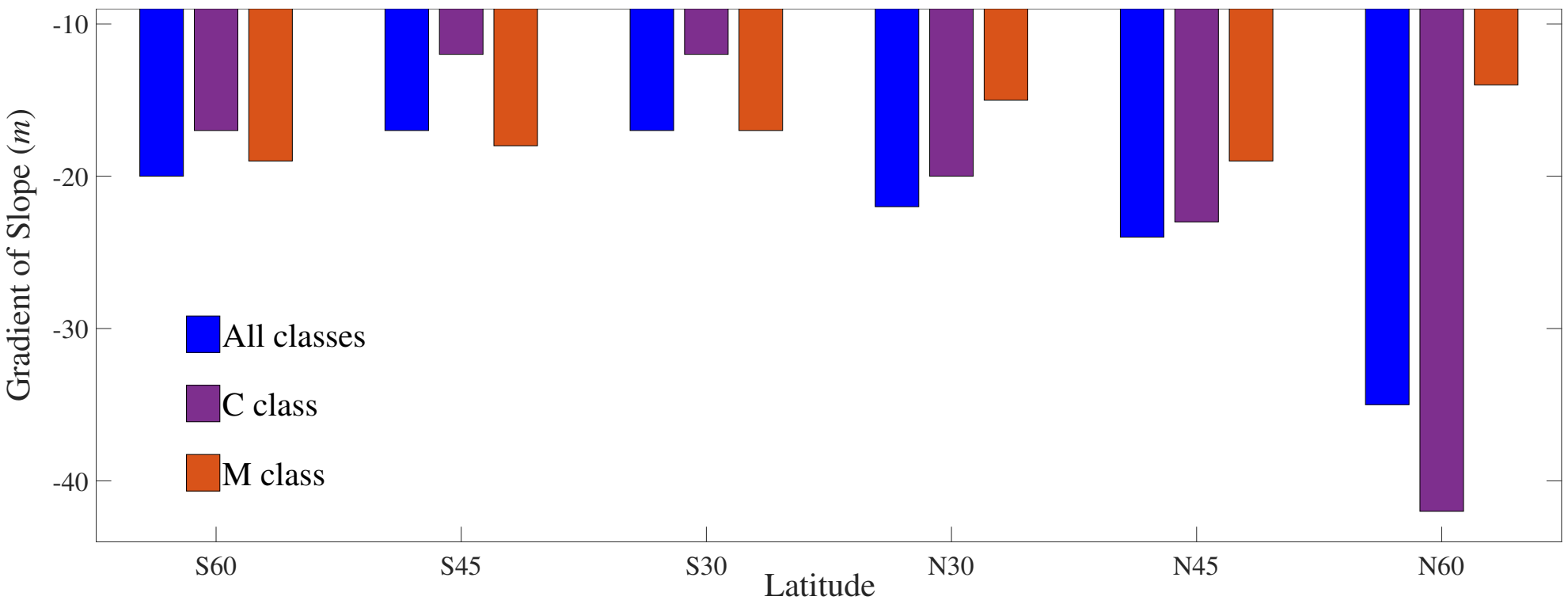

Figure 3.5: Gradient of slope ($m$) for all the solar flares, C-class solar flares and M-class solar flares computed from the $\Delta t$–$\phi_{xr,max}$–profiles (Fig. 3.3) over six chosen latitudes (adopted from Chakraborty et al. (2022a)).

We report the following key observations regarding the variation of the slope parameter ($m$). (i) The values of $m$, computed for all solar flares as well as separately for C and M-class events, are consistently negative across all latitudes (e.g., $m = -22$, $-24$, and $-35$ at $30°$N, $45°$N, and $60°$N, respectively, for all flares; and $m = -20$, $-23$, and $-42$ at the same latitudes for C-class flares). A similar negative slope was also reported by Pandey et al. (2015). (ii) For both the total set of flares and exclusively for C-class flares, the $m$-values follow an opposite trend to that of $\Delta t_{rms}$, i.e., $m$ increases from $60°$S to $30°$S and then decreases toward $60°$N (e.g., $m = -17$, $-12$, $-12$, $-20$, $-23$, and $-42$ over $60°$S, $45°$S, $30°$S, $30°$N, $45°$N, and $60°$N, respectively, for C-class flares). (iii) In contrast, $m$ computed exclusively for M-class flares exhibits a somewhat different trend i.e., it increases from $60°$S to $30°$N, decreases slightly at $45°$N, and reaches its maximum at $60°$N ($m = -19$, $-18$, $-17$, $-15$, $-19$, and $-14$ for $60°$S, $45°$S, $30°$S, $30°$N, $45°$N, and $60°$N, respectively). (iv) Generally, $m$-values computed for all flares combined are smaller in magnitude than those computed exclusively for C-class flares, except at $60°$N.

According to Mitra (1974), Valnicek and Ranzinger (1972), Basak and Chakrabarti (2013), and Palit et al. (2015), the $\Delta t$ is inversely related to the intensity of ionizing radiation, and our finding in (i) confirms this expected behavior. The smaller number of M-class flares (74) compared to C-class flares (378) may have reduced the statistical robustness of the $m$-values obtained for M-class events, possibly explaining the anomalous trend observed in (iii). The correlation coefficients ($r$) for all latitudes lie between $-0.2$ and $-0.1$, indicating a weak but consistent negative correlation between $\Delta t$ and $\phi_{xr,max}$, in agreement with the overall trend of $m$.

### 3.6.3 Latitude Dependencies of Electron Density Response Time Delay vs Peak X-Ray Flux Profiles

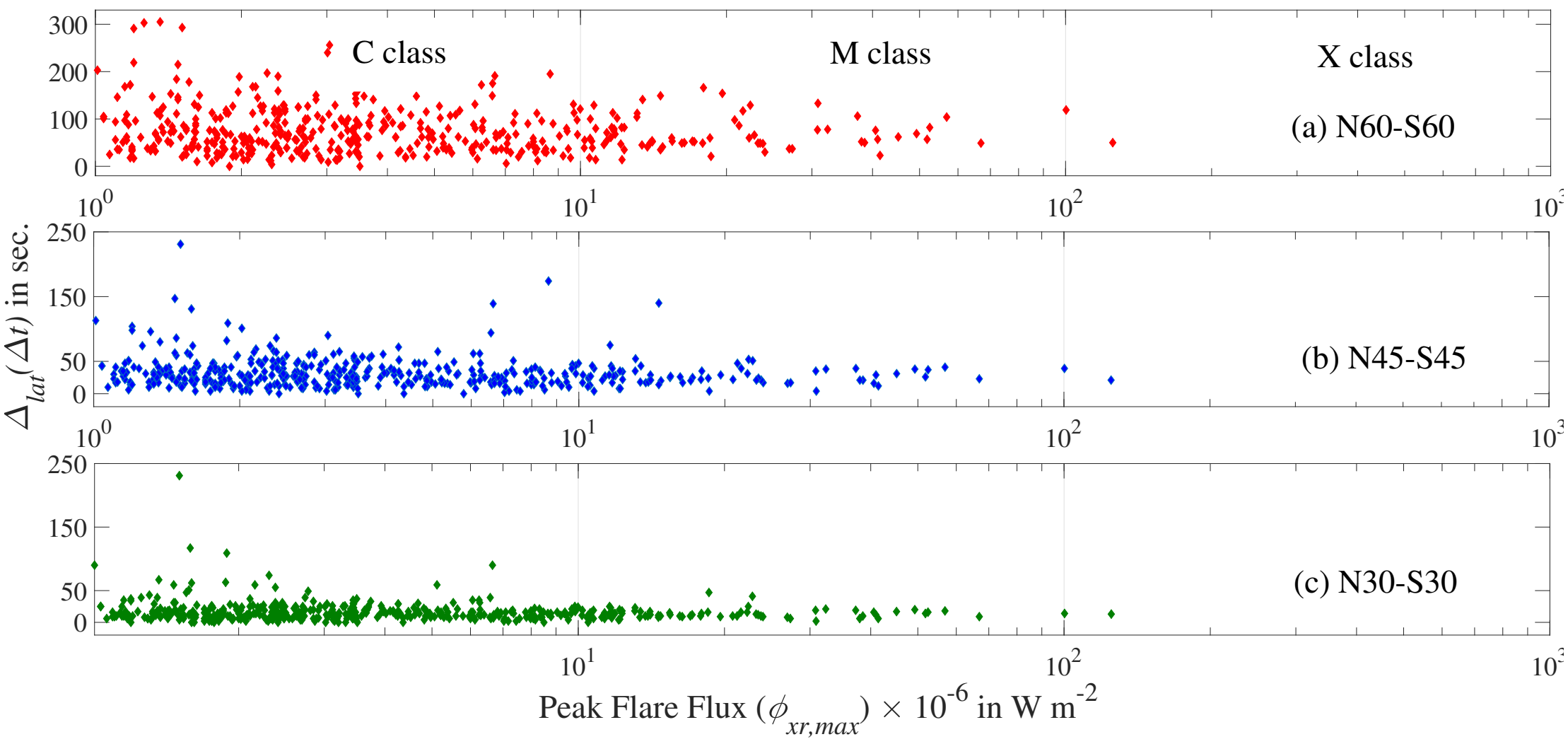

Figure 3.6: Latitudinal variation of $\Delta t$ ($\Delta_{lat}\Delta t$) obtained by taking difference of $\Delta t$s over two similar latitudes of two different hemispheres and plotted as a function of $\phi_{xr,max}$ for all 455 solar flares (adopted from Chakraborty et al. (2022a)).

The parameters $\Delta t_{rms}$ and $m$ offer a deeper understanding of the latitude dependence of the $\Delta t$–$\phi_{xr,max}$ profile. In this section, we investigate the latitudinal difference of the $\Delta t$s, denoted as $\Delta_{lat}(\Delta t)$. This quantity is computed in two distinct ways: (i) by taking the difference of $\Delta t$ values for a given solar flare over two similar latitudes belonging to opposite hemispheres (e.g., 60°N–60°S, 45°N–45°S, 30°N–30°S), and (ii) by evaluating the difference of $\Delta t$ between two different latitudes within the same hemisphere (e.g., 60°N–45°N, 45°N–30°N in the north, and 60°S–45°S, 45°S–30°S in the south). From Figs. 3.4 and 3.3, it is evident that $\Delta t$ values at northern latitudes (60°N, 45°N, 30°N) are consistently higher than those at their corresponding southern counterparts (60°S, 45°S, 30°S). Accordingly, the subtractions were performed to maintain $\Delta_{lat}(\Delta t)$ as a positive quantity.

We report the following key findings: (i) the $\Delta_{lat}(\Delta t)$–$\phi_{xr,max}$ profiles are dispersed in all cases, indicating variability across latitude pairs; (ii) the degree of dispersion is maximum for the widest latitude separation (60°N–60°S; Fig. 3.6)(a) and minimum for the narrowest (30°N–30°S; Fig. 3.6(c)), implying that relative dispersion increases with increasing latitude difference; and (iii) a clear hemispherical asymmetry is evident, as the dispersion is markedly higher for 60°N–45°N (Fig. 3.7(a)) compared to 60°S–45°S (Fig. 3.8(a)), suggesting different dynamical responses in the two hemispheres.

This hemispherical asymmetry can be physically attributed to differences in geomagnetic field configuration and solar illumination between the northern and southern hemispheres. The geomagnetic dipole is slightly offset and tilted relative to Earth's rotational axis, causing unequal magnetic field strengths and inclination angles at conjugate latitudes. Consequently, the efficiency of VLF wave propagation and ionospheric ionization rates differ between hemispheres. Additionally, annual and $\chi$ variations lead to unequal background electron densities, making the D-region in one hemisphere more responsive or delayed than in the other during identical flare events (Clilverd et al. 1999; Thomson et al. 2005).

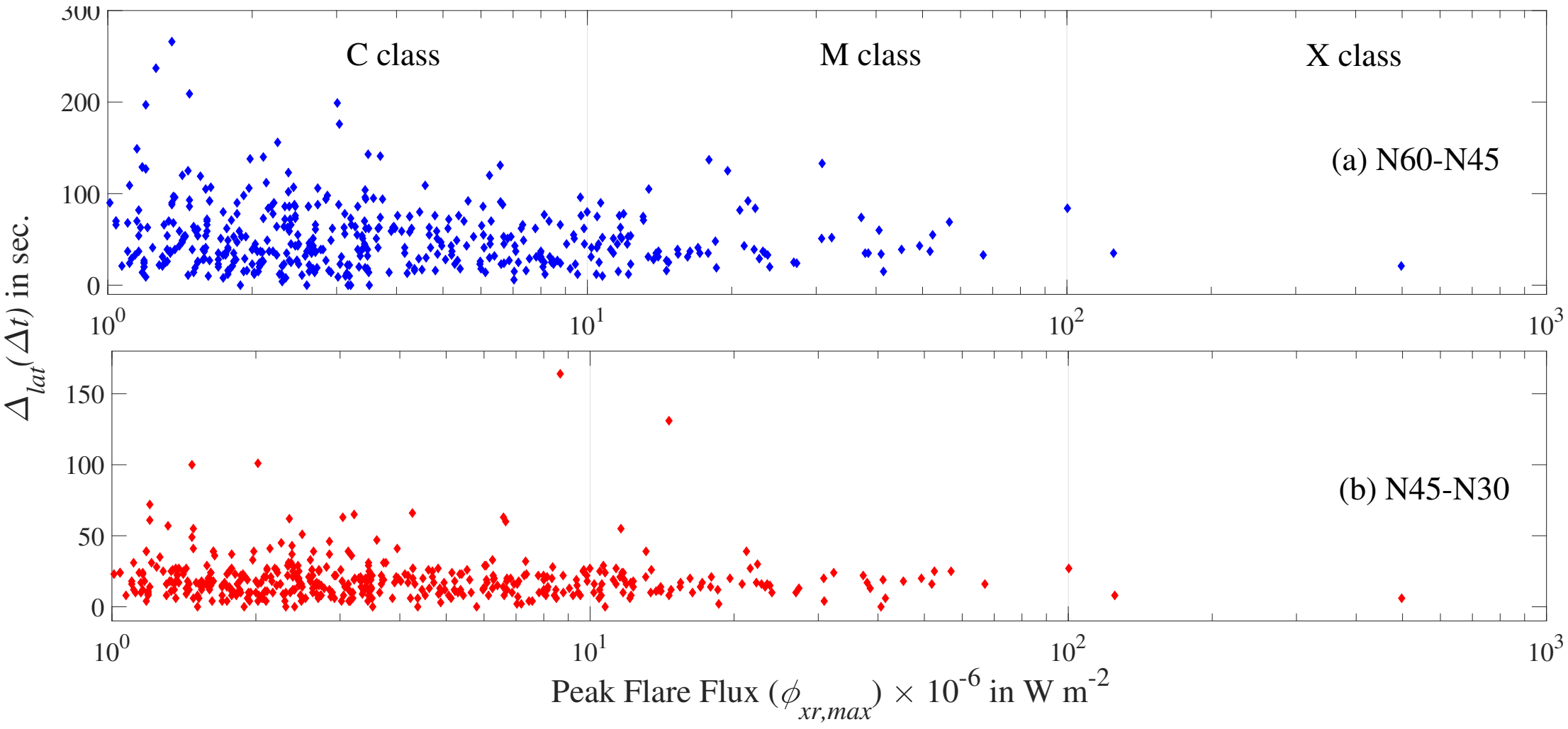

Figure 3.7: Latitudinal variation of $\Delta t$ ($\Delta_{lat}\Delta t$) obtained by taking difference of $\Delta t$ 's over two different latitudes of two northern hemispheres and plotted as a function of $\phi_{xr,max}$ for all 455 solar flares (adopted from Chakraborty et al. (2022a)).

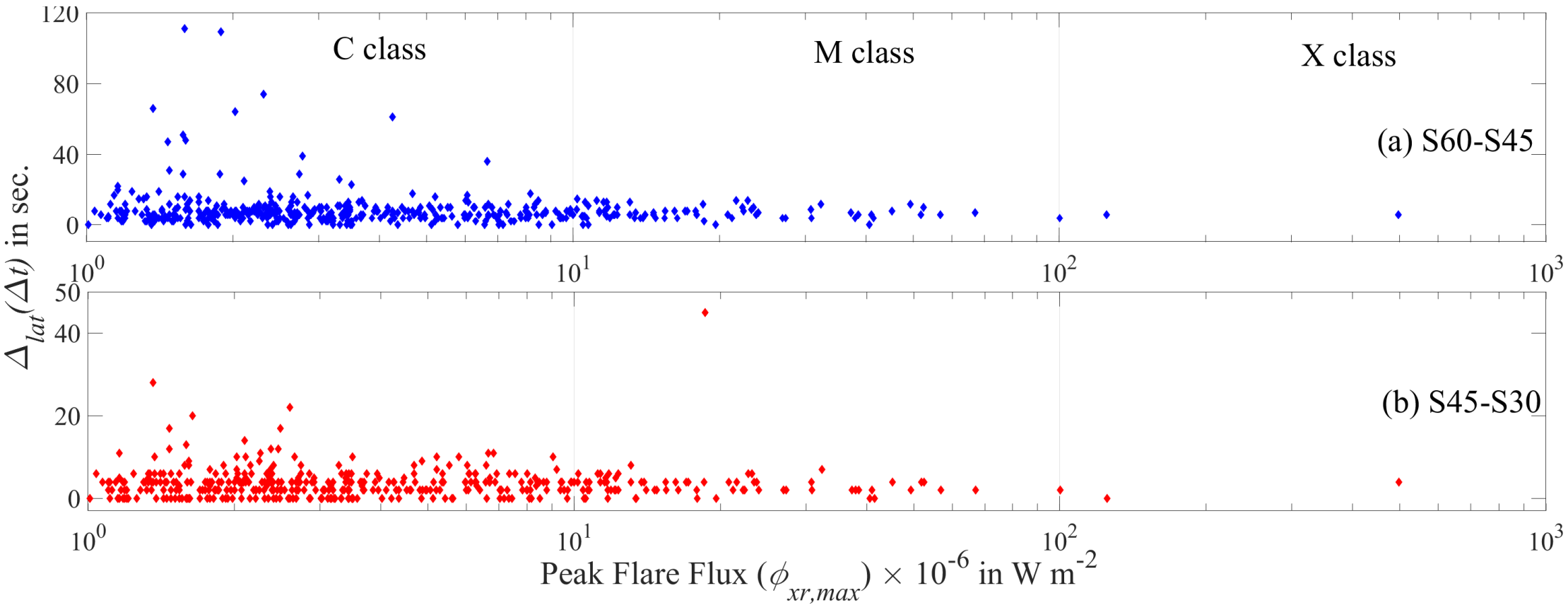

Figure 3.8: Latitudinal variation of $\Delta t$($\Delta_{lat}\Delta t$) obtained by taking difference of $\Delta t$ 's over two different latitudes of two southern hemispheres and plotted as a function of $\phi_{xr,max}$ for all 455 solar flares (adopted from Chakraborty et al. (2022a)).

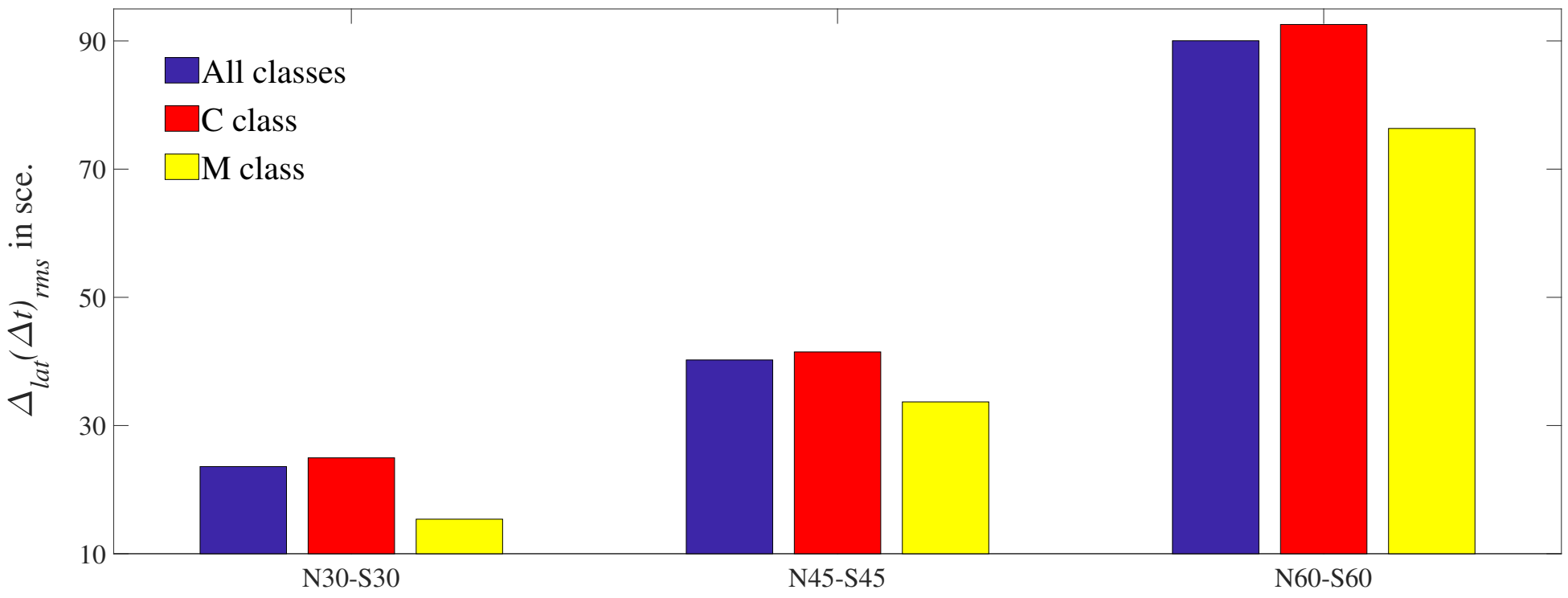

Figure 3.9: RMS values of latitudinal variation of $\Delta t$ ($\Delta_{lat}(\Delta t)_{rms}$) for all the solar flares, C-class solar flares and M-class solar flares computed from the $\Delta_{lat}\Delta t$–$\phi_{xr,max}$–profiles (Fig. 3.6) (adopted from Chakraborty et al. (2022a)).

To quantify the aforementioned observations, we calculate the root mean square (RMS) value of the latitudinal difference of $\Delta t$s, denoted as $\Delta_{lat}(\Delta t)_{rms}$. We computed it using a similar equation to Eq. (3.3) and plotted in Figs 3.9 and 3.10 for same latitudes of different hemispheres and different latitudes of same hemispheres respectively. We report the following observations.

(i) Non-zero values of $\Delta_{lat}(\Delta t)_{rms}$ indicate that the $\Delta_{lat}(\Delta t)$–$\phi_{xr,max}$ profile is finitely dispersed for all chosen latitude combinations (for example, 23.6 s, 40.2 s, and 90.0 s for all solar flares over $30^\circ$ N–$30^\circ$ S, $45^\circ$ N–$45^\circ$ S, and $60^\circ$ N–$60^\circ$ S, respectively) (Fig.3.9). (ii) $\Delta_{lat}(\Delta t)_{rms}$ in Fig. 3.9 is maximum for $60^\circ$ N–$60^\circ$ S and minimum for $30^\circ$ N–$30^\circ$ S (24.9 s, 41.5 s, and 92.6 s for $30^\circ$ N–$30^\circ$ S, $45^\circ$ N–$45^\circ$ S, and $60^\circ$ N–$60^\circ$ S, respectively). (iii) $\Delta_{lat}(\Delta t)_{rms}$ is maximum for a given latitude difference when computed exclusively for C-class flares and minimum for M-class solar flares (for example, 40.2 s, 41.5 s, and 33.7 s over $45^\circ$ N–$45^\circ$ S for all solar flares, C-class flares, and M-class flares, respectively) (Fig. 3.9). (iv) Conversely, $\Delta_{lat}(\Delta t)_{rms}$ is maximum only at $45^\circ$ S–$30^\circ$ S when computed for M-class flares (5.2 s, 5.0 s, and 6.3 s for all solar flares, C-class, and M-class flares, respectively) (Fig. 3.10). (v) Despite the identical latitude differences across all four combinations in Fig. 3.10, $\Delta_{lat}(\Delta t)_{rms}$ values are remarkably dissimilar (14.5 s, 5 s, 24.7 s, and 64.5 s over $60^\circ$ S–$45^\circ$ S, $45^\circ$ S–$30^\circ$ S, $45^\circ$ N–$30^\circ$ N, and $60^\circ$ N–$45^\circ$ N, respectively, for C-class flares) (Fig. 3.10). (vi) Continuing from (v), $\Delta_{lat}(\Delta t)_{rms}$ is minimum for $45^\circ$ S–$30^\circ$ S and maximum for $60^\circ$ N–$45^\circ$ N (Fig. 3.10).

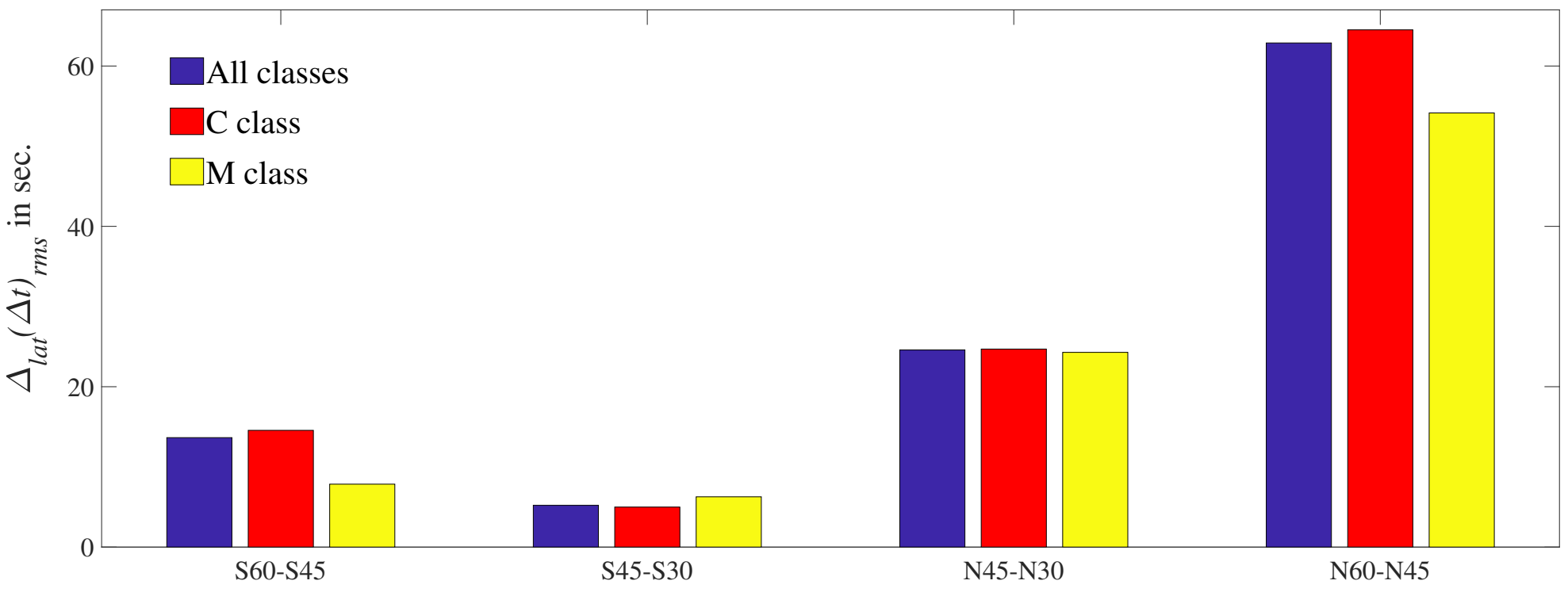

Figure 3.10: RMS values of latitudinal variation of $\Delta t$ ($\Delta_{lat}(\Delta)t_{rms}$) for all the solar flares, C-class solar flares and M-class solar flares computed from the $\Delta_{lat}\Delta t$–$\phi_{xr,max}$–profiles (Fig. 3.7 and 3.8) (adopted from Chakraborty et al. (2022a)).

In this chapter, we have introduced and systematically analyzed the concept of $\Delta t$. Unlike earlier approaches that relied on VLF signal perturbations as indirect proxies, we have computed $\Delta t$ directly from the simulated $N_e$ profiles obtained through the electron continuity-based model, thereby providing a more physically grounded measure of ionospheric response. The analysis reveals that $\Delta t$ is governed by the interplay between rapid photo-ionization and comparatively slower loss processes such as recombination and attachment. As a result, $N_{e,max}$ consistently lags behind $\phi_{xr,max}$. A clear dependence of $\Delta t$ on solar flare intensity is observed, with stronger flares producing shorter delays due to enhanced ionization rates.

We further demonstrate that $\Delta t$ exhibits significant latitudinal and annual variations, primarily driven by changes in $\chi$ and background ionospheric conditions. The statistical analysis involving 455 solar flares shows that the $\Delta t$–$\phi_{xr,max}$ relationship is not sharp but exhibits a dispersed negative trend, which has been quantitatively characterized using the RMS deviation ($\Delta t_{rms}$) and slope gradient ($m$). Additionally, pronounced hemispherical asymmetry in $\Delta t$ is identified, reflecting differences in solar illumination and geomagnetic configuration. Overall, this chapter establishes $\Delta t$ as a key diagnostic parameter for understanding the dynamical response of the D-region ionosphere to solar forcing.

# 4. Altitude Profiles of D-Region Electron Density ($N_e$) and Its Response Time Delay During Solar Flares ($\Delta t$)

## 4.1 Introduction

The rationale for developing an altitude ($h$)-dependent framework lies in the fact that the D-region is not a homogeneous layer; rather, it exhibits a steep vertical gradient in ionization, temperature, and chemical composition (Mitra 1952; Palit et al. 2015; Nina and Čadež 2021). Each sub-layer within the D-region responds differently to the same solar forcing due to variations in solar energy deposition, recombination coefficients, and negative ion chemistry. Consequently, the time delay between the peak of solar X-ray irradiance ($\phi_{xr,max}$) and the corresponding peak in electron density ($N_{e,max}$), defined as the EDRTD during solar flare ($\Delta t$), must itself be $h$-dependent (Appleton 1953; Mitra 1974; Basak and Chakrabarti 2013; Palit et al. 2015; Chakraborty and Basak 2020).

In all the preceding chapters, the analyses of ionospheric response during solar flares were performed at a fixed reference altitude of $h$=74 km, representing the typical reflection height of VLF signals in the D-region. Although this fixed-height approach effectively captured the temporal and latitudinal behavior of $N_e$ and $\Delta t$, it inherently limited our understanding of the complete vertical dynamics of the D-region ionosphere. In this chapter, we make our methodology more flexible and general by extending the analysis throughout the entire D-region $h$-range, typically spanning from 60 km to 80 km, to investigate the $h$-dependence of the $\Delta t$ in detail.

The importance of studying the $h$-profile of $\Delta t$ is twofold. Firstly, it allows us to understand how the energy balance and chemical kinetics evolve vertically within the D-region during flare-induced ionization events. Secondly, it bridges the gap between observational VLF measurements, limited to a single effective reflection height and theoretical models that describe the ionospheric electron continuity over a distributed $h$-range. This approach not only refines the estimation of lower ionospheric dynamics but also enhances our ability to generalize flare-response models across different latitudes, seasons, and flare classes. Therefore, in this chapter, we numerically solve the D-region electron continuity equation at multiple $h$s to generate $h$-dependent profiles of both $N_e(t,h))$ and $\Delta t(h)$ during various classes of solar flares, thereby establishing a more complete picture of the vertical coupling processes within the lower ionosphere.

## 4.2 Modeling Framework

The numerical framework developed to compute the altitude-dependent response of the lower ionosphere during solar flares is discussed in this section. The model is an extended version of the one used in the previous chapters, where all calculations were carried out at a fixed altitude of $h$=74 km. Here, the same physical foundation has been generalized over the entire D-region altitude range (60–80 km) to simulate both the temporal and vertical behavior of the $N_e$ and $\Delta t$.

Earlier, we used the ECE for $h$=74 km and used the temporal variation of it (Eq. (1.16)). Now, the evolution of $N_e(t,h)$, at each $h$, is governed by the time-dependent ECE,

$$\frac{dN_e(t,h)}{dt} = \frac{q(t,h)}{1+\lambda(t,h)} - \alpha_{eff}(t,h)N_e^2(t,h), \tag{4.1}$$

where we have taken into account the $h$-profiles of $q(t,h)$, $\alpha_{eff}(t,h)$ and $\lambda(t,h)$. The $h$-profile of $q$ is introduced by taking the $h$-profile of $H$. The standard $H$-profile below 100 km altitude under isothermal conditions were adopted by Mitra (1952) from the National Advisory Committee for Aeronautics (NACA) model. According to Mitra (1952), although the atmospheric temperature ($T$) may exhibit a weak dependence on the $\chi$ ($\chi(t)$), it does not significantly deviate from the standard NACA temperature distribution. Within the D-region, the temperature generally decreases with increasing altitude, ranging approximately between 350 K and 240 K. Hence, we computed $H(h)$ using Eq. (1.3) from this concept.

Both the $\alpha_{eff}(t,h)$ and $\lambda(t,h)$ vary dynamically with both altitude and flare intensity, accounting for the interplay between dissociative recombination of cluster ions (e.g., $H^+(H_2O)_n$) and electron attachment processes. We adopt the standard altitude-dependent profiles of the ionospheric parameters $\lambda(t)$ and $\alpha_{eff}$ for different classes of solar flares from Palit et al. (2015). In their study, $\alpha_{eff}$ exhibits a general tendency to decrease with altitude ($h$) from 60 km to 80 km for all three classes of solar flares across the mid-latitude region. For a representative C-class flare, Palit et al. (2015) reported that $\alpha_{eff}$ varies from $3.25 \times 10^{-11}$ $m^3\,s^{-1}$ at 60 km to $1.4 \times 10^{-11}$ $m^3\,s^{-1}$ at 80 km. In the lower D-region (60–65 km), all three flare classes share nearly similar $\alpha_{eff}$ values (within the range $3.09 \times 10^{-11}$–$3.25 \times 10^{-11}$ $m^3\,s^{-1}$), while above 65 km, the decay becomes more pronounced, especially for weaker (C-class) flares. At 80 km, $\alpha_{eff}$ reaches approximately $1.6 \times 10^{-11}$ $m^3\,s^{-1}$ for C-class and $1.4 \times 10^{-12}$ $m^3\,s^{-1}$ for X-class flares. Also, according to Palit et al. (2015), the parameter $\lambda(t)$ also decreases with altitude, following a trend similar to that of $\alpha_{eff}$ in the 60–80 km range. For a C-class flare, $\lambda(t)$ decreases from about 27 at 60 km to approximately 0.5 at 80 km, with a sharp decline observed between 60 km and 65 km. Beyond 75 km, $\lambda(t)$ approaches nearly zero, indicating minimal temporal lag at higher altitudes. The values of $\lambda(t)$ are systematically higher for C-class flares compared to X-class flares in the lower D-region; for instance, at 60 km, $\lambda(t)$ values are 27 and 13 for C-class and X-class flares, respectively.

The differential equation for $N_e(t, h)$ is numerically solved using a similar numerical iterative method as discussed earlier in this thesis. For each altitude, the flare-driven $N_e(t, h)$ profiles are generated for multiple flare classes, and $\Delta t$ during solar flare, $\Delta t(h)$, is computed from Eq. (3.1). This $\Delta t(h)$ characterizes the vertical sluggishness of the ionosphere during solar flare events.

For this study, we randomly chose three solar flares from each classes from a similar time of an year in order to neglect any annual ambiguities in the simulations. To maintain uniformity, all simulations are performed for local noon conditions (12:00 LT) at six different latitudes identical to those used in the earlier chapters. The Table (4.1) shows the details of the chosen three solar flares for this study and corresponding longitudes where $\phi_{xr,max}$ occurred at local noon conditions.

Table 4.1: Details of solar flares used in this study

| **Class of solar flare** | **Date** | $t_{\phi_{xr,max}}$ **in UT** | **Longitude (where** $t_{\phi_{xr,max}} = 12$ **h LT)** |
| --- | --- | --- | --- |
| C5.2 | 24-Feb, 2014 | 21:37:12 | $215^\circ 37' 40.8''$ |
| M5.2 | 04-Feb, 2014 | 04:00:36 | $119^\circ 50' 24''$ |
| X2.2 | 15-Feb, 2011 | 01:57:00 | $150^\circ 47' 0.96''$ |

The obtained altitude-dependent $N_e(t, h)$ and $\Delta t(h)$ profiles are subsequently analyzed to understand the vertical structure of the lower ionospheric response, its dependence on flare intensity, and its hemispherical asymmetry.

## 4.3 Altitude Profile of D-region Electron Density

The $h$-profiles of $N_e$ for three representative solar flares of classes C5.2, M5.2, and X2.2 are illustrated in Fig. 4.1. The $N_e$ profiles showed here are computed over $60^\circ N$ latitude, in order to maintain uniformity. The figure reveals that $N_e$ increases sharply with altitude for all flare classes, owing to the enhanced photo-ionization rate in the upper D-region. For instance, at altitudes of 65, 70, and 75 km, the maximum electron densities ($N_{e,\text{max}}$) for the C5.2-class flare are $1.3 \times 10^9$ $\text{m}^{-3}$, $2.0 \times 10^9$ $\text{m}^{-3}$, and $2.7 \times 10^9$ $\text{m}^{-3}$, respectively. The corresponding values for the X2.2-class flare are significantly higher, reaching $9.2 \times 10^9$ $\text{m}^{-3}$, $1.3 \times 10^{10}$ $\text{m}^{-3}$, and $2.4 \times 10^{10}$ $\text{m}^{-3}$ at the same altitudes. A similar trend was observed by Palit et al. (2015), when they computed $N_e$ for similar strength of solar flares using chemical model. Strong flares, including the X2.2 and M5.2 classes, induce a much greater degree of ionization within the D-region owing to enhanced soft X-ray energy input and the resulting modification in ion-chemical reactions at higher altitudes. Furthermore, the $\alpha_{eff}$ for an X-class flare tends to attain smaller values at higher altitudes compared to those of weaker flares, thereby allowing the electron density to rise more rapidly and reach higher peak values.

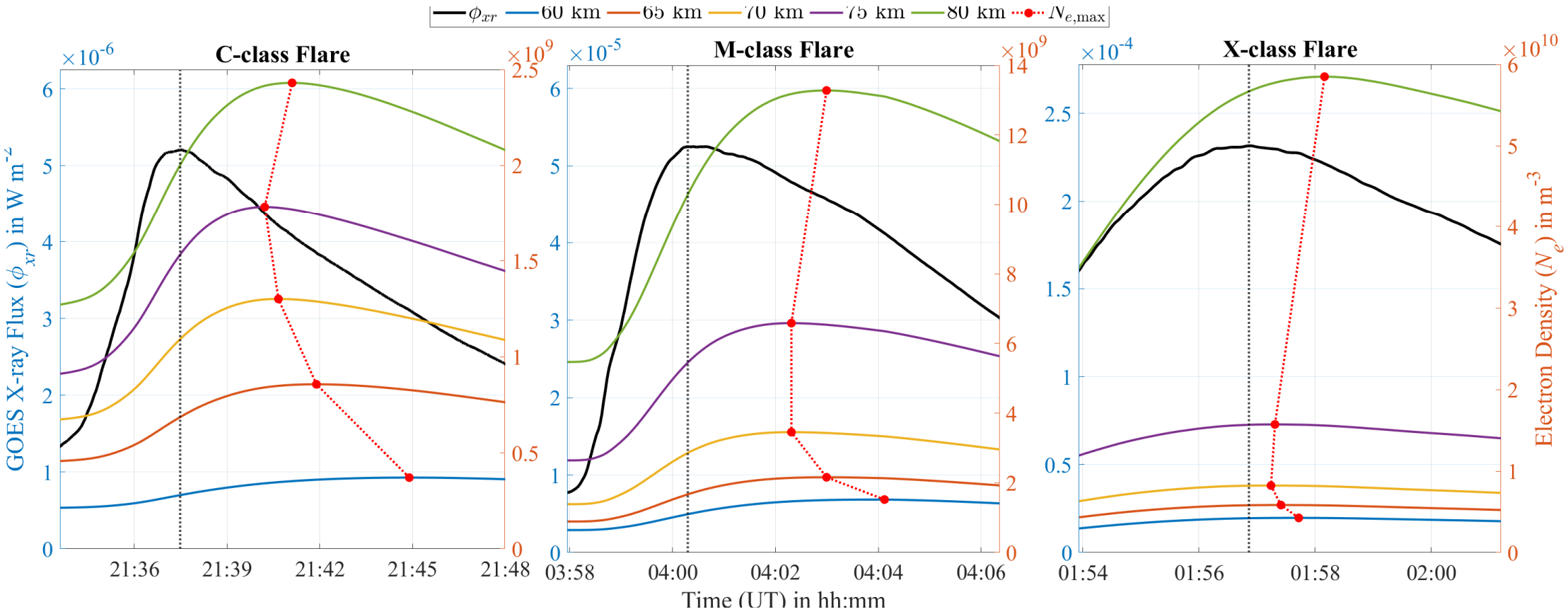

Figure 4.1: Altitude ($h$)- temporal ($t$) profiles of D-region electron density ($N_e$) along with corresponding solar X-ray fulx ($\phi_{xr}$) over different D-region altitudes (60-80 km) for three different classes of solar flares (adopted from Chakraborty et al. (2022b)).

## 4.4 Altitude Profile of Electron Density Response Time Delay

Figure 4.1 represents the $\Delta t$ trends by indicating the corresponding time of $N_{e,max}$ over different $h$ and the time of $\phi_{xr,max}$. Consistently, $\Delta t$ showed a similar negative correlation with strength of solar flare. It is further observed that $\Delta t$ exhibits an interesting trend of it systematically decreases with increasing $h$ in between 60-75 km and then an increment afterwards. The range of $h$ variation in $\Delta t$ is found to be maximum for the C5.2-class flare and minimum for the X2.2-class flare. For instance, the $\Delta t$ values for the C5.2-class flare are 514.1 s, 321.6 s, and 221.2 s at altitudes of 60, 65, and 70 km, respectively. In contrast, the corresponding values for the X2.2-class flare are much smaller i.e., 61.4 s, 36.8 s, and 28.7 s, respectively. Furthermore, for the X2.2-class flare, $\Delta t$ remains nearly constant at around 28.7 s for altitudes between 69 and 74 km, indicating a saturation-like behavior at higher altitudes. It is also observed that the specific altitude ($h$) at which $\Delta t$ changes its trend is not fixed for all three flares but varies approximately between 70 and 75 km. This systematic reduction of both the magnitude and range of $\Delta t$ from C- to X-class flares is consistent with earlier findings reported by Mitra (1974), Žigman et al. (2007), Basak and Chakrabarti (2013), Palit et al. (2015), Chakraborty and Basak (2020) and Chakraborty et al. (2022a), where stronger solar flares were shown to produce faster and more synchronized ionospheric responses due to higher ionization rates and lower recombination timescales. Having established these fundamental characteristics of the $\Delta t$-$h$ profile, we now proceed to examine its latitudinal and annual dependencies in greater detail.

### 4.4.1 Latitude Variation of the Altitude Profile of Electron Density Response Time Delay

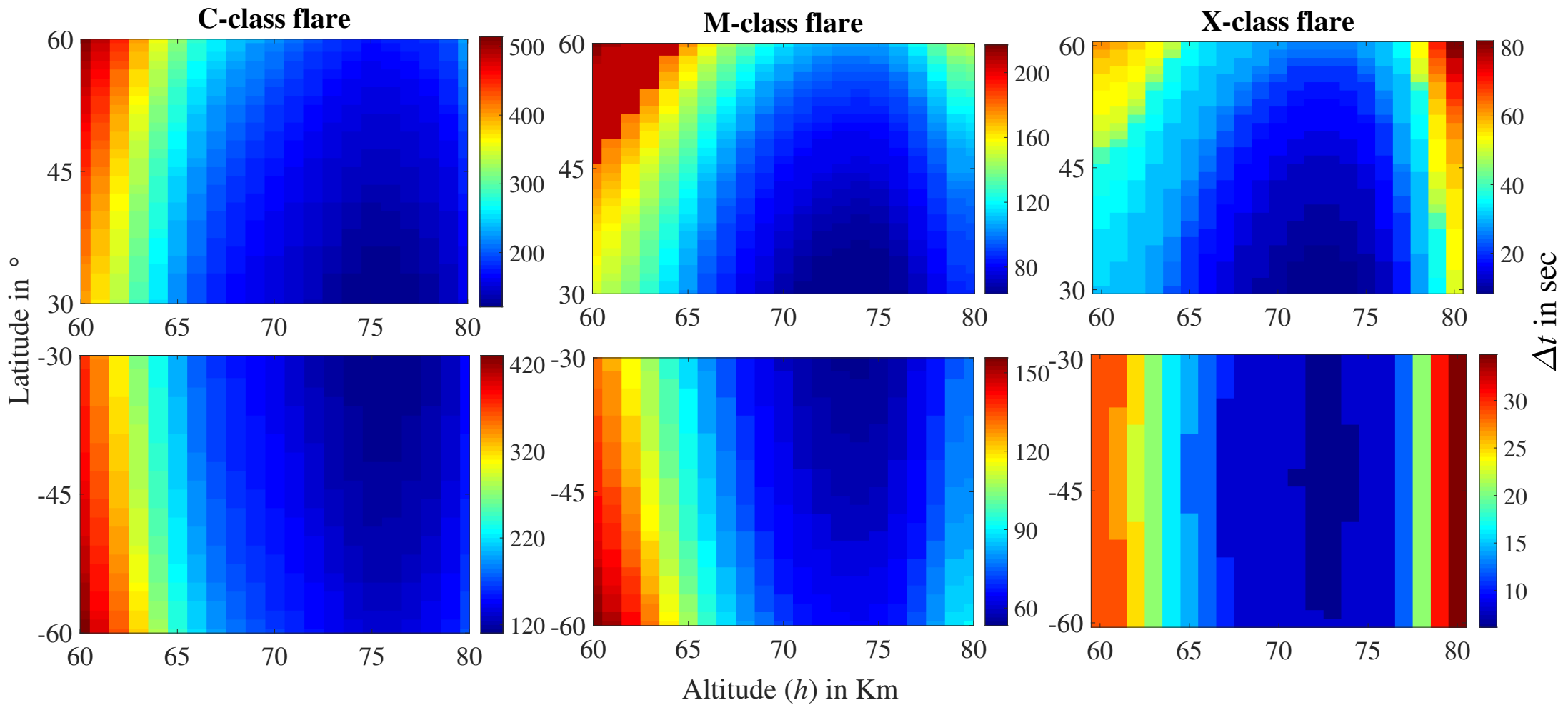

Figure 4.2: Latitudinal variation of $\Delta t$-$h$ profiles for three different classes of solar flares (adopted from Chakraborty et al. (2022b)).

From the earlier chapters of this thesis, it was evident that $\Delta t$ has significant amount of latitude dependency. Hence, in order to study the latitudinal variation of $\Delta t$-$h$ profile, we computed $\Delta t$ for all the three solar flares across the entire mid-latitudes ($30^\circ$ to $60^\circ$) in both the hemispheres. The results are illustrated in Fig. 4.2. We report a notable and systematic latitudinal variation of the $\Delta t$-$h$ profile over both hemispheres. It is observed consistently across the entire mid-latitudinal range and for all three classes of solar flares that $\Delta t$ initially decreases with increasing altitude and attains a minimum around 70–75 km, beyond which it increases again up to 80 km. As we move from $30^\circ$N to $60^\circ$N and likewise from $30^\circ$S to $60^\circ$S, the absolute values of $\Delta t$ increase gradually. For example, in the case of the C5.2-class flare, $\Delta t$ values at 70 km are 153.6 s, 172.1 s, and 221.2 s over $30^\circ$N, $45^\circ$N, and $60^\circ$N, respectively. This increase in $\Delta t$ toward higher latitudes can be attributed to the more oblique incidence of solar radiation, resulting from larger values of $\chi(t)$ at higher latitudes, as discussed by Chakraborty and Basak (2020).

However, the latitude variation of $\Delta t$-$h$ profile is significantly less pronounced for the X2.2-class flare compared to the M5.2 or C5.2 classes. According to Mitra (1974), for strong solar flares, the ratio $q(t_{N_{e,\max}})/N_{e,\max}^2$ is of the order of $3 \times 10^{-6}\ \mathrm{cm^3\,s^{-1}}$ and remains nearly constant between 70 km and 80 km. Since $q(t_{N_{e,\max}})/N_{e,\max}^2$ physically represents $\alpha_{eff}(t = t_{N_{e,\max}})$, it plays a crucial role in determining $\Delta t$. This provides a reasonable explanation for the comparatively limited range of $\Delta t$ variation observed for the X2.2-class flare in our analysis.

Furthermore, the latitude dependence of the $\Delta t$-$h$ profile is not symmetric between the two hemispheres. In general, $\Delta t$ values are smaller at corresponding southern latitudes than their northern counterparts for flares occurring in February, as reported by (Chakraborty and Basak 2020). For instance, for the C5.2-class flare, $\Delta t$ values at 60 km are 444.4 s and 366.6 s over 45°N and 45°S, respectively. For the C5.2 and M5.2 classes, the maximum $\Delta t$ occurs at higher latitudes and lower altitudes; for example, $\Delta t$ values for the C5.2-class flare at 60 km are 514.1 s and 372.8 s over 60°N and 60°S, respectively, while for the M5.2-class flare, the corresponding values are 217.1 s and 155.7 s. In contrast, for the X2.2-class flare, $\Delta t$ attains its maximum at higher latitudes and higher altitudes. For instance, $\Delta t$ values at 80 km are 81.9 s and 34.8 s over 60°N and 60°S, respectively. Within our selected latitude–altitude domain, no $\Delta t$ value for the X2.2-class flare exceeds these maxima.

### 4.4.2 Annual Variation of the Altitude Profile of Electron Density Response Time Delay

We begin by examining the annual variation of the $\Delta t$-$h$ profile by assuming that each of the three selected solar flares repeats identically on every day of the year ($DoY$). The resulting variations of $\Delta t$ with both $h$ and $DoY$ are shown in Figs 4.3 and 4.4 for northern and southern hemispheric latitudes respectively. A similar $\Delta t$-$DoY$ behaviour was earlier reported by Chakraborty and Basak (2020), although without incorporating altitude dependence.

Firstly, for any fixed altitude ($h$) in the northern hemisphere (Fig. 4.3), $\Delta t$ decreases progressively from the beginning of the year ($DoY = 1$ onward), reaches its minimum around the middle of the year ($DoY \approx 183$), and then increases again toward the end of the year ($DoY = 365$). For instance, at 45°N and $h$=65 km, the $\Delta t$ values are 151.6 s, 90.2 s, and 151.6 s for $DoY$ = 1, 183, and 365, respectively, for the M5.2-class flare. The behaviour in the southern hemisphere (Fig. 4.4) is exactly opposite: the maximum $\Delta t$ occurs during the middle of the year for any given altitude. For example, at 45°S and $h$=65 km, the $\Delta t$ values are 14.3 s, 32.7 s, and 14.3 s for $DoY$=1, 183, and 365, respectively, again for the M5.2-class flare. This hemispherical reversal arises due to the opposite annual variations in solar zenith angle ($\chi$) and incident X-ray flux geometry between the two hemispheres.

Secondly, the duration over which $\Delta t$ remains approximately constant also exhibits a latitudinal dependence. For example, over 60°N (Fig. 4.3), $\Delta t$ for the C5.2-class flare at $h$=70 km remains nearly unchanged ($\Delta t \approx 149.5$ s) for about 30 days ($DoY$=157–187), whereas at 30°N (Fig. 4.3), $\Delta t$ ($\approx$ 137.2 s) remains steady for about 88 days ($DoY$=127–215). Upon examining multiple such cases, we conclude that $\Delta t$ tends to remain unchanged for longer durations at lower latitudes, suggesting a weaker annual modulation of D-region response near the equator.

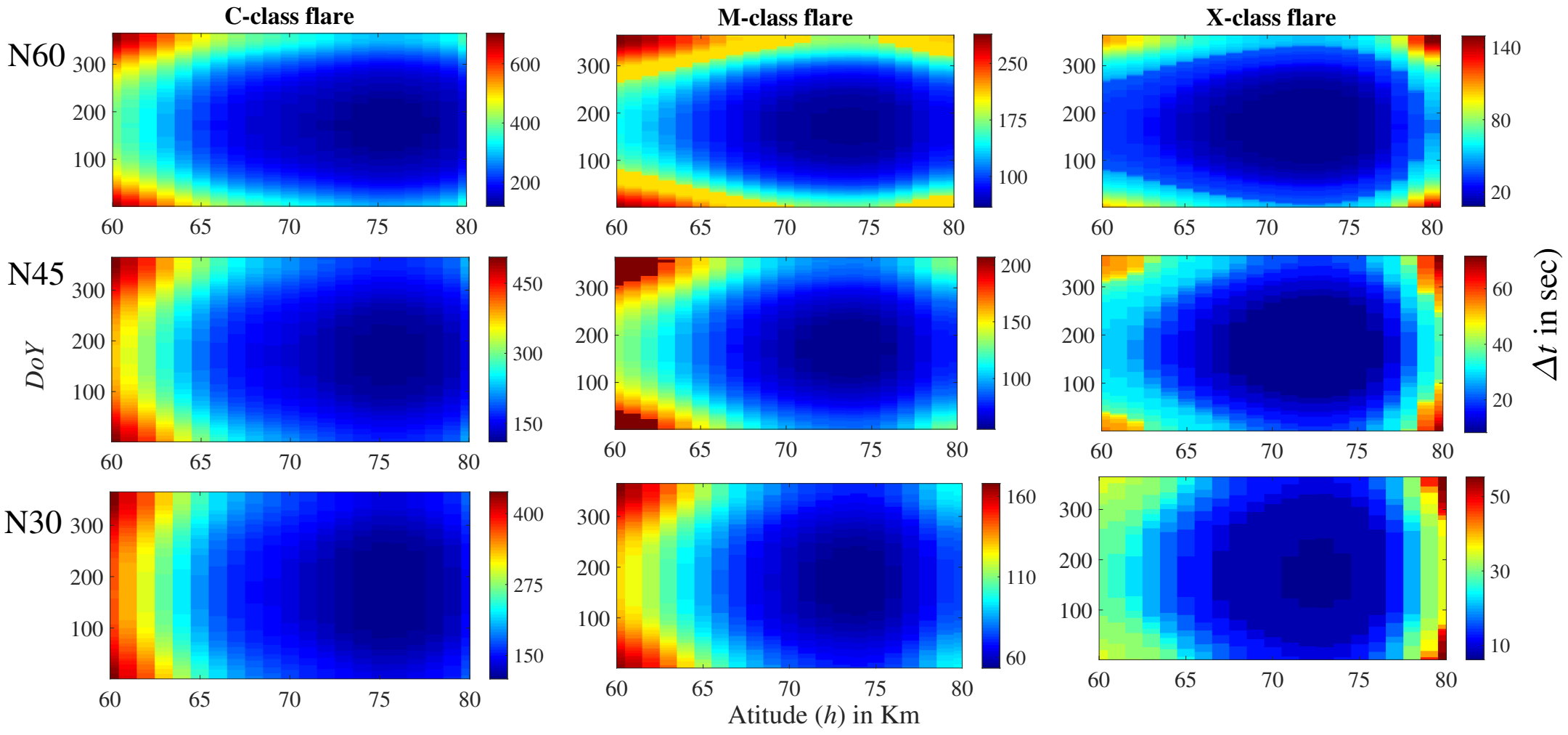

Figure 4.3: Annual variation of $\Delta t$-$h$ profiles for three different classes of solar flares over northern hemispheric latitudes (adopted from Chakraborty et al. (2022b)).

Thirdly, $\Delta t$ at lower altitudes ($h \approx 60$ km) is generally greater than at higher altitudes ($h \approx 80$ km) for both C5.2- and M5.2-class flares across nearly all $DoY$ values. The opposite trend, however, is observed for the X2.2-class flare. For instance, over $45^\circ$N (Fig. 4.3) on $DoY$=1, $\Delta t$ values for the C5.2-class flare are 501.8 s and 223.3 s at 60 km and 80 km, respectively, whereas for the X2.2-class flare (Fig. 4.3) the corresponding values are 55.3 s and 69.6 s. This contrasting behaviour highlights the fundamental difference in D-region dynamics between weak and strong solar flares.

To further validate the generality of this behaviour, we also analyze two additional flares C1.8 and C9.6 classes, both of which occurred on 21st January, 2017. These two flares differ significantly in strength from those considered in the main analysis, providing an independent test of our methodology. The $\Delta t$-$h$ profiles and their latitudinal variations for these flares are found to be in close agreement with the results obtained for the C5.2, M5.2, and X2.2 cases. For the C1.8-class flare, the $\Delta t$ values at successive altitudes are 530 s, 528 s, 450 s, 405 s, and 528 s, respectively. The latitudinal variations of $\Delta t$-$h$ profiles reaffirm the same overall pattern as observed in Figs. 4.3 and 4.4.

The physical basis of these variations can be explained using earlier reports by Palit et al. (2013b) and Mitra (1974). According to Palit et al. (2013b), the maximum electron production rate ($q_{Ne,max}$) during the peak of an M-class solar flare occurs at an altitude of approximately 90 km, well above the upper boundary of our model domain. In contrast, for X-class solar flares, $q_{Ne,max}$ occurs near

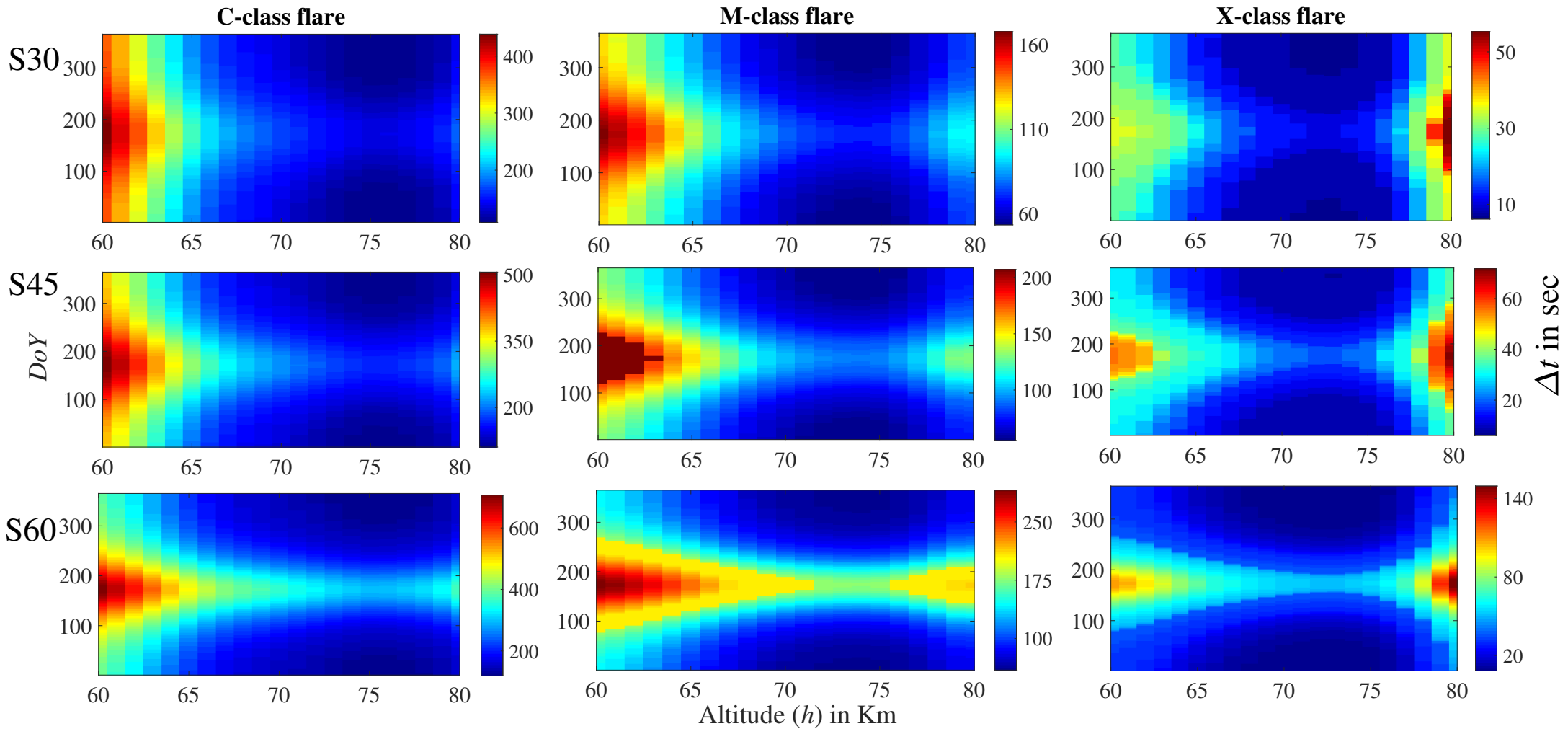

Figure 4.4: Annual variation of $\Delta t$-$h$ profiles for three different classes of solar flares over southern hemispheric latitudes (adopted from Chakraborty et al. (2022b)).

81 km, which lies close to the upper limit of our computation. Moreover, Mitra (1974) demonstrated that for strong solar flares (typically X-class), the rate of decay of $\alpha_{eff}(t_{N_{e,\max}})$ and $\lambda$ with $q(t)$ are nearly identical, whereas for weaker flares (C and M-class), these decay rates differ significantly. Since $q(t)$ itself exhibits a strong altitude dependence, increasing with $h$, the different altitude dependencies of $\alpha_{eff}(t_{N_{e,\max}})$ and $\lambda$ likely explain the distinct $\Delta t$ behaviours observed between X-class and weaker flares.

In summary, the combined annual and latitudinal analyses reveal that the $\Delta t$ is jointly governed by solar illumination geometry and flare-induced ionization dynamics. The annual variation, primarily driven by changes in the $\chi$, modulates the effective ionization rate, while the latitudinal dependence reflects hemispherical asymmetries in solar radiation incidence and geomagnetic field configuration. Together, these factors determine both the magnitude and phase of the D-region's response to solar flare events. Consequently, $\Delta t$ tends to be larger and more variable at higher latitudes and during local winter, whereas it becomes smaller and more stable toward lower latitudes and local summer, demonstrating a strong coupling between annual and latitudinal ionospheric behaviour.

# 5. D-region Dynamics During Solar Cycle 24

## 5.1 Introduction

The D-region of the ionosphere exhibits pronounced sensitivity to variations in solar irradiance, particularly at EUV and L-$\alpha$ wavelengths, which govern the dominant ion–neutral and photochemical processes in the 60–90 km altitude range (Nicolet and Aikin 1960). While a substantial body of earlier work has focused on the response of the D-region to individual solar flare events or short-term disturbances, its long-term variability over an entire solar cycle remains comparatively less explored. As discussed in Chapter 1, the solar cycle modulates the solar radiative output over 11-year timescales, thereby exerting a persistent influence on the background electron density, chemical composition, and energy deposition in the lower ionosphere.

In this chapter, we extend our modeling framework to investigate the long-term evolution of the D-region over the most recent completed solar cycle, Solar Cycle-24. A key advancement introduced here and implemented for the first time in this thesis is the incorporation of the entire EUV spectral distribution, together with the L-$\alpha$ and X-ray emission line, into the computation of ionization rates and photochemical forcing. Earlier models commonly relied on a X-ray emission only, which was suffciently enough for solar flare events as it becomes more crucial source of ionization over the entire EUV spectral band. However, during low and medium solar activity period, the solar EUV, mostly the L-$\alpha$ becomes the dominant source of ionization (Nicolet and Aikin 1960; Kreplin et al. 1962; Rees 1989, etc.). As demonstrated by Chakraborty et al. (2024), the contribution of the full EUV spectrum, particularly in the 5-105 nm range, becomes essential for accurately capturing both the magnitude and temporal variability of the electron production rate $q(h, t)$ throughout Solar Cycle-24. Moreover, the L-$\alpha$ emission at 121.6 nm remains a major driver of neutral photodissociation pathways, and its inclusion resolves several discrepancies previously noted between modeled and observed electron densities near the lower D-region boundary.

Solar cycle provided an ideal testbed for this investigation because in a solar cycle we can get both low and higher solar activity phases altogether. Also the well-documented irradiance measurements from satellite missions such as GOES, SOHO etc provides some good accessibility to such study. By integrating these datasets into a unified modeling framework, we examine how solar-cycle–driven variations in EUV, L-$\alpha$ and X-ray flux modulate the electron density profile and overall ionization balance of the D-region. This chapter therefore establishes a comprehensive, radiation-driven description of D-region dynamics across an entire solar cycle, building upon and significantly extending the methodology and results presented in Chakraborty et al. (2024). The subsequent sections discuss the modeling approach, input radiative datasets, and chemical parametrizations used in this work, followed by a detailed analysis of the temporal and spectral dependencies that govern the D-region response throughout Solar Cycle-24.

## 5.2 Modeling Framework

The methodology adopted in this study builds upon and extends the modeling framework introduced in the preceding chapters by applying it to the full duration of Solar Cycle 24 and incorporating a comprehensive spectral input. The principal computational steps are outlined below.

### 5.2.1 Solar EUV Data

Solar extreme ultraviolet (EUV) lightcurve data were obtained from Solar EUV Monitor (SEM) onboard the SOHO satellite. In particular, the 15 s averaged solar irradiance in the 26-34 nm wavelength band was used in this study. These measurements represent disk-integrated solar flux and were accessed through the Laboratory for Atmospheric and Space Physics (LASP), University of Colorado. In the present work, the SEM observations serve as the primary reference for solar EUV variability over Solar Cycle 24. These data are used to scale the standard EUV spectral distribution and thereby provide realistic temporal inputs for ionization modeling under both quiet and varying solar activity conditions.

### 5.2.2 Computation of Solar EUV and X-ray Flux

The first task was to generate time-series of solar EUV and X-ray irradiance spanning Solar Cycle 24. To construct a realistic spectral forcing for the D-region ionization model, we used the 15-s averaged 26-34 nm solar flux measurements from the SEM onboard the SOHO. To reconstruct the full EUV spectrum, we employ the standard reference spectra covering $\sim$5-130 nm compiled by Torr and Hinteregger (1979) and Torr and Torr (1985). These spectra include both continuum emission and discrete spectral lines, including the solar Lyman-$\alpha$ line at 121.56 nm. The standard spectra are then normalized to actual solar activity levels by scaling with the ratio of the observed 26-34 nm flux from SOHO/SEM to the corresponding flux computed from the standard spectra. This normalization yields 15 s averaged, time-dependent EUV spectra that retain the spectral structure of the reference dataset while accurately matching the instantaneous solar irradiance. These spectra are subsequently used to compute $h$-dependent ionization rates across the D-region throughout the day.

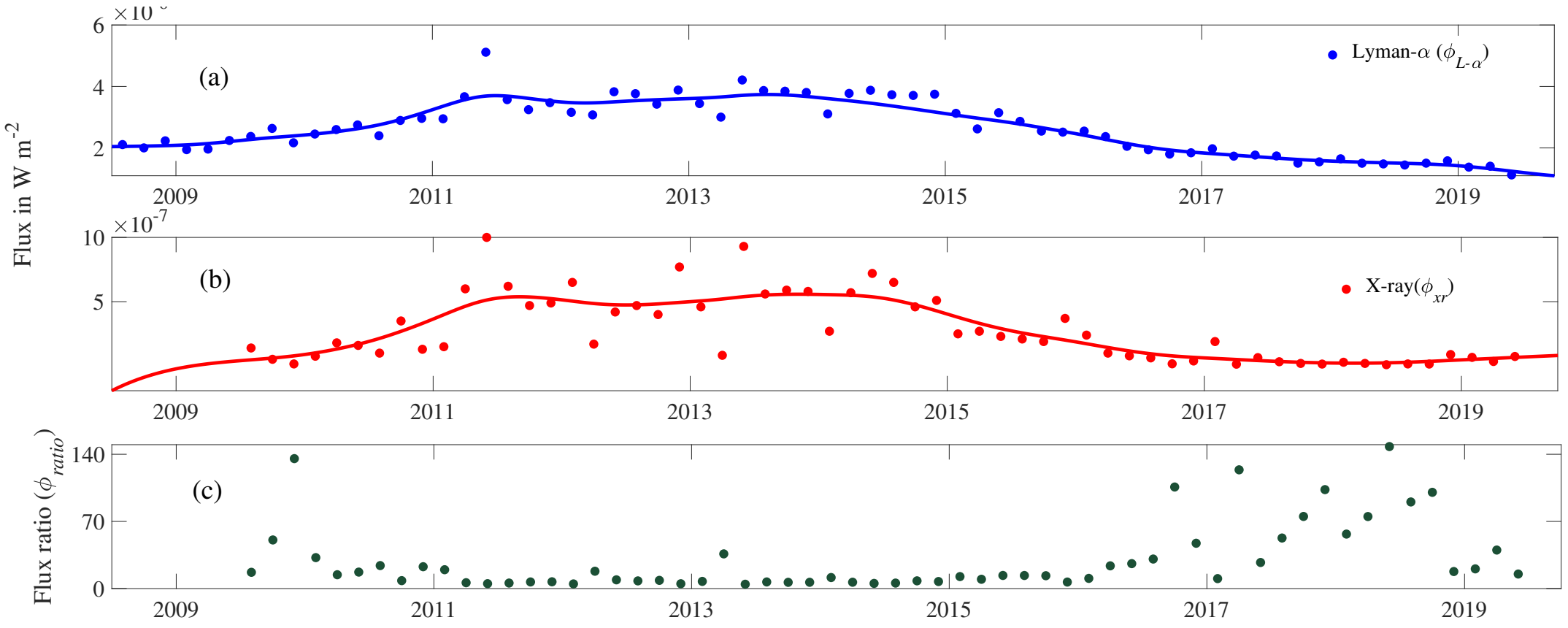

Figure 5.1: Variation of the daily average of (a) solar L-$\alpha$ flux ($\phi_{L\alpha}$), (b) solar X-ray flux ($\phi_{xr}$), and the (c) ratio of $\phi_{L\alpha}$ and $\phi_{xr}$ ($\phi_{ratio}$) ($\phi_{ratio}$ is a dimensionless number) for the 15th day of every alternate month (i.e., Jan, Mar, May, Jul, Sep and Nov) during Solar Cycle 24 (adopted from Chakraborty et al. (2024)).

In addition to the EUV spectral reconstruction, we incorporate the 11-year long-term behaviour of solar soft X-ray and L-$\alpha$ irradiance into our modeling framework. We computed the solar Lyman-$\alpha$ flux, $\phi_{L\alpha}$, corresponding to the 121.56 nm emission line. Daily averaged values are extracted for the 15th day of every alternate month throughout Solar Cycle 24 to construct a representative long-term profile. On the other hand, the background soft X-ray flux density, $\phi_{xr}$ ($\mathrm{W\,m^{-2}}$), was obtained from the GOES observations archived by NCEI-NOAA, following the same methodology used in our earlier studies. Only the quiet-time background values are considered, since the focus of this chapter is on the long-term solar-cycle modulation rather than transient flare-driven effects. To examine the relative contribution of Lyman-$\alpha$ and soft X-ray irradiance, we evaluate the ratio $\phi_{L\alpha}/\phi_{xr}$ ($\phi_{ratio}$) over the full duration of Solar Cycle 24. We plotted the Solar Cycle 24 variation of $\phi_{L\alpha}$, $\phi_{xr}$ and $\phi_{ratio}$ in Fig. 5.1. A similar methodology was followed by (Venkatesham et al. 2023), who reported a distinct ‘dual-peak’ feature in the Lyman-$\alpha$ irradiance during Solar Cycle 24. A comparable dual-peak structure is also evident in both our $\phi_{L\alpha}$ and $\phi_{xr}$ time series, consistent with the characteristic double-maximum pattern of Solar Cycle 24.

### 5.2.3 Computation of Rate of Ionization

The ionization rate ($q$) has two components, one for the contribution of solar EUV irradiance ($q_{uv}$) and the other one due to X-ray irradiance ($q_{xr}$). We followed Chapman’s (Chapman 1931) prescription (as employed in Chakraborty et al. (2016)) to compute the volumetric ionization rate due to EUV radiation including the L-$\alpha$ line. Chapman’s formulation was used to evaluate the altitude and time-dependent ionization rate $q_{uv}(h, t)$. The standard form of $q_{uv}(h, t)$ is,

$$q_{uv}(h,t) = \sum_i \int_{\nu_{\min}}^{\nu_{\max}} I_0(\nu,t)\, \exp\left[-\sum_j \sigma_j(\nu) \int_h^{\infty} n_j(h')\, C_h(h',\chi)\, dh'\right] \times \eta_i(\nu)\, \sigma_i(\nu)\, n_i(h)\, d\nu. \tag{5.1}$$

Where $I_0(\nu,t)\,d\nu$ denotes the spectral photon flux at the top of the atmosphere between $\nu$ and $\nu + d\nu$, $\sigma_i(\nu)$ is the photo-absorption cross section of the $i$-th neutral species, $n_i(h)$ is its number density, and $\eta_i(\nu)$ is the photo-ionization efficiency. The factor $C_h(h,\chi)$ is the grazing-incidence function that accounts for the increased slant path at $\chi$ (Rees 1989). For cross sections, neutral densities and ionization efficiencies in the D-region we adopted the standard parameterizations of Torr and Hinteregger (1979) and Torr and Torr (1985).

The ionization due to X-rays, $q_{xr}(h,t)$, was computed analogously using the same integral formulation but with X-ray spectral input and appropriate X-ray absorption cross sections (as described in the earlier chapter). Finally, the effective production rate used in the continuity equation was taken as the sum of the EUV (including Lyman–$\alpha$) and X-ray contributions,

$$q(h,t) = q_{uv}(h,t) + q_{xr}(h,t), \tag{5.2}$$

which was then employed together with the loss parameter $\alpha_{eff}(h,t)$ to compute the time evolution of $N_e(h,t)$, for which we used the similar method of solving the $t$ and $h$-dependent ECE (Eq. (4.1)) as discussed in previous chapter. This time we did this analysis for equatorial region and $45^\circ$N latitudes. Hence, for the first time we introduce the equatorial D-region ionospheric disturbances in our electron continuity-based model.

The modeling framework described above ensures that the D-region dynamics over Solar Cycle 24 are captured in a self-consistent, radiation-driven, altitude-resolved simulation framework. The subsequent sections present the results of this modeling exercise, evaluate the solar-cycle dependency of the D-region response, and discuss the implications for ionospheric diagnostics and VLF propagation studies.

### 5.2.4 Relative Sunspot Number

Sunspot number is one of the most prominent and widely used parameters for characterizing solar activity, providing a reliable proxy for tracking solar variability on monthly to decadal timescales. In this work, the relative sunspot number ($R_s$) was obtained from the World Data Center-SILSO (Royal Observatory of Belgium) and NASA, which provides standardized and long-term calibrated sunspot records.

The relative sunspot number is defined through the classical Wolf Sunspot Number Formula (Wolf 1851; Wolf 1856), as given in Eq. 1.50. For the purpose of studying long-term behavior during Solar Cycle 24, we computed the monthly mean of $R$, denoted as $R_s$, for every alternate month across the entire cycle. The long-term variation of the modeled electron density $N_e$ was then compared with the corresponding variation of $R_s$ to assess the degree of solar-cycle modulation. This comparison provides insight into how large-scale solar activity trends influence the ionization state of the D-region.

## 5.3 Behaviour of Solar X-ray and EUV Fluxes During the Cycle

The 11-year evolution of the two principal ionizing drivers of the D-region i.e., the solar soft X-ray flux ($\phi_{xr}$) and the solar Lyman-$\alpha$ flux ($\phi_{L\alpha}$) over the full duration of Solar Cycle 24 is shown in Fig. 5.1, along with their ratio $\phi_{ratio}$. A clear contrast is observed between low-activity and high-activity phases of the cycle. During the periods of reduced solar activity (2009-2011 and 2017-2019), $\phi_{L\alpha}$ remained significantly larger than $\phi_{xr}$, leading to $\phi_{ratio}$ values approaching $\sim 140$. In contrast, during the active phase of Solar Cycle 24 (2012-2014), the ratio reduced to the range 5-20, indicating that the soft X-ray flux became comparable in magnitude to the Lyman-$\alpha$ irradiance.

A characteristic “dual-peak” structure appears in both $\phi_{L\alpha}$ and $\phi_{xr}$, consistent with the findings of Venkatesham et al. (2023), who reported a similar double-maximum behaviour in the Lyman-$\alpha$ irradiance during Solar Cycle 24. In addition to these broad maxima, we also identify a pronounced and sharper enhancement around November 2011 in both $\phi_{L\alpha}$ and $\phi_{xr}$ (Fig. 5.1). This short-duration intensification corresponds to the well-known *Gnevyshev peak* (Gnevyshev 1963), produced by a brief episode of enhanced solar activity superimposed on the broader solar-maximum phase.

## 5.4 Effects of the Cycle on D-region Ionization Rate

The D-region ionization rate ($q$) is one of the key parameters to be affected by 11-year long Solar Cycle. As discussed earlier, here $q$ is calculated taking into account the effects of both solar EUV and X-ray radiation. So, $q = q_{uv} + q_{xr}$. In this section, we discuss about the altitude ($h$) profiles and 11-year long temporal profile of $q$ due to the Solar Cycle 24.

### 5.4.1 Effects of the Cycle on the Altitude Profiles of D-region Ionization Rate

The $q$-$h$ profile exhibits clear solar cycle dependence arising primarily from variations in the solar radiation fluxes. We compute the $h$-profiles using the electron continuity-based numerical model. These profiles are then used to evaluate the in-situ solar radiative forcing throughout Solar Cycle 24, beginning from $h$-resolved UV and X-ray ionization calculations. Using this framework, we are able to investigate in detail the $h$, latitude, and solar cycle variability of the ionization characteristics. To examine the evolution of the $h$-dependence of $q$, we computed $h$ profiles of $q$ at local noon (12:00 LT) on the 15th of January for every alternate year during Solar Cycle 24. This analysis was performed for both the equatorial latitude (Fig. 5.2a) and for 45°N (Fig. 5.2b). The following observations were made.

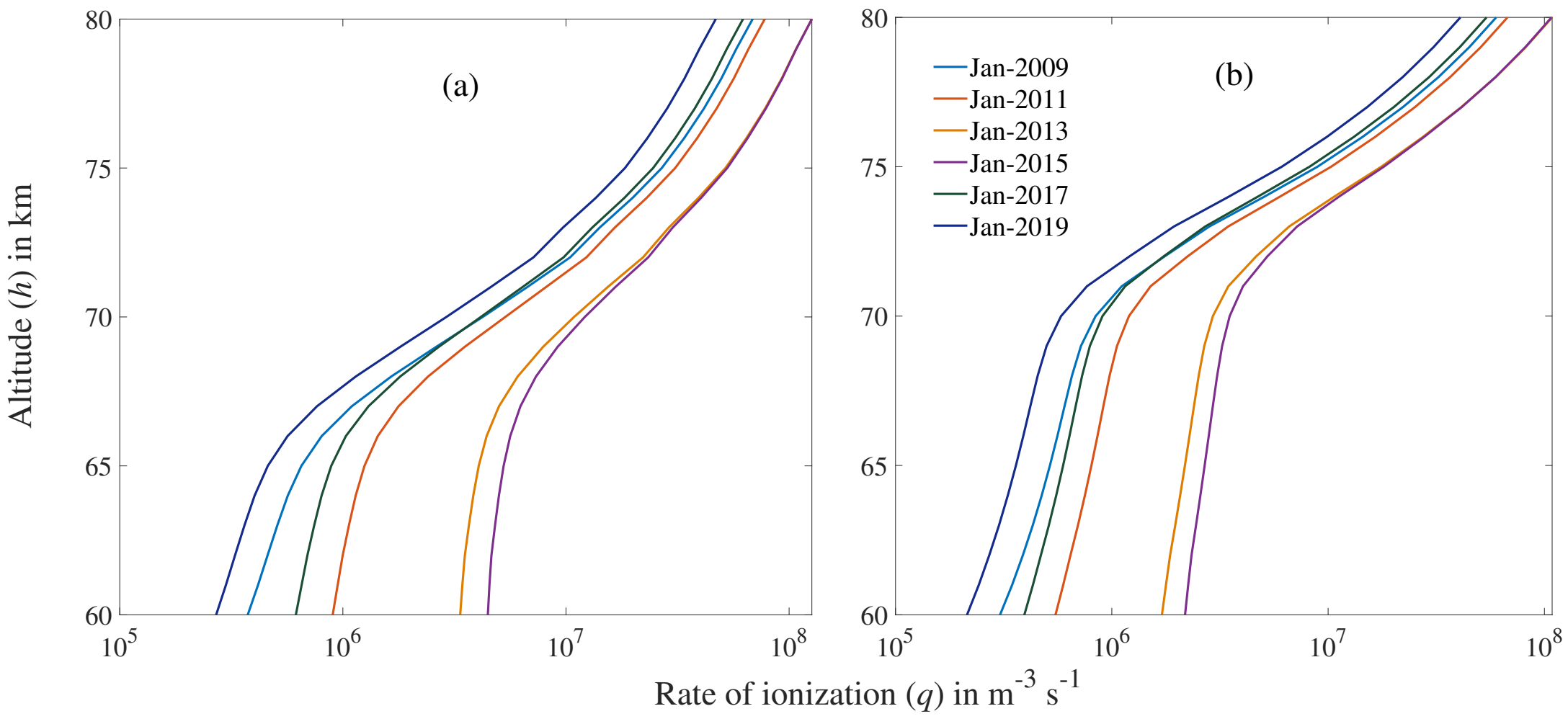

Figure 5.2: Altitude ($h$) profiles of the rate of ionization ($q$) at D-region for the month of January of every alternate year during Solar Cycle 24 over (a) equator and (b) N45 (adopted from Chakraborty et al. (2024)).

(i) The $h$-dependence of $q$ becomes increasingly pronounced at higher altitudes. This behaviour results partly from changes in chemical composition across successive layers of the lower ionosphere, and partly from the fact that the ratios of the grazing-incidence factors between adjacent altitudes are not uniform (Rees 1989). Moreover, ionization efficiency is inherently lower at reduced altitudes because solar radiation experiences cumulative absorption as it propagates downward, eventually becoming less effective as an ionizing agent near the lower boundary of the D-region. (ii) The $q$-$h$ profiles demonstrate a strong dependence on solar cycle variability. The total rate of ionization decreases slowly from the upper part of the considered altitude range down to approximately 80 km, below which it declines more sharply, producing a characteristic “hinge-like” structure at both latitudes (Fig. 5.2). At equatorial latitude, this hinge occurs around $h \approx 67$ km, whereas for 45°N it appears slightly higher, near $h \approx 70$ km. Because all profiles represent the month of January, when solar radiation is considerably more slanted at 45°N ($\chi \approx 60^\circ$) than at the equator ($\chi \approx 15^\circ$), the difference in hinge height likely reflects the differing solar-inclination conditions at the two latitudes. (iii) Distinct year-to-year differences are evident in the $q$-$h$ profiles. The highest ionization rates occur in January 2013, whereas the lowest values appear in January 2019. Notably, the January 2019 profiles (light-blue curves) lie below those of January 2009 (blue curves), indicating that the solar irradiance during the second minimum of Solar Cycle 24 (around 2019) was weaker than during the preceding minimum in 2009. Consequently, ionization levels in the lower ionosphere were at their lowest during the late cycle downturn in 2019 (Fig. 5.2).

### 5.4.2 Effects of the Cycle on D-region Ionization Rates

We computed $q_{xr}$ and $q_{uv}$ for the solar X-ray and EUV fluxes ($\phi_{xr}$ & $\phi_{uv}$) respectively. The detailed method of computation is stated in the earlier section. The long-term evolution of the ionization production rates due to soft X-rays ($q_{xr}$) and EUV radiation ($q_{uv}$) along with the ratio of $q_{uv}$ and $q_{xr}$ ($q_{\text{ratio}}$) over Solar Cycle 24 is shown in Fig. 5.3.

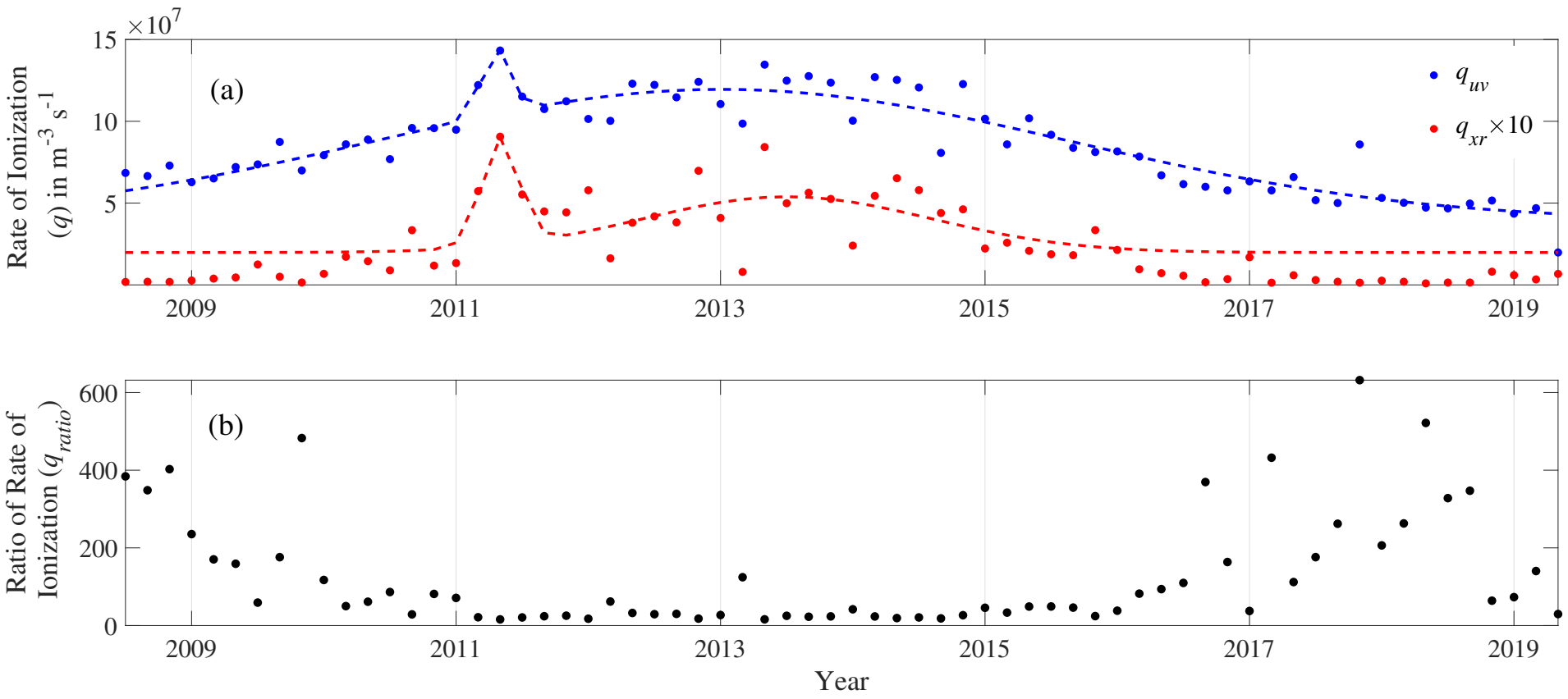

Figure 5.3: Variations of (a) the rate of ionization due to solar EUV ($q_{uv}$) (b) and X-ray ($q_{xr}$) (red dots) flux are plotted. (bottom) The ratio of $q_{uv}$ and $q_{xr}$ ($q_{ratio}$) during Solar Cycle 24 over equatorial D-region at 80 km altitude. A standard polynomial fitting is done (adopted from Chakraborty et al. (2024)).

Both components exhibit significant variability that closely follows the overall progression of solar activity. A similar enhancement in ionization during solar-maximum periods was also reported by Reid (1976). During the solar-minimum phases at the beginning and end of the cycle, $q_{xr}$ remained substantially smaller than $q_{uv}$. For visualization, we multiplied $q_{xr}$ by a factor of 10 in Fig. 5.3 to place its magnitude on a scale comparable to that of $q_{uv}$. The $q_{ratio} = q_{uv}/q_{xr}$ spans approximately 10 to 150 throughout the cycle. Notably, during solar-maximum years, $q_{xr}$ and $q_{uv}$ attain comparable values, producing $q_{ratio}$ within 10-30, whereas during solar minimum, $q_{ratio}$ exceeds 100. This clearly demonstrates that ambient EUV radiation dominates over soft X-rays in driving ionization in the D-region under quiet-Sun conditions.

Earlier, we identified a distinct enhancement in both $\phi_{L\alpha}$ and $\phi_{xr}$ around November 2011 (Fig. 5.1), corresponding to the well-known Gnevyshev peak (Gnevyshev 1963). This short-lived intensification in solar output resulted in corresponding increases in both $q_{uv}$ and $q_{xr}$, indicating that the Gnevyshev peak imprinted a noticeable signature on D-region ionization (Fig. 5.3). The correlation coefficient between the Lyman-$\alpha$ irradiance variation in Fig. 5.1 and the $q_{uv}$ values (blue points in Fig. 5.3) is 0.96. Likewise, the correlation between soft X-ray irradiance (Fig. 5.1) and $q_{xr}$ (red points in Fig. 5.3) is 0.99, demonstrating a strong correspondence between solar radiative forcing and the modeled ionization production rates.

## 5.5 Effects of the Cycle on D-region Electron Density

All aforementioned dependencies of $q$ led us towards a clear solar cycle dependency of D-region electron density $N_e$, which is again one of the key parameters to be studied in this subject. We discuss about the altitude variation, annual altitude and 11-year long temporal profile of $N_e$. We further validated our modelled $N_e$ with the its IRI-obtained counterpart ($N_{e,iri}$).

### 5.5.1 Effects of the Cycle on the Altitude Profiles of D-region Electron Density

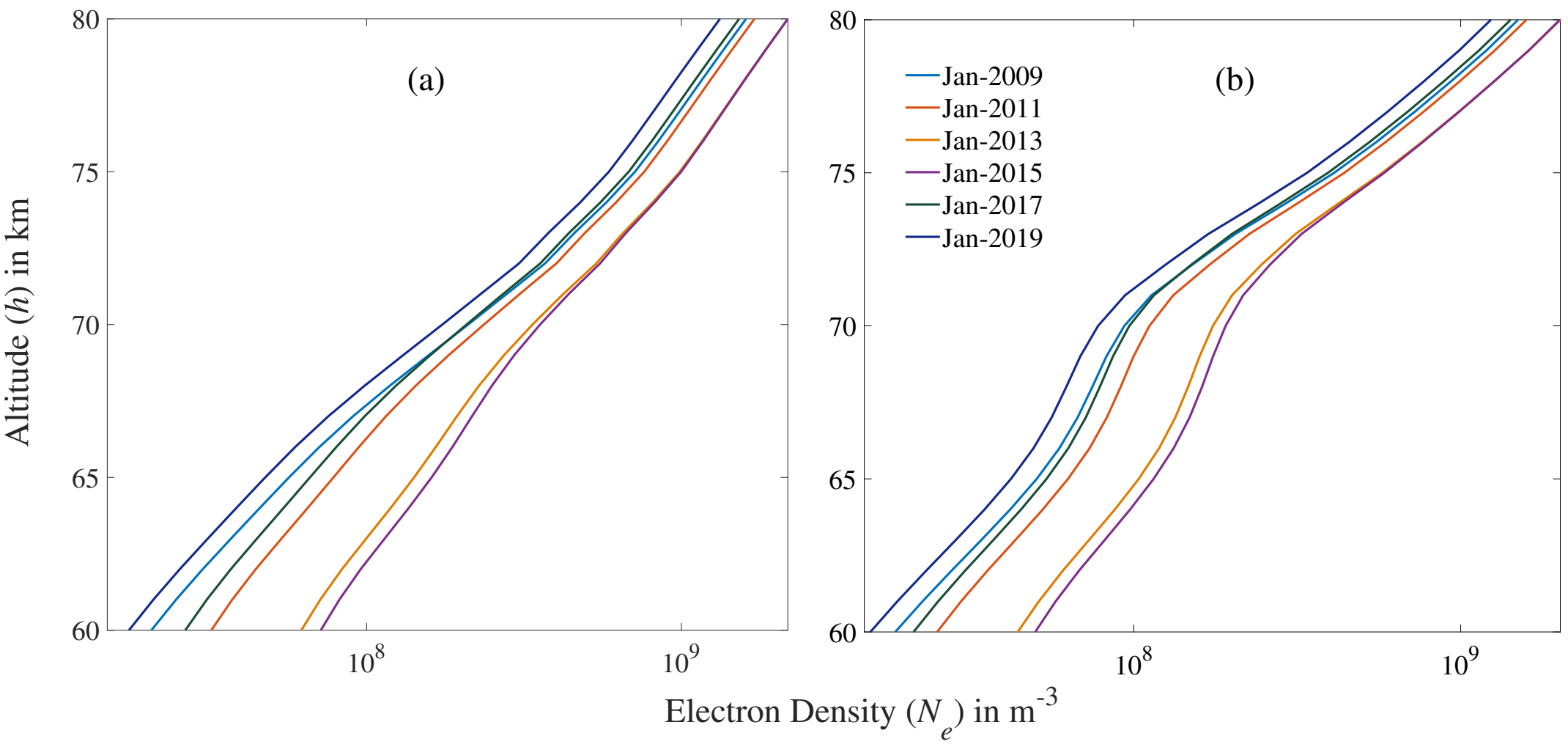

Figure 5.4: Altitude ($h$) profiles of electron density ($N_e$) at D-region for the month of January of every alternate year during Solar Cycle 24 over (a) equator and (b) $45^\circ$N (adopted from Chakraborty et al. (2024)).

The $h$-dependencies of the electron density profiles $N_e$ during the Solar Cycle 24, are illustrated in Fig. 5.4. For this, we consider only the electron density distribution at local noon, rather than its full diurnal evolution. At 80 km, the electron density varies from approximately $1.2 \times 10^9 \, \mathrm{m}^{-3}$ during the solar minimum (2019) to about $2.3 \times 10^9 \, \mathrm{m}^{-3}$ during the solar maximum (2013), nearly a twofold increase. At 60 km, the enhancement is even more substantial, increasing from roughly $2 \times 10^8$ to $8 \times 10^8\,\mathrm{m}^{-3}$, i.e., a factor of about four. Furthermore, the similar “hinge-like” structure of $q - h$ profile is observed for $N_e - h$ profile as well, but this time the hinge is lesser sharp and in both equatorial and $45^\circ$N latitudes the hinge appeared at almost same $h$ ($\sim 72$)km. As $N_e$ has a good amount of annual variation, as it is discussed earlier in this thesis, we move to the annual $h$ profiles of $N_e$.

### 5.5.2 Effects of the Cycle 24 on the Annual Altitude Profiles of D-region Electron Density

To investigate the annual characteristics of the $N_e$–$h$ profile, we selected two representative years: 2013 (solar maximum) and 2019 (solar minimum). For each year, electron density profiles were computed on the 15th day of every alternate month. The results for 2013 are shown for the equatorial latitude (Fig. 5.5a) and for $45^\circ$N (Fig. 5.5b), while the corresponding 2019 profiles are shown in Figs. 5.5(c) and 5.5(d). The following features are noted.

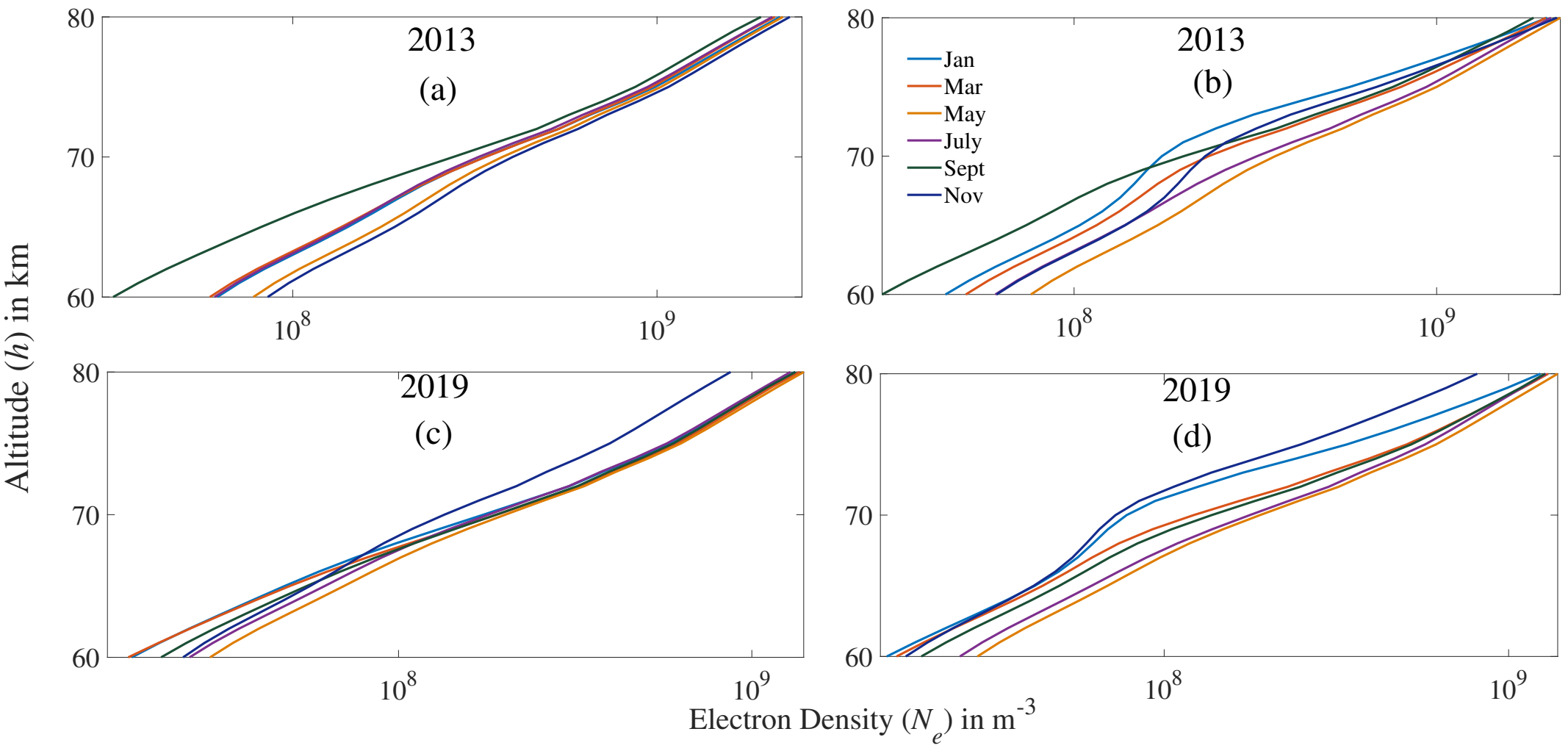

Figure 5.5: Altitude ($h$) profiles of D-region electron density ($N_e$) for the months of Jan, Mar, May, Jul, Sep & Nov of 2013 and 2019 over (a & c) equator and (b & d) $45^\circ$N are shown respectively (adopted from Chakraborty et al. (2024)).

(i) The $N_e$-$h$ profile exhibits a strong annual dependence at both latitudes. A clear spread in electron density values is evident from January through November, although the magnitude of this spread is not uniform across altitudes. For example, at the equatorial latitude in 2013 (Fig. 5.5a), November displays the lowest $N_e$ for $h > 70$ km, whereas July (violet curve) shows the minimum $N_e$ for $h < 70$ km. (ii) The annual variability has a marked latitude dependence. The spread of the $N_e$-$h$ curves is considerably larger at $45^\circ$N (Figs. 5.5b and 5.5d) than at the equator, for both solar maximum and minimum years. The more slanted solar radiation at mid-latitudes, particularly during off-equinox months, is likely responsible for this enhanced variability (Chakraborty and Basak 2020).(iii) Annual behaviour also depends strongly on the Solar Cycle 24. During solar minimum, the generally lower ionization rates at all altitudes produce reduced $N_e$ values. Additionally, the annual spread is more pronounced in 2019 (Figs. 5.5c and 5.5d), consistent with the weaker and more variable ionizing fluxes characteristic of the declining phase of Solar Cycle 24.

### 5.5.3 Temporal Profile of D-region Electron Density & Its Relation with SPN

We computed $N_e$ at local noon (12:00 LT) at $h = 80$ km for the $15^{\text{th}}$ day of every alternate month throughout Solar Cycle 24, just like as we did for $q$. This analysis was carried out for both the equatorial latitude (Fig. 5.6a) and for $45^\circ$N (Fig. 5.6b). For comparison, we also plotted the monthly averaged sunspot number $R_s$ (Fig. 5.6c), since sunspot number is one of the most reliable and convenient indicators of solar-cycle activity (Newkirk Jr and Frazier 1982). Polynomial fits were applied to the $N_e$ and $R_s$ data to highlight their overarching trends.

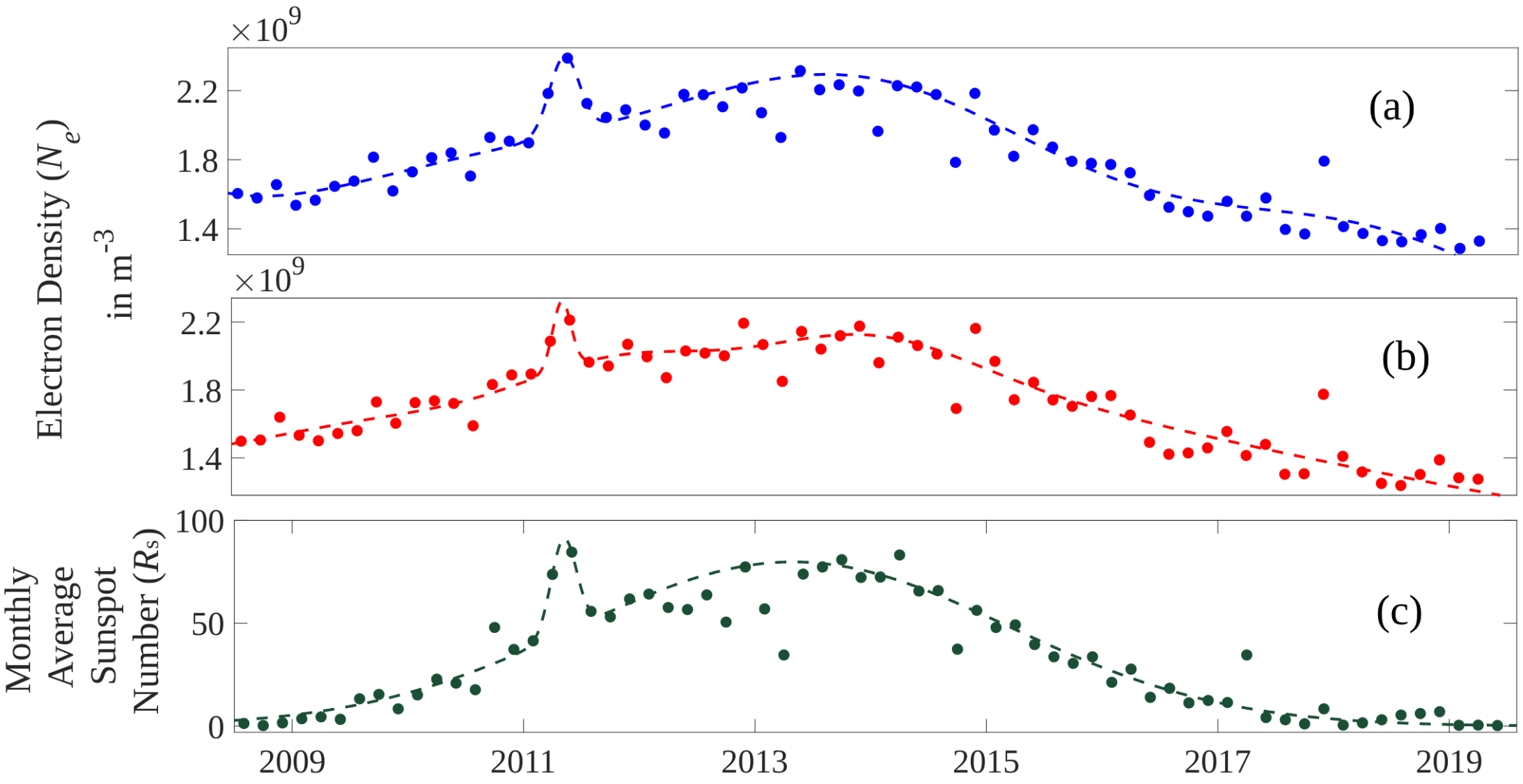

Figure 5.6: 11-year long-term variation of D-region electron density ($N_e$) (at 80 km altitude) over (a) the equator and (b) $45^\circ$N during Solar Cycle 24. (c) A similar variation of the monthly average of SPN ($R_s$). A standard polynomial fitting is done (adopted from Chakraborty et al. (2024)).

(i) A substantial variation in $N_e$ is observed across the full span of Solar Cycle 24, and this variability shows a clear dependence on latitude. (ii) The characteristic “dual peak” structure of Solar Cycle 24 is distinctly manifested in both the $N_e$ and $R_s$ profiles. The first peak occurs between September and November 2011, while the second, broader maximum spans December 2013 to May 2014. At the equatorial latitude (Fig. 5.6a), $N_e$ increases from approximately $1.8 \times 10^9 \, \mathrm{m}^{-3}$ during the 2009 solar minimum to about $2.3 \times 10^9 \, \mathrm{m}^{-3}$ at the first maximum in November 2011. It subsequently decreases to around $2.0 \times 10^9 \, \mathrm{m}^{-3}$ between January 2012 and September 2013, before rising again to approximately $2.2 \times 10^9 \, \mathrm{m}^{-3}$ at the second maximum in March 2014. Thereafter, it gradually declines toward the extended minimum phase. A similar dual-peak behaviour occurs at $45^\circ$N (Fig. 5.6b), although the absolute $N_e$ values differ from those at the equator, as expected (Chakraborty and Basak 2020). Since lower-ionospheric electron density is directly modulated by solar irradiance, the $N_e$ profile closely follows the dual-peak pattern evident in both the $R_s$ and solar flux series (Fig. 5.1). (iii) Although the increase in $R_s$ from solar minimum to maximum is approximately 80–90%, the corresponding change in $N_e$ is somewhat smaller: about 70% at the equator and roughly 55% at $45^\circ$N. This difference reflects the nonlinear and $h$-dependent sensitivity of the D-region ionosphere to solar radiative forcing.

### 5.5.4 Collocation of Modelled D-region Electron Density and Its IRI-counterpart with SPN during the Cycle

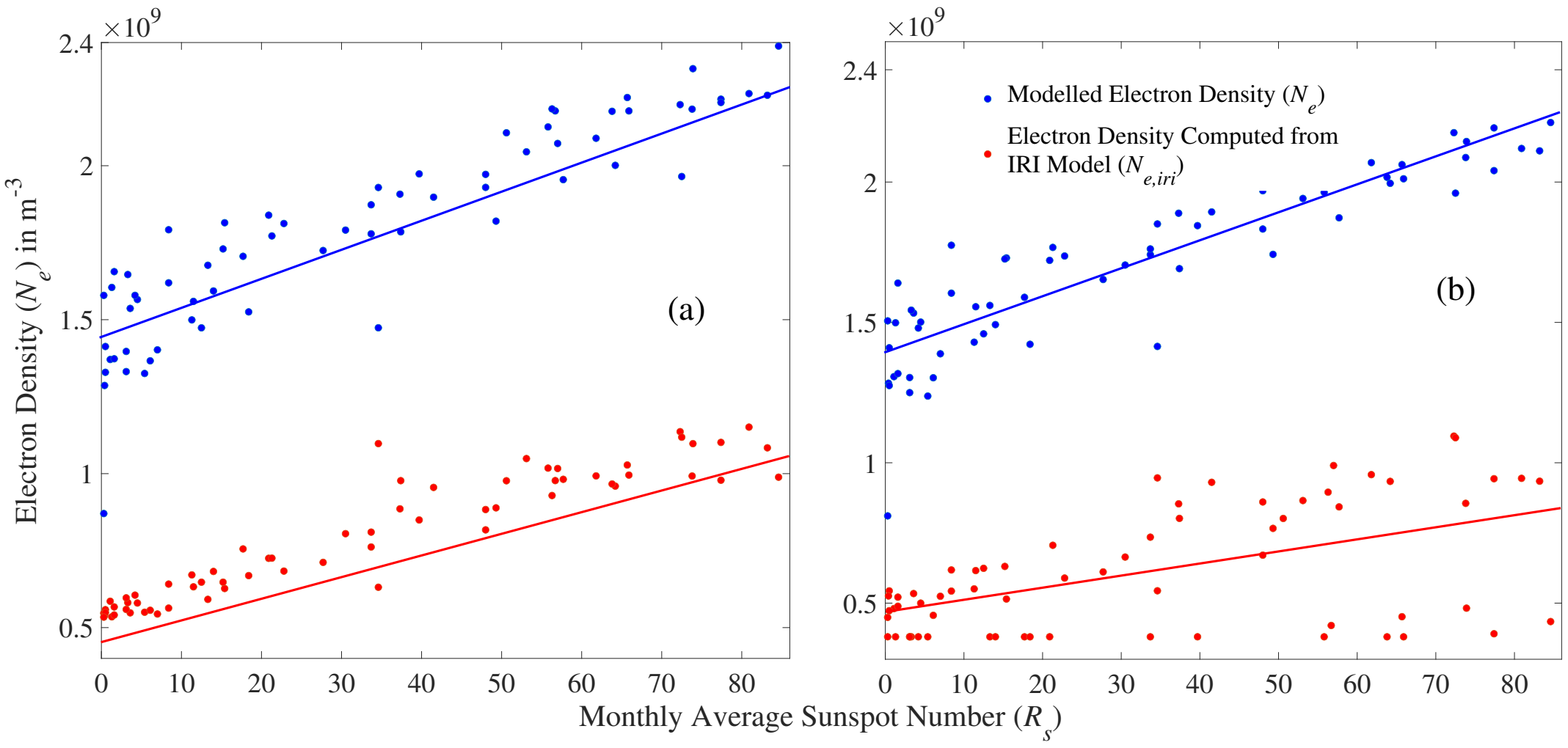

Figure 5.7: Variation of the modeled D-region electron density ($N_e$) (at 80 km altitude) (blue) and its IRI-2020 counterpart ($N_{e,iri}$) (red) during Solar Cycle 24 over (a) the equator and (b) N45 is plotted as a function of the monthly average of SPN ($R_s$). A linear fitting is done on them (adopted from Chakraborty et al. (2024)).

We compared the modeled electron density $N_e$ with its IRI-2020-counterpart ($N_{e,iri}$) at $h = 80$ km as functions of the monthly averaged sunspot number $R_s$ over Solar Cycle 24. This analysis was carried out for both the equatorial latitude (Fig. 5.7a) and $45^\circ$N (Fig. 5.7b). The following observations were made.

(i) Both $N_e$ and $N_{e,iri}$ show an almost linear variation with $R_s$. Since an increase in $R_s$ reflects enhanced solar activity (Hoyt and Schatten 1998; Clilverd et al. 2006; Lukianova and Mursula 2011; Clette et al. 2014a), the results indicate that the D-region electron density responds approximately linearly to the level of solar activity. A similar relationship was previously reported for the F-region electron density, which follows a quasi-linear dependence on a running average of $R_s$ (Bullen 1961).

(ii) The magnitude of $N_e$ is found to be roughly three times larger than that of $N_{e,iri}$, and the slopes of their linear fits differ at both latitudes. The slope values ($m$) and the corresponding goodness-of-fit ($\kappa^2$) for the $N_e$ and $N_{e,iri}$ versus $R_s$ relations are listed in Table 5.1. We find larger slopes at the equatorial latitude ($s = 1.016 \times 10^7$ and $7.023 \times 10^6$ for $N_e$ and $N_{e,iri}$, respectively) than at $45^\circ$N ($m = 9.9 \times 10^6$ and $4.3 \times 10^6$, respectively). These values quantify the sensitivity of the D-region electron density to solar-cycle variability.

Table 5.1: Gradient of slopes ($m$) and goodness of fit ($\kappa^2$) of the linear fitting on $N_e$-$R_s$ & $N_{e,\mathrm{iri}}$-$R_s$ profiles in Fig. 5.7

| Latitude | Electron density | Gradient of slope in ($m$) in $\mathrm{m}^{-3}$ | Goodness of fit ($\kappa^2$) |
| --- | --- | --- | --- |
| Equator | $N_e$ | $1.016 \times 10^7$ | 0.8195 |
| Equator | $N_{e,\mathrm{iri}}$ | $7.023 \times 10^6$ | 0.8913 |
| $45^\circ$N | $N_e$ | $9.9 \times 10^6$ | 0.8003 |
| $45^\circ$N | $N_{e,\mathrm{iri}}$ | $4.3 \times 10^6$ | 0.2881 |

The IRI-2020 model is generally more reliable for the E and F-regions, while its performance in the D-region is less accurate. Several studies have shown that IRI tends to underestimate electron density at lower ionospheric altitudes (Danilov et al. 1995; Bilitza 1998; Coïsson et al. 2006; Venkatesh et al. 2014; Singh et al. 2021). This is primarily because D-region chemistry depends on reaction rate parameters that are not precisely known and vary between empirical studies; as a result, the effective recombination coefficients ($\alpha_{eff}$) also carry significant uncertainty (Glukhov et al. 1992; Palit et al. 2013b; Palit et al. 2015). Therefore, rather than comparing absolute $N_e$ values with those from IRI, we focus on the relative variations of electron density with respect to solar-cycle phase, annual progression, and latitude.

(iii) Finally, $N_{e,iri}$ at $45^\circ$N (Fig. 5.7b) exhibits a noticeably larger scatter than at the equatorial latitude, suggesting a reduced consistency of the IRI–2020 model in representing D-region behaviour at mid-latitudes.

In summary, this chapter examined how variations in solar EUV, L-$\alpha$, and soft X-ray irradiance throughout Solar Cycle 24 influenced the ionization environment of the D-region. The combined EUV-X-ray ionization rates reproduced the characteristic dual-peak structure of the cycle and reflected transient enhancements such as the Gnevyshev peak. Both $q$ and $N_e$ showed marked altitude, latitude, and annual dependencies, with higher altitudes and mid-latitudes exhibiting stronger sensitivity to solar-cycle forcing. Comparison with IRI-2020 confirmed that although the model captures qualitative trends, it underestimates the absolute D-region electron density.

Overall, this chapter provides an integrated picture of how Solar Cycle 24 modulated the D-region through coupled solar-cycle, annual, altitudinal, and latitudinal processes. These results build a robust physical foundation for understanding long-term ionospheric variability and will serve as a reference for future cycle-to-cycle comparisons and predictive modeling frameworks.

# 6. Integrated Autonomous Model of Solar Flare-Induced VLF Signal Perturbation

## 6.1 Introduction

In the preceding chapters, the response of the D-region ionosphere to solar flares was investigated primarily through direct modeling of electron density variations and their temporal, latitudinal, annual, and solar-cycle dependencies. In the present chapter, this modeling framework is extended by incorporating sub-ionospheric VLF radio wave propagation as an independent validation tool. This marks the first instance in this thesis where VLF signal perturbations are explicitly employed, not as an input or constraint, but solely to assess the self-consistency and physical realism of the ionospheric model outputs.

We present here an integrated and fully autonomous modeling framework that couples three essential components: (i) numerical solution of the D-region ECE to obtain time-dependent electron density profiles, (ii) log-linear extraction of D-region ionospheric reflection parameters $h' \& \beta$ and (ii) forward modeling of sub-ionospheric VLF signal propagation using the LWPC framework (Ferguson and Snyder 1998) (discussed later in this chapter). The coupling of these components enables a physically grounded end-to-end simulation chain, beginning with solar flare-driven ionization and culminating in observable VLF amplitude perturbations at ground-based receivers.

The analysis focuses on three short VLF transmitter-receiver paths located in distinct geographical regions spanning low and mid-latitudes. For consistency and robustness, three C-class solar flares were selected such that all three events produced simultaneous VLF signal perturbations along each of the chosen propagation paths. During each flare event, the spatio-temporal evolution of the electron density, $N_e(t, h)$, is computed by numerically solving the ECE following the methodology developed in earlier works. The required ionospheric inputs, including the effective recombination coefficient $\alpha_{eff}$ and related chemical parameters, are adopted from established literature to ensure physical realism. The resulting altitude-dependent electron density profiles are evaluated at multiple locations along each VLF propagation path. These profiles are then parameterized using Wait's empirical ionospheric model (Wait and Spies 1964) to extract the effective reflection height ($h'$) and sharpness factor ($\beta$). These parameters are often referred as Wait's parameters or D-region ionospheric reflection parameters. The derived $h', \beta$ pairs serve as inputs to the LWPC code, allowing the simulation of VLF signal amplitudes ($A_{sim}$) corresponding to the evolving ionospheric conditions. The simulated amplitudes are subsequently compared with the observed VLF amplitudes ($A_{obs}$) to evaluate model performance.

Importantly, this estimation is carried out without the use of predefined empirical ionospheric boundary conditions or parameters derived directly from VLF observations, which could otherwise introduce subjective bias into the computation. As a result, the framework operates independently of observational tuning and is therefore referred to as an “autonomous” modeling approach. The methodological details of this framework are presented in the following sections.

In addition to direct amplitude comparison, we compute the spatial variation of the attenuation coefficient ($\gamma$) along each propagation path for the first three Earth-ionosphere waveguide modes. This mode-resolved attenuation analysis provides deeper physical insight into how solar flare-induced ionospheric modifications affect VLF propagation. In particular, it proves essential for interpreting cases of weak, delayed, or negative VLF signal responses that cannot be explained solely through amplitude comparisons. By examining both $A_{sim}$ & $A_{obs}$ the present framework enables a more comprehensive and physically transparent validation of the modeled D-region dynamics during solar flare events.

## 6.2 Sub-ionospheric VLF Signal Monitoring

In order to validate the modeled D-region ionospheric response, sub-ionospheric VLF signal observations are utilized in this study. This section describes the ground-based VLF receiving systems, data acquisition and logging procedures, and the transmitter-receiver propagation paths considered for the analysis. These observational components form the basis for comparing the simulated VLF signal characteristics with their measured counterparts.

### 6.2.1 VLF Signal Receiving System

VLF radio waves (3–30 kHz) propagate within the Earth–ionosphere waveguide and are highly sensitive to variations in the D-region electron density ($N_e$). Changes in $N_e$ directly influence the amplitude and phase of VLF signals, making them effective tools for monitoring lower ionospheric perturbations. In this thesis, VLF signals from high-power transmitters were recorded at multiple receiving stations to investigate sub-ionospheric propagation characteristics. These transmitters provide stable and continuous signals that propagate over long distances, enabling remote sensing of ionospheric conditions along the propagation path.

The primary observational data used in this work were obtained from VLF receiving systems developed and maintained by the Indian Centre for Space Physics (ICSP), including both the Integrated Campus (Kolkata) and the Ionospheric Earthquake Research Centre and Optical Observatory (IERCOO) (West Midnapore). In addition, complementary VLF observations from the German Aerospace Center (DLR), Germany, have been incorporated to support the analysis.

Each ICSP receiving system consists of an antenna, a low-noise amplification stage, and a digitization unit. Magnetic loop antennas were primarily employed due to their directional sensitivity and robustness against environmental noise, while electric field antennas were used in specific configurations as complementary sensors. The received signals were amplified and digitized using sound card-based acquisition systems, and the resulting data were processed to obtain VLF signal amplitudes.

### 6.2.2 Data Acquisition and Logging

Continuous data acquisition is essential for capturing ionospheric variability across different timescales. The VLF receiving systems operate on a $24 \times 7$ basis, with precise time synchronization achieved using GPS signals. This ensures accurate temporal alignment of observations across multiple stations.

This data acquisition framework is implemented at the VLF receiving stations of the Integrated Campus of ICSP (Kolkata) as well as at IERCOO, enabling coordinated and continuous monitoring of sub-ionospheric signals. The data logging system primarily utilizes ‘Audacity’ for real-time waveform recording, ‘Speclab’ for broadband spectral monitoring and data storage, and ‘UltraMSK’ for long-term monitoring of VLF signal amplitude and phase from multiple transmitters.

A typical VLF receiving setup at the Integrated Campus of ICSP (Kolkata) is shown in Fig. 6.1. This observational framework enables continuous monitoring of ionospheric responses to solar flares, seasonal variations, and other space weather phenomena, and serves as the primary validation dataset for the modeling work presented in this thesis.

## 6.3 Selection of Signal Propagation Paths and Solar Flares

The selection of appropriate signal propagation paths and solar flare events is a crucial step in ensuring the reliability and physical relevance of the present analysis. Since sub-ionospheric VLF signal characteristics are strongly dependent on the geometry of the propagation path and the prevailing ionospheric conditions, careful consideration is required in choosing paths that effectively sample different latitudinal regimes. In addition, the choice of solar flare events plays a key role in examining the ionospheric response under varying levels of solar forcing. By combining suitably selected propagation paths with representative solar flare events, this study aims to capture the spatial and temporal variability of the D-region ionosphere in a consistent and systematic manner.

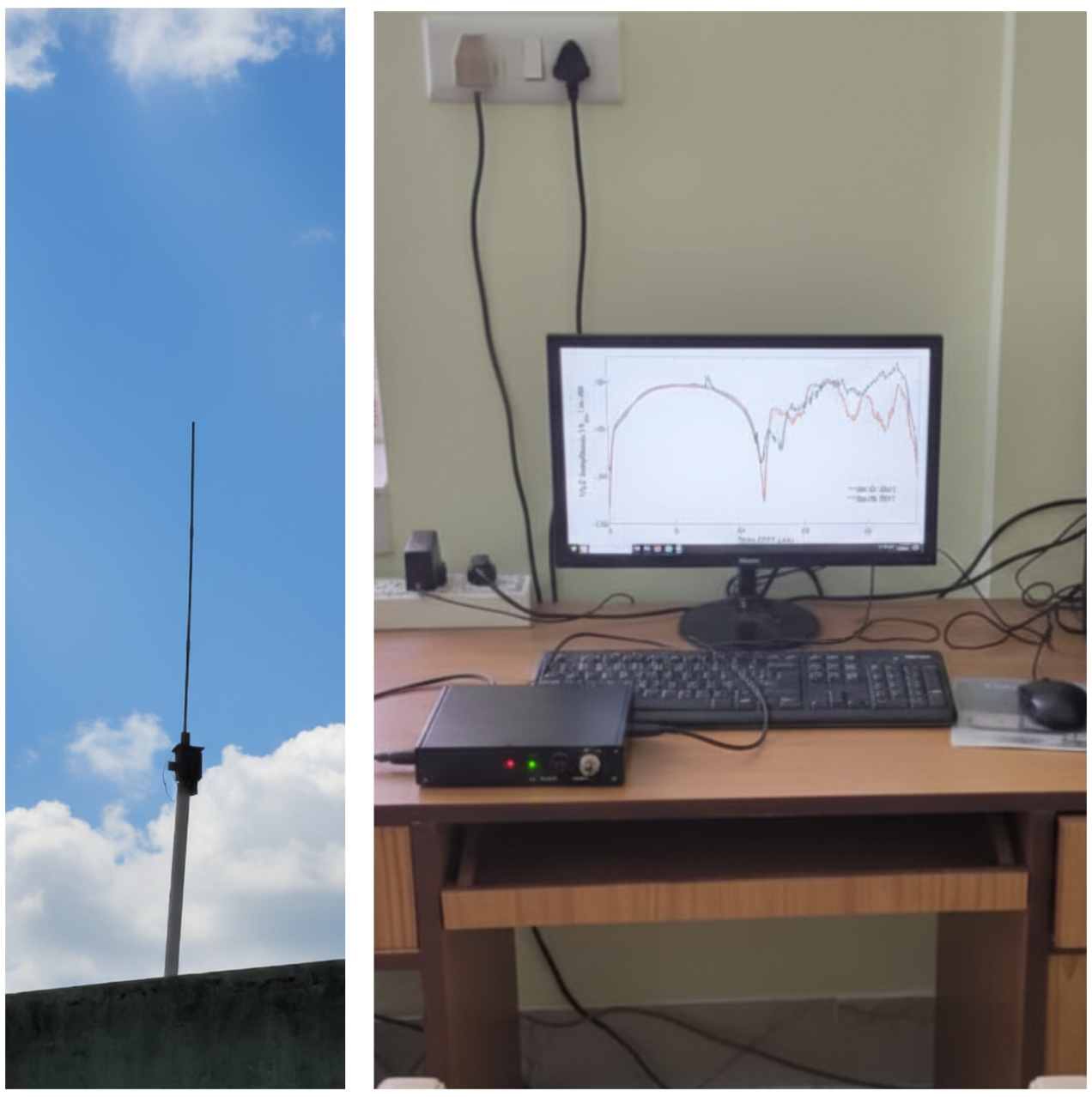

Figure 6.1: VLF signal receiving station of ICSP’s integrated campus (Kolkata) with antenna (left) and analogue-to-digital conversion device connected to a computer system for data logging purposes (right).

### 6.3.1 Signal Propagation Paths

We consider a set of sub-ionospheric VLF signal propagation paths spanning two distinct latitudinal sectors. The first path extends from the VTX/18.2 kHz naval transmitter located at Vijaynarayanam, Tamil Nadu, India ($8^\circ 23' 13.2''$N, $77^\circ 45' 7.2''$E) to the receiving station at the Ionospheric and Earthquake Research Centre and Optical Observatory (IERCOO), Sitapur, West Bengal, India ($22^\circ 30' 36''$N, $87^\circ 47' 24''$E). This path primarily samples low to mid-latitude ionospheric regions.

The second propagation path is selected between the GQD/22.1 kHz transmitter situated at Anthorn, Cumbria, United Kingdom ($54^\circ 54' 36''$N, $3^\circ 16' 48''$E) and the receiving station at the Institute for Solar–Terrestrial Physics, German Aerospace Agency (DLR-SO), Neustrelitz, Germany ($53^\circ 19' 48''$N, $13^\circ 4' 12''$E), hereafter referred to as NTZ. This path represents a predominantly mid-latitude propagation scenario.

In addition, a third VLF propagation path is considered from the NSY/45.9 kHz transmitter located at Niscemi, Italy ($37^\circ 7' 32''$N, $14^\circ 26' 9.6''$E) to the same NTZ receiving station. Together, these three paths allow investigation of solar-flare-induced VLF perturbations over different geographic regions and latitudinal regimes. These three different VLF signal propagation paths are shown in Fig. 6.2.

The use of three VLF propagation paths in this study is sufficient to validate the integrated autonomous modeling framework because the primary objective is physical verification of the end-to-end modeling chain rather than statistical generalization over a large ensemble of paths. Each selected path samples a distinct ionospheric environment in terms of latitude, path length, ground conductivity, and Earth-ionosphere waveguide geometry, thereby introducing natural diversity in propagation conditions. Collectively, the three paths span low to mid-latitude regions and different longitudinal sectors, allowing the model to be tested under varying solar zenith angle ($\chi$), background ionospheric states, and modal interference characteristics.

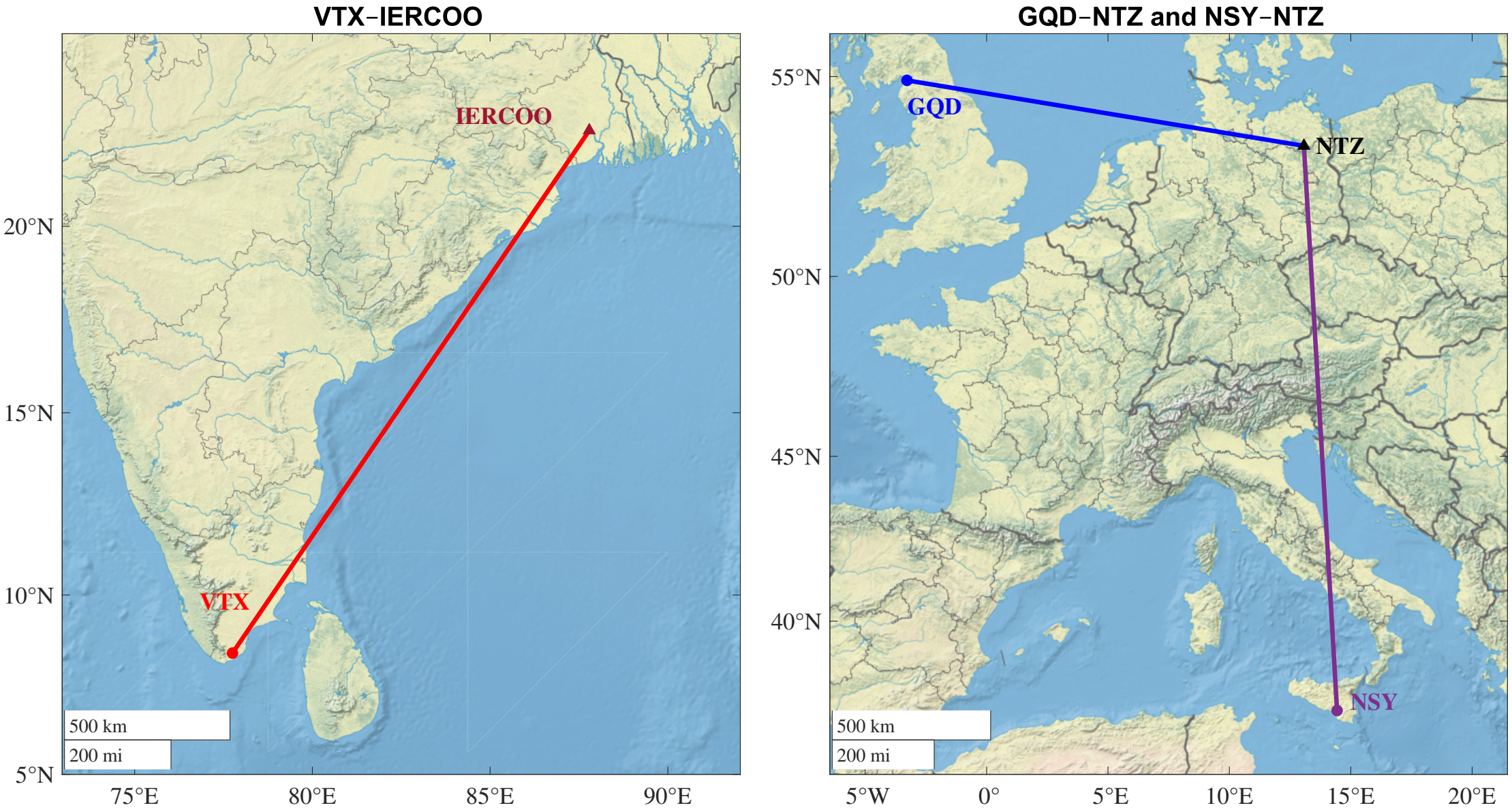

Figure 6.2: Three VLF signal propagation paths (a) VTX-IERCOO, (b) GQD-NTZ & NSY-NTZ (Basemap data: © Esri, HERE, Garmin, FAO, NOAA, USGS) (adopted from Chakraborty et al. (2026a)).

Furthermore, VLF propagation is controlled by a limited number of dominant waveguide modes, particularly for short to moderate propagation distances. In such cases, the first few modes largely determine the observed signal amplitude and attenuation. By selecting three paths with differing modal compositions and attenuation behaviour, the sensitivity of the modeled D-region electron density perturbations to contrasting propagation environments can be effectively assessed. Consistent reproduction of the observed VLF responses across these independent paths therefore provides a robust test of the physical consistency of the modeling framework.

Finally, the simultaneous detection of flare-induced VLF perturbations along all three paths ensures that the validation is not influenced by localized ionospheric effects or instrumental biases. Agreement between simulated and observed VLF signals across multiple, geographically distinct paths thus constitutes a stringent and sufficient validation of the coupled ECE-LWPC methodology, rendering the inclusion of additional paths unnecessary for the primary objectives of this study.

### 6.3.2 Solar Flares

We carefully selected three C-class solar X-ray flares: C3.3, C3.4, and C4.1 that occurred on 27 March, 18 April, and 9 July 2017, respectively. The corresponding flare peak times in Universal Time (UT) were approximately 11:13, 09:40, and 09:15 hours. These events were chosen because they produced clear and simultaneous VLF signal perturbations along all selected propagation paths, thereby providing a consistent observational basis for validating the integrated modeling framework. The corresponding $\phi_{xr}(t)$ and computed $N_e(t)$ along the midway of chosen three propagation paths for these three solar flares are shown in Fig. 6.3.

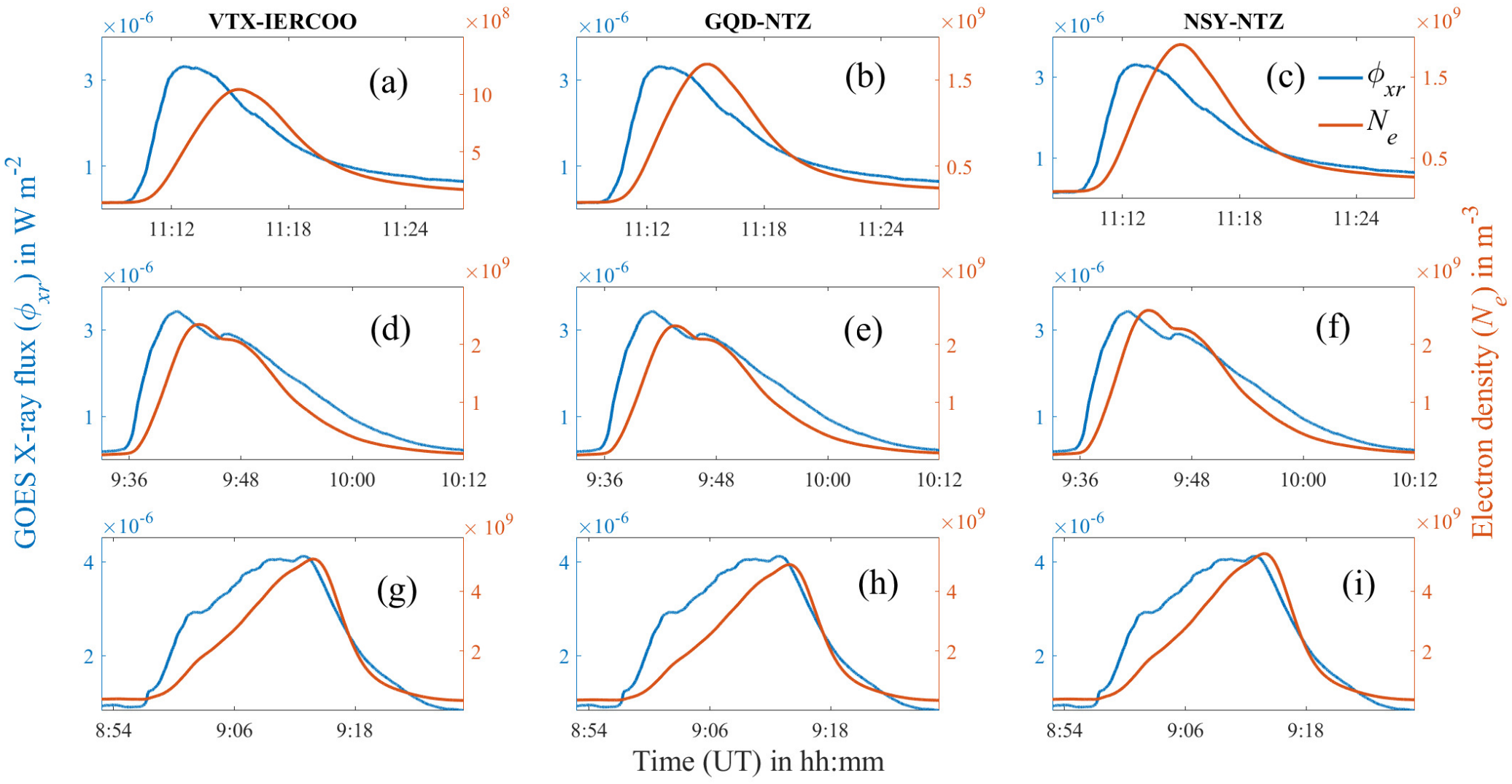

Figure 6.3: Temporal profiles of X-ray flux ($\phi_{xr}$) and D-region electron density ($N_e$) for C3.3 (a-c), C3.4 (d-f) and C4.1 (g-i) classes of solar flares over the mid-points of VTX-IERCOO (a,d,g), GQD-NTZ (b,c,h) and NSY-NTZ (c,f,i) signal propagation paths (adopted from Chakraborty et al. (2026a)).

C-class solar flares were deliberately chosen for this study as they represent an optimal regime for assessing the robustness and physical consistency of the coupled ionospheric and VLF propagation model. In contrast to intense M- or X-class flares, which can cause saturation effects and extreme modifications in the lower ionosphere, C-class flares induce moderate yet detectable perturbations in the D-region. Such perturbations are sufficiently strong to produce measurable VLF signal responses while remaining within a regime dominated by linear or quasi-linear ionospheric processes. This makes C-class events particularly suitable for evaluating path-dependent and modal propagation characteristics without masking subtle ionospheric effects. Additionally, the relatively higher occurrence rate of C-class flares allows meaningful inter-comparison across multiple events while avoiding rare and highly disturbed ionospheric conditions.

## 6.4 The Autonomous Modeling Framework

The present study employs an integrated autonomous modeling framework consisting of three sequential components: (i) solution of the electron continuity equation (ECE) to obtain the $N_e$ profile, (ii) extraction of Wait's ionospheric parameters ($h'$ and $\beta$) through a log-linear fitting method, and (iii) simulation of VLF signal propagation using the LWPC model.

### 6.4.1 Solution of the Electron Continuity Equation

The GOES soft X-ray flux data ($\phi_{xr}(t)$ in $\mathrm{W\,m^{-2}}$) corresponding to the selected solar flares were obtained from the NCEI-NOAA database. Using these fluxes, the altitude and time-dependent ionization rate profile $q_{xr}(t, h)$ was computed by adopting the same ionospheric and chemical parameters described earlier. The resulting ionization rates were then used to numerically solve the ECE, yielding the spatio-temporal evolution of electron density $N_e(t, h)$. To incorporate spatial variability, each Tx-Rx Great Circle Path (GCP) was segmented into multiple sections. For each path segment, the local geographic position is used to determine the corresponding $\chi$, thereby accounting for spatial variations in solar illumination along the Tx-Rx GCP.

### 6.4.2 Extraction of Wait's Ionospheric Parameters

For each time step ($t$), the altitude profile of $N_e(t, h)$ was used to extract the effective reflection height ($h'$) and sharpness parameter ($\beta$) using a log-linear fitting method (Chowdhury et al. 2021a). The fitting is based on Wait's empirical formulation (Wait and Spies 1964), given by,

$$N_e = 1.43 \times 10^{13} \, \exp(-0.15h') \, \exp[(\beta - 0.15)(h - h')] \,, \tag{6.1}$$

where $N_e$ is in $\mathrm{m^{-3}}$, $\beta$ is expressed in $\mathrm{km^{-1}}$ & $h'$ and $h$ are in km.

To implement the fitting, the altitude profile of $N_e(t, h)$ at a given time instant was first transformed into a log-linear representation by taking the natural logarithm of Eq. (6.1). This yields-

$$\ln N_e = (\beta - 0.15) \, h + \left[ \ln(1.43 \times 10^{13}) - \beta h' \right] . \tag{6.2}$$

Thus, the relation takes a linear form,

$$\ln N_e = m'h + c, \tag{6.3}$$

where $m'$ is the slope and $c$ is the point of intercept. A linear regression was therefore performed on the $\ln(N_e)$ versus $h$ profile to determine $m'$ and $c$. From these fitted parameters, the Wait's parameters were obtained as

$$\beta = m' + 0.15, \tag{6.4}$$

and

$$h' = \frac{\ln(1.43 \times 10^{13}) - c}{\beta}. \tag{6.5}$$

This log-linear fitting approach provides a robust and computationally efficient method to extract the D-region ionospheric reflection parameters directly from the modeled electron density profiles. This process was carried out for every time instant throughout the flare duration along eac point of the segmented GCP to generate the spatio-temporal evolution of $h'$ and $\beta$.

### 6.4.3 Simulation of VLF Signal Amplitude Using LWPC

The Long Wave Propagation Capability (LWPC) model is a widely used numerical framework for simulating the propagation of VLF and LF radio waves within the Earth-ionosphere waveguide (Ferguson and Snyder 1998). Originally developed for long-range communication studies, LWPC has become a standard tool in ionospheric research, particularly for investigating D-region variability under both quiet and disturbed conditions (Chakrabarti et al. 2012; Pal et al. 2012; Basak et al. 2024). LWPC is based on full-wave modal theory, where the Earth-ionosphere system is treated as a natural waveguide bounded by the Earth's surface and the lower ionosphere. Radio waves emitted from a transmitter propagate as a set of discrete waveguide modes, each characterized by specific phase velocity and attenuation properties. The received signal is obtained by coherently summing the contributions of these modes along the GCP.

From a computational perspective, LWPC consists of two principal components: (i) the Mode Conversion Program (MCP), which determines the excitation of waveguide modes near the transmitter and (ii) the Mode Sum Program (MSP), which computes their propagation and superposition along the path. The model also accounts for variations in ground conductivity and permittivity, allowing treatment of heterogeneous propagation paths. Although LWPC assumes a horizontally stratified ionosphere and does not explicitly include small-scale plasma irregularities, it has demonstrated strong agreement with experimental VLF observations across different geophysical conditions. In the present study, it serves as a forward propagation tool that links the modeled ionospheric parameters to observable VLF signal characteristics.

A key feature of LWPC is its modular structure, consisting of several subprograms that handle different aspects of wave propagation. Among these, the Range Exponential Profile (REXP) subprogram is used in this study to define the ionospheric $N_e$ profile along the propagation path. In this approach, the lower ionosphere is represented using an exponential profile parameterized by Wait's ionospheric parameters: the effective reflection height ($h'$) and the sharpness parameter ($\beta$).

In this study, LWPC is employed as an integral part of the modeling framework by coupling it with the electron continuity-based ionospheric model. The time-dependent D-region ionospheric reflection parameters $h'(t)$ and $\beta(t)$ obtained from the previous step were used as inputs to the LWPC model to simulate the corresponding VLF signal amplitudes ($A_{sim}$) along the selected propagation paths.

In addition to amplitude simulations, the modal attenuation coefficient ($\gamma$) was computed for the first three waveguide modes along the GCP. This provides an independent diagnostic of D-region absorption and aids in interpreting the observed VLF signal perturbations during solar flare events.

This three-step framework forms a fully integrated autonomous model that directly links solar-driven ionization processes to observable VLF signal responses.

## 6.5 Spatio-Altitude-Temporal Evolution of D-region Electron Density

We first computed the spatio-altitude-temporal evolution of $N_e$, driven by time varying solar X-ray flux, $\phi(t)$, during flare intervals through explicit solution of ECE. The computation of $N_e(t, h, d)$ ($d$ represents the distance along the GCP) is carried out along multiple selected GCPs and spans the full altitude range relevant to the D-region. For ease of interpretation, the temporal response of $N_e(t)$ to the incident $\phi(t)$ is illustrated at the midpoint of each GCP, evaluated at a representative altitude of $h = 75$ km (Fig. 6.3).

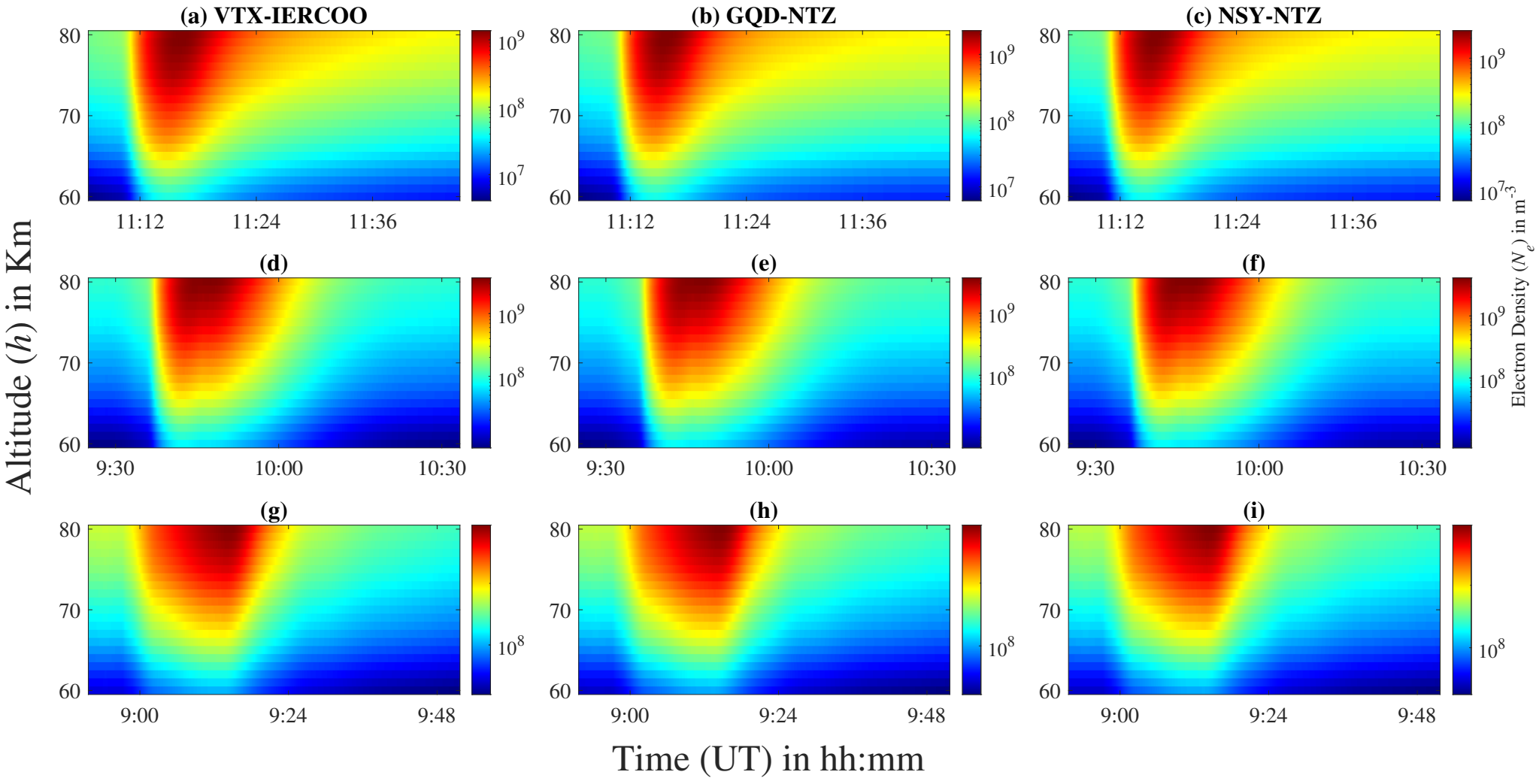

Figure 6.4: Altitude-Temporal profiles of D-region electron density ($N_e$) for C3.3 (a-c), C3.4 (d-f) and C4.1 (g-i) classes of solar flares over the mid-points of VTX-IERCOO (a,d,g), GQD-NTZ (b,c,h) and NSY-NTZ (c,f,i) signal propagation paths (adopted from Chakraborty et al. (2026a)).

Across all nine investigated cases, a pronounced enhancement in electron density is evident during flare activity, with $N_e(t)$ increasing from background levels of the order of $10^8$ $m^{-3}$ to peak values approaching $10^9$ $m^{-3}$. Such flare-induced increases in D-region electron density are well documented in earlier investigations (Mitra 1974; Žigman et al. 2007; Nina et al. 2012; Palit et al. 2013b; Basak and Chakrabarti 2013).

The altitude-temporal evolution of the electron density profile, $N_e(t, h)$, is further depicted in Fig. 6.4. During these relatively weak C-class solar flares, the modeled electron density within the 60–80 km altitude range varies between approximately $10^7$ and $10^9$ $m^{-3}$. A systematic decrease in $N_e(t, h)$ is observed toward lower altitudes, reflecting reduced ionization efficiency at smaller $h$ values. Overall, the obtained electron density distributions are in close agreement with previously reported D-region characteristics under similar solar flare conditions (Chakraborty et al. 2022b).

## 6.6 Variability in Wait's Parameters ($h'$ & $\beta$)

The D-region ionospheric reflection parameters, $h'(t)$, and $\beta(t)$, are derived using the conventional log-linear fitting approach along the selected GCPs associated with each propagation path, as discussed in earlier part of this chapter. For relatively short paths, such as those analyzed in the present work, both $h'(t)$ and $\beta(t)$ exhibit only weak sensitivity to the position along the GCP. Consequently, to facilitate clearer physical interpretation, the temporal evolution of $h'(t)$ and $\beta(t)$ is presented at the midpoint of each propagation path, as shown in Fig. 6.5.

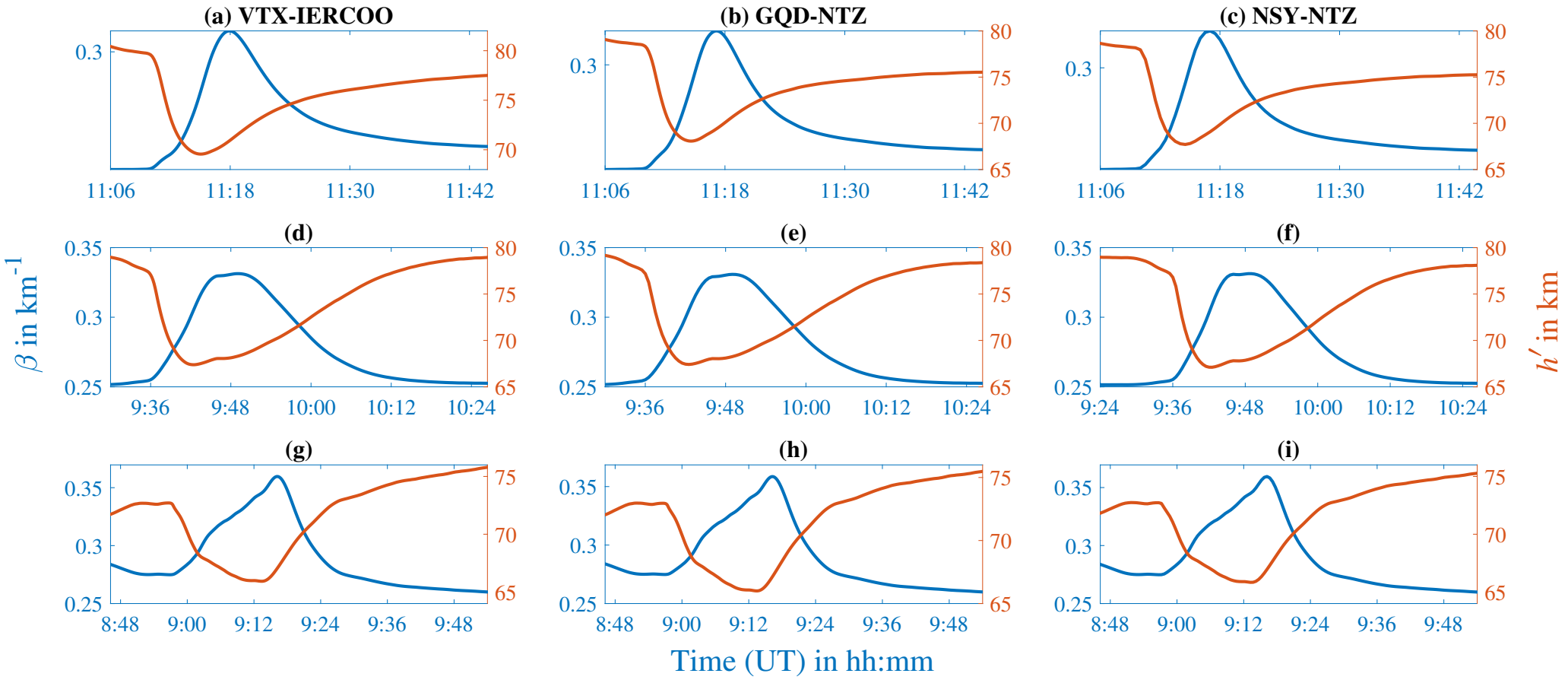

Figure 6.5: Temporal profiles of D-region ionospheric reflection parameters ($h'$ & $\beta$) for C3.3 (a-c), C3.4 (d-f) and C4.1 (g-i) classes of solar flares over the mid-points of VTX-IERCOO (a,d,g), GQD-NTZ (b,c,h) and NSY-NTZ (c,f,i) signal propagation paths (adopted from Chakraborty et al. (2026a)).

The analysis reveals several systematic features. First, during periods of enhanced $\phi_{xr}$ the sharpness parameter $\beta(t)$ increases typically within the range of $\sim$ 0.25–0.35 $km^{-1}$, while the effective reflection height $h'(t)$ simultaneously decreases, spanning approximately 65–78 km. These variations are consistent with established D-region responses reported in earlier studies (Mitra 1974; Thomson et al. 2005; Žigman et al. 2007; Palit et al. 2013b).

Second, the characteristic stages of solar flare evolution, namely the precursor,

impulsive, and decay phases, are clearly manifested in the temporal behavior of both $\beta(t)$ and $h'(t)$. A rapid increase in $\beta(t)$, accompanied by a pronounced lowering of $h'(t)$, is observed during the precursor phase. These parameters attain their extreme values during the impulsive phase and subsequently relax gradually during the decay phase. Notably, the timing of these variations shows close correspondence with the evolution of the electron density $N_e(t,h)$ evaluated at the midpoints of the propagation paths (Fig. 6.3), highlighting the strong coupling between flare-driven ionization processes and the effective D-region reflection parameters.

## 6.7 Validation of Modeled VLF Signal Amplitudes with Observation

To assess the performance of the integrated autonomous ionospheric modeling framework, we computed the simulated VLF signal amplitude, $A_{sim}(t)$, using the proposed model. The spatio-temporal distributions of the D-region reflection parameters, $h'(t,d)$ and $\beta(t,d)$, were first derived from the modeled electron density profiles $N_e(t,h,d)$ evaluated at multiple locations along the selected GCPs for each propagation path. These parameter sets were then supplied as inputs to REXP sub-program of LWPC in order to simulate the temporal evolution of the VLF signal amplitude. The resulting $A_{sim}(t)$ was subsequently compared with the corresponding observed VLF signal amplitude, $A_{obs}(t)$, recorded during the solar flare intervals along each of the three Tx–Rx paths considered in this study. A direct comparison between simulated and observed amplitudes for individual flare events is presented in Fig. 6.6.

Both the simulated and observed VLF signal amplitudes are expressed in decibel (dB) units referenced to 1 $\mu$V/m, allowing a consistent and direct quantitative comparison. Despite being represented in identical units, the absolute pre-flare (background) levels of $A_{sim}(t)$ and $A_{obs}(t)$ differ among the various propagation paths. Such discrepancies arise from a combination of physical and instrumental factors, including differences in path geometry and great circle distance, variations in ground and sea electrical conductivities, ambient solar and ionospheric background conditions, receiver sensitivity and calibration, as well as transmitter power and antenna characteristics. As the primary emphasis of the present analysis is on the flare-induced perturbations in VLF signal amplitude, quantified through the differential response $\Delta A$, these offsets in background dB levels do not influence the interpretation or validity of the results.

### 6.7.1 VTX-IERCOO Signal Propagation Path

For the C3.3-class solar flare, a pronounced enhancement in the incident solar X-ray flux was recorded along the VTX–IERCOO propagation path at approximately 11:13 UT. In response, the observed VLF signal amplitude, $A_{obs}(t)$, exhibited a clear positive deviation from its pre-flare baseline, which lay between $-76.5$ and $-75.8$ dB. The simulated amplitude, $A_{sim}(t)$, reproduces the onset time of the perturbation, the overall magnitude of the amplitude enhancement, and the relative duration of the flare-induced response with reasonable fidelity (Fig. 6.6(a)). This level of agreement suggests that the modeled Wait parameters, $h'$ and $\beta$, provide an adequate representation of the D-region ionospheric modifications along this $\sim 2000$ km propagation path. A small temporal offset, of the order of a few minutes, is nevertheless apparent between the peak values of $A_{sim}$ and $A_{obs}$. This mismatch is most plausibly associated with sunset conditions near the receiver end of the path. In the vicinity of the solar terminator, steep ionospheric gradients and rapidly evolving electrodynamic conditions can introduce localized effects that are not fully captured by path-averaged ionospheric parameters. Similar difficulties in reproducing VLF signatures under terminator conditions have been reported in earlier studies (Sasmal et al. 2017; Palit et al. 2015).

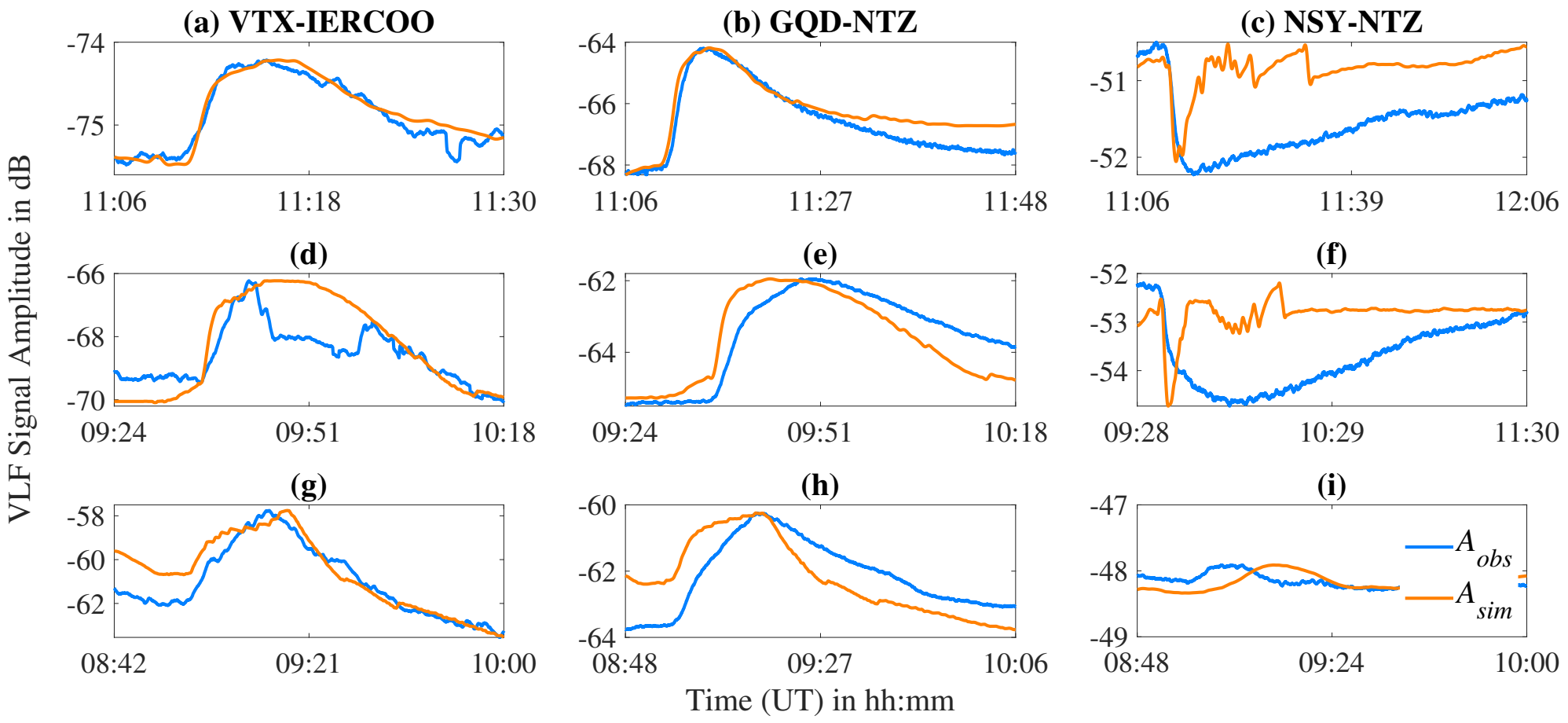

Figure 6.6: Temporal profiles of simulated and observed VLF signal amplitude profiles ($A_{sim}(t)$ and $A_{obs}(t)$) for C3.3 (a-c), C3.4 (d-f) and C4.1 (g-i) classes of solar flares over the mid-points of VTX-IERCOO (a,d,g), GQD-NTZ (b,c,h) and NSY-NTZ (c,f,i) signal propagation paths (adopted from Chakraborty et al. (2026a)).

The same VTX–IERCOO path was also examined during a C3.4-class flare. In this case, the observed VLF amplitude profile, $A_{obs}(t)$, displayed an anomalous short-lived dip near the flare maximum, deviating from the expected flare-induced enhancement. This irregular behavior is most likely attributable to a transient technical issue in the receiver system, which may have resulted in artificial signal attenuation or partial data loss during the recording interval. Consequently, the observed amplitude does not fully represent the true ionospheric response throughout the flare period. In contrast, the simulated VLF amplitude, $A_{sim}(t)$, generated using the autonomous ionospheric model, exhibits a smooth and physically consistent response to the enhanced solar forcing. The model successfully reproduces the anticipated positive amplitude perturbation associated with increased ionization and the corresponding lowering of the effective D-region reflection height (Fig. 6.6(d)). This example highlights a key strength of the autonomous modeling approach: even when observational data are incomplete or compromised, the model can provide a physically plausible estimate of the VLF signal behavior. Such capability is particularly valuable for space weather applications in operational settings where continuous and reliable observations may not always be available.

Figure 6.6(g) illustrates the temporal evolution of both simulated ($A_{sim}$) and observed ($A_{obs}$) VLF signal amplitudes during the C4.1-class flare along the VTX–IERCOO path. Prior to the flare onset, the observed amplitude remained close to $-62$ dB, increasing to a peak value of approximately $-58$ dB at the flare maximum, corresponding to a positive perturbation of about 4 dB. The simulated amplitude reproduces both the timing and magnitude of this enhancement with notable accuracy. The rise phase, peak alignment, and subsequent recovery of $A_{sim}(t)$ closely follow the observed behavior, with only minor differences in peak sharpness and the post-flare decay slope. This strong correspondence confirms the model's ability to capture real-time D-region ionospheric perturbations along low-latitude, daytime propagation paths, where the ionosphere exhibits a robust response even to moderate C-class flares. The slightly faster recovery predicted by the model may be attributed to the simplified empirical treatment of the $\alpha_{eff}$ used to describe post-flare ion chemistry in the D-region. In contrast, the observed signal suggests a somewhat slower decay, possibly reflecting sustained ionization or delayed recombination under prevailing background ionospheric conditions, as discussed in previous investigations (Chakraborty and Basak 2020; Hayes et al. 2017).

To further elucidate the physical mechanisms governing the VLF amplitude response along the VTX–IERCOO path, the $\gamma$ was evaluated along the selected GCP for the dominant propagating waveguide modes. The analysis focuses on the first three modes, which are known to contribute most significantly to VLF signal propagation over short to medium path lengths (Wait 1960; Budden 1961). Higher-order modes experience substantially larger attenuation and therefore make negligible contributions under daytime conditions and for propagation distances below approximately 3000 km. For all the investigated solar flare events along the VTX–IERCOO path, the attenuation coefficients at the flare maxima exhibit a systematic increase in the first and third modes relative to the second mode, typically by about 3–4 dB/Mm in the vicinity of the Rx. This enhancement in $\gamma$ is indicative of increased ionospheric conductivity driven by flare-induced ionization in the D-region. The associated lowering of the effective reflection height enhances waveguide confinement, leading to constructive modal interference and, consequently, a net increase in the received VLF signal amplitude.

The consistency between elevated modal attenuation coefficients and positive VLF amplitude perturbations along this path confirms that the dominant propagation modes respond coherently to flare-driven ionospheric modifications. These results support the interpretation that, for the VTX–IERCOO path, the observed amplitude enhancements are primarily controlled by large-scale lowering of the D-region reflection height rather than by localized or path-specific interference effects.

### 6.7.2 GQD-NTZ Signal Propagation Path

For the C3.3-class flare, the GQD–NTZ propagation path exhibited a clear positive VLF amplitude perturbation in both the simulated and observed signals. The observed amplitude, $A_{obs}(t)$, increased from a pre-flare level of approximately $-68$ dB to nearly $-64$ dB during the flare peak, while the simulated amplitude, $A_{sim}(t)$, showed a comparable enhancement (Fig. 6.6(b)). The close agreement in both timing and magnitude indicates that the modeled D-region parameters successfully capture the dominant ionospheric response for this relatively weak flare. The recovery phase of the signal also shows reasonable correspondence between observation and simulation, suggesting minimal influence of secondary propagation or recombination-related effects for this event.

For the C3.4-class flare, a similar enhancement in VLF signal amplitude was observed along the GQD–NTZ path, with $A_{obs}(t)$ rising from about $-66$ dB to $-62$ dB near the flare maximum (Fig. 6.6(e)). While the simulated amplitude reproduces the overall magnitude and temporal structure of the observed perturbation, a noticeable time offset is present between the peaks of $A_{sim}(t)$ and $A_{obs}(t)$. Moreover, the observed signal exhibits a slower and more gradual decay compared to the modeled response, remaining elevated for several minutes after the simulated recovery. This behavior may be attributed to limitations in the parameterized representation of the $\alpha_{eff}(t, h)$, which may underestimate delayed recombination processes in the post-flare D-region (Chakraborty and Basak 2020; Hayes et al. 2017). In addition, the relatively short ($\sim 1100$ km) and mixed land–sea nature of the propagation path can enhance waveguide mode conversion and interference effects, leading to localized amplitude features not fully captured by the path-averaged model (Budden 1985; Žigman et al. 2007).

During the C4.1-class flare, the GQD–NTZ path displayed the strongest VLF amplitude response among the three events, with $A_{obs}(t)$ increasing from approximately $-64$ dB to nearly $-60$ dB at the flare peak (Fig. 6.6(h)). The simulated signal reproduces both the timing and magnitude of this enhancement with good accuracy, particularly during the rise phase. However, as in the C3.4 case, the decay of the observed signal is noticeably slower than that predicted by the model. This discrepancy likely reflects a combination of prolonged ionization retention in the D-region and complex modal interference effects along the short propagation path. Additional contributions from local noise or receiver sensitivity variations, especially during the impulsive phase, may further accentuate small deviations between $A_{sim}(t)$ and $A_{obs}(t)$.

A similar modal attenuation analysis was carried out for the GQD–NTZ propagation path to investigate the relationship between flare-induced ionospheric changes and the observed VLF amplitude variations. As in the VTX–IERCOO case, the first three waveguide modes dominate signal propagation along this relatively short ($\sim 1100$ km) mixed land–sea path. During all three flare events, the attenuation coefficients of the first and third modes increase by approximately 3–4 dB/Mm relative to the second mode near the receiver segment of the GCP. This increase in $\gamma$ reflects enhanced electron densities in the lower ionosphere and is consistent with the positive VLF amplitude perturbations observed during the flare peaks. However, compared to the VTX–IERCOO path, the GQD–NTZ path exhibits greater sensitivity to small-scale changes in the effective reflection height. Owing to its shorter length and heterogeneous ground conductivity, modest flare-driven modifications in the D-region can trigger complex mode conversion and interference effects within the Earth–ionosphere waveguide.

As a result, although the overall amplitude enhancement is well reproduced by the model, small discrepancies in the decay phase are observed between simulated and measured signals. These differences likely arise from the interplay between enhanced modal attenuation and delayed recombination processes, which may not be fully captured by path-averaged ionospheric parameters. Nevertheless, the modal attenuation behavior along the GQD–NTZ path remains broadly consistent with a flare-driven strengthening of the waveguide and supports the interpretation of ionospheric control over the observed VLF amplitude response.

### 6.7.3 NSY-NTZ Signal Propagation Path

In contrast to the VTX–IERCOO and GQD–NTZ paths, the NSY–NTZ propagation path exhibits a markedly different VLF response during the C3.3- and C3.4-class solar flares. Both observed and simulated VLF amplitudes display negative perturbations during the flare maxima (Fig. 6.6(c, f)), with pre-flare amplitudes near $-51$ dB and $-52$ dB, respectively, followed by sharp decreases of approximately 1–2 dB. The ability of the autonomous model to reproduce this amplitude decrement demonstrates its capacity to capture both enhancement and suppression of VLF signals, depending on the prevailing modal structure of the waveguide.

The $\gamma$ analysis provides key insight into this behavior. For the NSY–NTZ path, LWPC estimates reveal a localized enhancement in $\gamma$ for the first and third modes, reaching nearly 5 dB/Mm relative to the second mode within a few hundred kilometers of the receiver. This localized increase in attenuation counteracts the expected signal enhancement arising from increased ionization, resulting in a net reduction of the received amplitude. Such behavior underscores the importance of path-specific modal interference and attenuation effects, particularly for higher-frequency transmitters such as NSY/45.9 kHz.

A further distinction of the NSY–NTZ path lies in its post-flare recovery characteristics. While the simulated amplitudes typically return to pre-flare levels within 10–15 minutes, the observed signals require nearly an hour to recover fully. This delayed recovery may be attributed to several factors: (i) increased waveguide losses associated with terrain-induced irregularities and spatially varying ground conductivity (Basak and Chakrabarti 2013; Nina et al. 2018); (ii) the multi-latitudinal and multi-terrain nature of the propagation path across central Europe, which can lead to spatially non-uniform ionospheric recovery; and (iii) the use of a globally parameterized $\alpha_{eff}(t, h)$, which may not fully capture region-specific recombination and electron detachment processes.

During the C4.1-class flare, both observed and simulated amplitudes along the NSY–NTZ path exhibit only marginal variations, effectively producing a flat-line response (Fig. 6.6(i)). This behavior is consistent with strong modal interference effects, wherein phase cancellation between competing modes masks negligible ionospheric perturbations (Basak and Chakrabarti 2013; Nina et al. 2018). The successful reproduction of this neutral response by the autonomous model highlights its robustness in capturing complex waveguide dynamics, including cases where flare-induced ionospheric changes do not translate into measurable VLF amplitude variations. Such predictive capability is particularly valuable for space weather monitoring based on sub-ionospheric propagation diagnostics.

In summary, this chapter investigates the response of the D-region ionosphere to weak to moderate C-class solar flares using an integrated autonomous modeling framework coupled with VLF propagation analysis. Flare-driven enhancements in $N_e$ within the D-region altitude range lead to systematic variations in D-region reflection parameters, characterized by a lowering of the effective reflection height and an increase in ionospheric sharpness during periods of elevated X-ray flux. When incorporated into the LWPC model, these time-dependent ionospheric parameters enable realistic simulation of VLF signal amplitudes, showing good agreement with observations across multiple propagation paths. Positive, negative, and negligible amplitude perturbations are successfully reproduced, depending on path geometry and waveguide modal structure, with modal attenuation analysis providing key insight into the observed path-dependent behavior. Overall, the results demonstrate that the proposed framework effectively links solar forcing, D-region ionospheric dynamics, and sub-ionospheric VLF propagation, underscoring its applicability for ionospheric diagnostics and space weather monitoring.

# 7. Integrated Autonomous Model for Studying Quiet-day-time VLF signal response using the ICSP's Multi-station VLF Signal Campaign

## 7.1 Introduction

In the previous chapter, we developed an integrated autonomous modeling framework to investigate solar flare-induced perturbations in sub-ionospheric VLF signal propagation. In that study, solar soft X-ray radiation was considered as the primary ionizing source, since during solar flare events the X-ray flux becomes the dominant driver of ionization in the D-region ionosphere. The resulting enhancements in electron density were then used to simulate the corresponding VLF signal responses along selected propagation paths.

In the present chapter, which constitutes the final part of this thesis, we extend this modeling approach to investigate quiet-time daytime VLF signal behavior. Unlike solar flare conditions, the ionization of the D-region during quiet solar conditions is governed by multiple spectral components of solar radiation. Therefore, in addition to soft X-ray flux, the contribution of solar EUV radiation is incorporated into the ionization calculations, following a similar treatment as discussed in Chapter 6. The combined effects of these ionizing sources allow us to construct a more realistic representation of the background daytime ionospheric state.

To evaluate and apply the model, we analyze the multi-station VLF observational campaign conducted by the Indian Centre for Space Physics (ICSP) during 2008-2009. The availability of simultaneous measurements from multiple receiver locations provides an opportunity to examine longitudinal variations in VLF signal behavior. Using the developed autonomous framework, we simulate the quiet-time VLF signal propagation along the corresponding transmitter-receiver paths and compare the results with observations. In particular, the model helps explain the observed east-west asymmetry in VLF signal responses, thereby providing further insight into the role of spatial ionospheric variability in sub-ionospheric VLF propagation.

# 7.2 Data and Modeling

This section outlines the observational datasets and modeling framework employed in this study to investigate the D-region ionospheric response. The analysis combines multi-station VLF observations with a numerical model to establish a direct connection between solar-driven ionization processes and radio wave propagation characteristics. The observational data provide the basis for validation, while the modeling approach enables detailed interpretation of the underlying ionospheric dynamics.

## 7.2.1 Multi-station VLF Campaign by ICSP

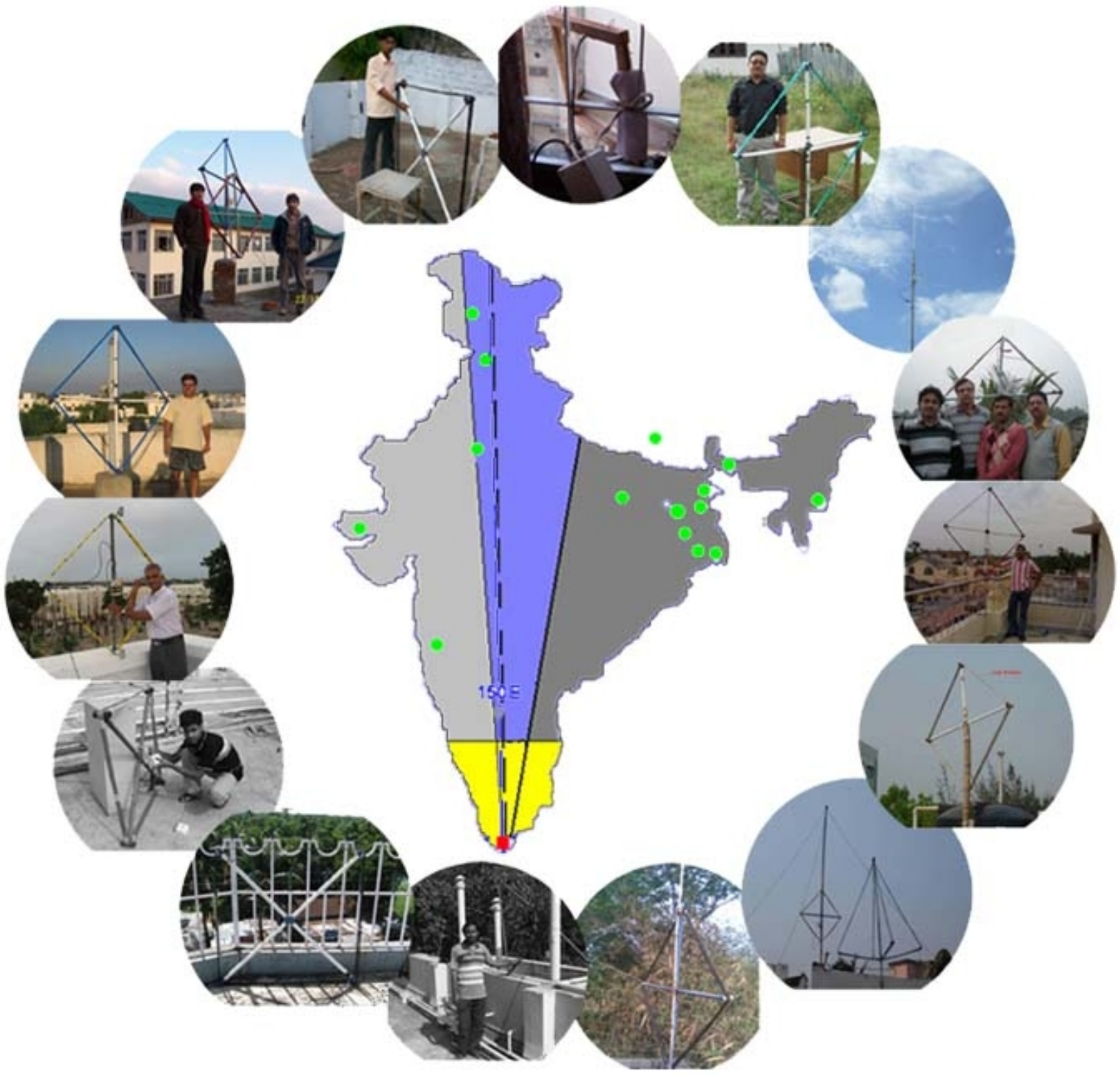

Figure 7.1: Representation of Multi-station VLF campaign, organized by Indian Centre for Space Physics (ICSP) in 2008-09 (adopted from ICSP archive).

The observational component of this work is based on the multi-station VLF campaigns reported by Chakrabarti et al. (2012). These campaigns involved coordinated monitoring of the VTX transmitter (18.2 kHz; 8.38°N, 77.75°E) across a wide spatial network distributed over the Indian subcontinent. Two dedicated field campaigns were conducted during the final two weeks of December 2008 (winter) and July 2009 (summer), covering transmitter-receiver propagation paths ranging from approximately 500 to 3000 km.

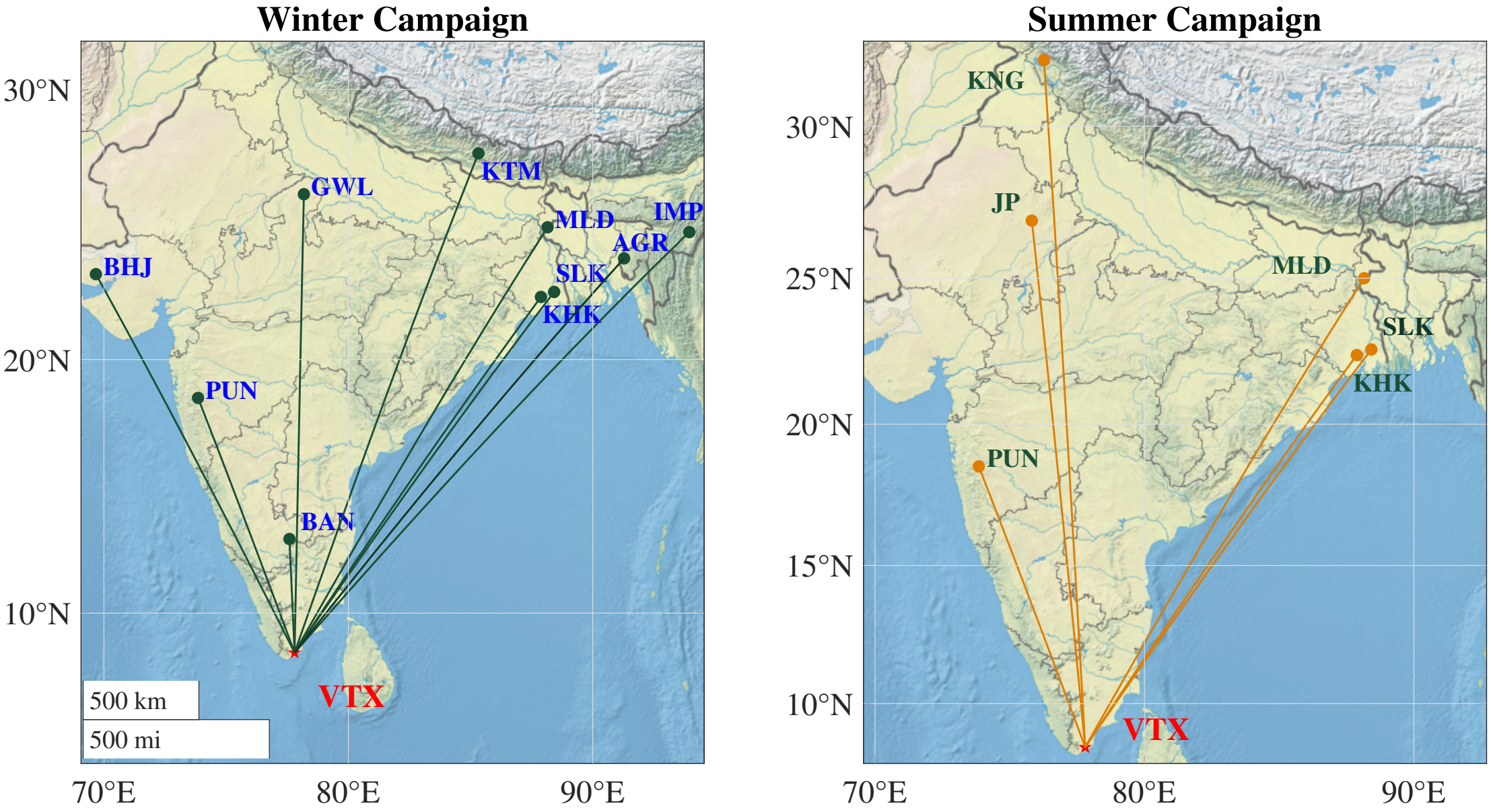

Figure 7.2: VLF signal propagation paths from VTX to different receiving stations, used in summer (left) and winter (right) campaigns(Basemap data: © Esri, HERE, Garmin, FAO, NOAA, USGS.).

At each receiving site, a square loop antenna ($3.5\,\text{ft} \times 3.5\,\text{ft}$) was deployed and aligned along the great-circle path toward the VTX transmitter to optimize signal reception. The antenna output was connected to a Gyrator-III type VLF receiver operating within a bandpass of 5-30 kHz. The received VLF signal was digitized using a computer sound card at a sampling rate of $2\,\text{samples}\,\text{s}^{-1}$, which is sufficient to capture diurnal variations as well as sunrise and sunset terminator effects (Chakrabarti et al. 2012).

In the present study, only a subset of the original campaign stations has been utilized based on the availability and quality of archived observational data. The stations included in the winter and summer campaigns are listed in Tables 7.1 and 7.2, respectively, and are shown on map in Fig. 7.2. The geographical coordinates of the stations correspond to city-centroid geodetic values obtained from standard sources. The great-circle distances between each station and the VTX transmitter were computed using the haversine formula. For convenience and clarity in subsequent discussions, abbreviated station identifiers (e.g., SLK, BAN, JP) are used throughout the analysis.

Table 7.1: Winter campaign stations used in this study (December, 2008). Coordinates and distances are taken from the original multi-station campaign dataset (Chakrabarti et al. 2012).

| **Place (Short)** | **Latitude and Longitude** | **Distance (km)** |
|---|---|---|
| Bhuj (BHJ) | $23^\circ14'$N, $69^\circ40'$E | 1863 |
| Pune (PUN) | $18^\circ34'$N, $73^\circ49'$E | 1183 |
| Gwalior (GWL) | $26^\circ14'$N, $78^\circ10'$E | 1985 |
| Bangalore (BAN) | $12^\circ58'$N, $77^\circ38'$E | 509 |
| Kathmandu (KTM) | $27^\circ45'$N, $85^\circ20'$E | 2296 |
| Agartala (AGR) | $23^\circ50'$N, $91^\circ15'$E | 2434 |
| Khukurdaha (KHK) | $22^\circ27'$N, $87^\circ45'$E | 1894 |
| Imphal (IMP) | $24^\circ44'$N, $93^\circ58'$E | 2503 |
| Salt Lake (SLK) | $22^\circ34'$N, $88^\circ24'$E | 1963 |
| Malda (MLD) | $25^\circ00'$N, $88^\circ09'$E | 2166 |

Table 7.2: Summer campaign stations used in this study (July, 2009). Coordinates and distances are taken from the original multi-station campaign dataset (Chakrabarti et al. 2012).

| **Place (Short)** | **Latitude and Longitude** | **Distance (km)** |
|---|---|---|
| Jaipur (JP) | $26^\circ55'$N, $75^\circ52'$E | 2070 |
| Pune (PUN) | $18^\circ34'$N, $73^\circ49'$E | 1183 |
| Salt Lake (SLK) | $22^\circ34'$N, $88^\circ24'$E | 1963 |
| Kangra (KNG) | $31^\circ58'$N, $76^\circ40'$E | 2625 |
| Malda (MLD) | $25^\circ00'$N, $88^\circ09'$E | 2166 |
| Khukurdaha (KHK) | $22^\circ27'$N, $87^\circ45'$E | 1894 |

### 7.2.2 Modeling Framework

Similar to the framework adopted in the previous chapter, the modeling approach employed in this study follows the autonomous methodology developed in earlier works. The procedure consists of three principal components: (i) solving the D-region Electron Continuity Equation (ECE), (ii) extracting Wait's ionospheric reflection parameters from the resulting electron density profiles, and (iii) simulating VLF signal amplitudes using the LWPC propagation model.

In contrast to the solar-flare scenario discussed previously, the present analysis focuses on quiet-time daytime conditions. Accordingly, only the ionization effects of solar EUV radiation are explicitly considered in the modeling framework, as discussed earlier. For the solar irradiance inputs, the 15 s averaged 26-34 nm solar EUV flux measured by the SEM aboard SOHO is used. The broadband EUV spectrum (5-130 nm), including discrete emission lines such as the Lyman-$\alpha$ line at 121.56 nm, is adopted from Torr and Hinteregger (1979) and Torr and Torr (1985), as discussed in Chapter 6. Since the day under investigation exhibited minimal solar variability, the solar X-ray flux $\phi_{xr}$ was assumed to remain at a constant background level obtained from GOES observations ($\sim 5.5 \times 10^{-9}\,\mathrm{W\,m^{-2}}$).

The combined implementation of (i) ECE-based electron density computation, (ii) extraction of Wait's ionospheric parameters, and (iii) VLF signal simulation using the LWPC propagation model forms a fully self-contained framework for generating daytime VLF amplitude profiles. Because this workflow originates from solar irradiance inputs, proceeds through the physical processes governing D-region ionospheric chemistry, and subsequently produces the corresponding VLF propagation characteristics without relying on observational tuning, the framework is referred to as an *autonomous model*. The same methodology is applied consistently to all transmitter-receiver propagation paths considered in this study.

## 7.3 Diurnal Profiles of Electron Density in Common Receiving Stations of Summer and Winter Campaigns

Similar to the procedure adopted in earlier study, each transmitter-receiver propagation path was first divided into multiple segments of $d$=200 km length. The modeling process then begins with the first component of the framework, namely the computation of the electron density $N_e$ by numerically solving the ECE. The $N_e$ values were evaluated at each segment for every second from local sunrise to sunset along all the considered propagation paths at each of the D-region altitude from 60-80 km.

For comparative analysis, the diurnal $N_e$ profiles at $h$=80 km are presented for those receiver locations that are common to both the summer and winter campaigns (MLD, SLK, PUN & KHK) in Fig. 7.3. The local sunrise and sunset timings for the two seasons are indicated in the figures using red and blue dotted lines, respectively. As expected, the duration of daylight is longer during summer, resulting in a correspondingly longer daytime ionospheric response in the computed $N_e$ profiles.

The longitudinal differences in sunrise and sunset times across the receiver locations are also evident in the results. For instance, during the summer campaign, sunrise at the SLK station occurs at approximately 05:00 IST, whereas at the PUN station it occurs around 06:00 IST. In all cases, $N_e$ begins to increase shortly after sunrise and gradually approaches comparable values in both seasons during the morning hours. Between approximately 09:00 and 11:00 IST, the summer and winter electron density values converge to nearly similar levels, typically around $(8.2\text{–}8.3) \times 10^8 \, \text{m}^{-3}$. However, around local midday the summer $N_e$ values become slightly higher than the corresponding winter values. This behavior can be attributed to the higher solar elevation angle and increased solar irradiance during summer, which enhance the ionization efficiency in the D-region and consequently produce a higher electron density. During the post-midday decay phase, the electron density profiles again approach similar values around 14:00-15:00 IST before continuing their respective decay patterns toward sunset.

Overall, the annual differences in the computed $N_e$ profiles are relatively modest. Nevertheless, despite the similarity in $N_e$ behavior, significant variations in the observed VLF signal amplitudes are detected between the summer and winter campaigns. These differences are discussed in detail in the subsequent sections.

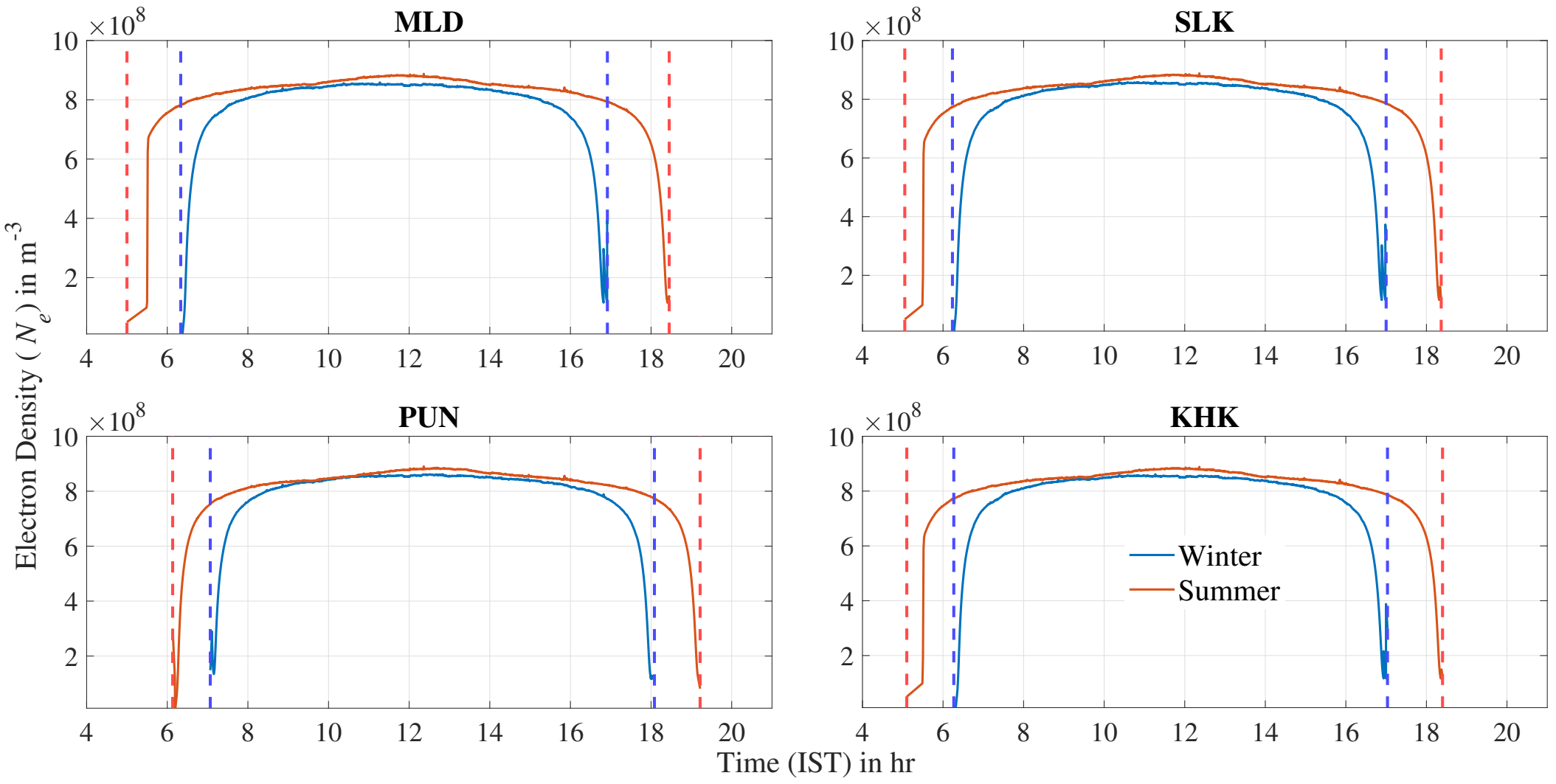

Figure 7.3: Diurnal Profiles of $N_e$ in common VLF receiving stations of summer and winter campaign with sunrise and sunset times for summer (red dotted lines) and winter (blue dotted lines) over respective receivers (adopted from Chakraborty et al. (2026c)).

## 7.4 The $h'$ & $\beta$ Profiles in Common Receiving Stations of Summer and Winter Campaigns

After obtaining the altitude-temporal profiles of $N_e(t, h)$, the ionospheric reflection parameters $h'$ and $\beta$ were extracted using the log-linear fitting method described in detail in the earlier chapter (Chowdhury et al. 2021a; Chakraborty et al. 2024; Chakraborty et al. 2026a; Chakraborty et al. 2026b). These parameters serve as inputs to the third and final component of the integrated autonomous model, namely the simulation of VLF signal amplitudes using the LWPC propagation framework.

For comparative purposes, the diurnal variations of $h'$ and $\beta$ from sunrise to sunset are presented for both the winter and summer campaigns at the four receiver stations common to both campaigns in Fig. 7.4. Although the parameters $h'$ and $\beta$ were computed at every segment along each propagation path, only the receiver locations are shown here to facilitate comparison between the two seasons.

As daytime progresses from sunrise toward local midday, the increasing solar radiation enhances the ionization of the D-region, leading to a gradual decrease in $h'$ and a corresponding increase in $\beta$. This behavior is consistent with the solar-flare-induced variations discussed in the earlier chapter. Following the annual differences in day length, the temporal evolution of $h'$ and $\beta$ during summer and winter reflects the corresponding changes in solar illumination. Throughout the daytime period, $h'$ typically varies between approximately 73 and 78 km, while $\beta$ ranges between about 0.30 and 0.43 $km^{-1}$, with slight variations depending on the geographical location of the receivers.

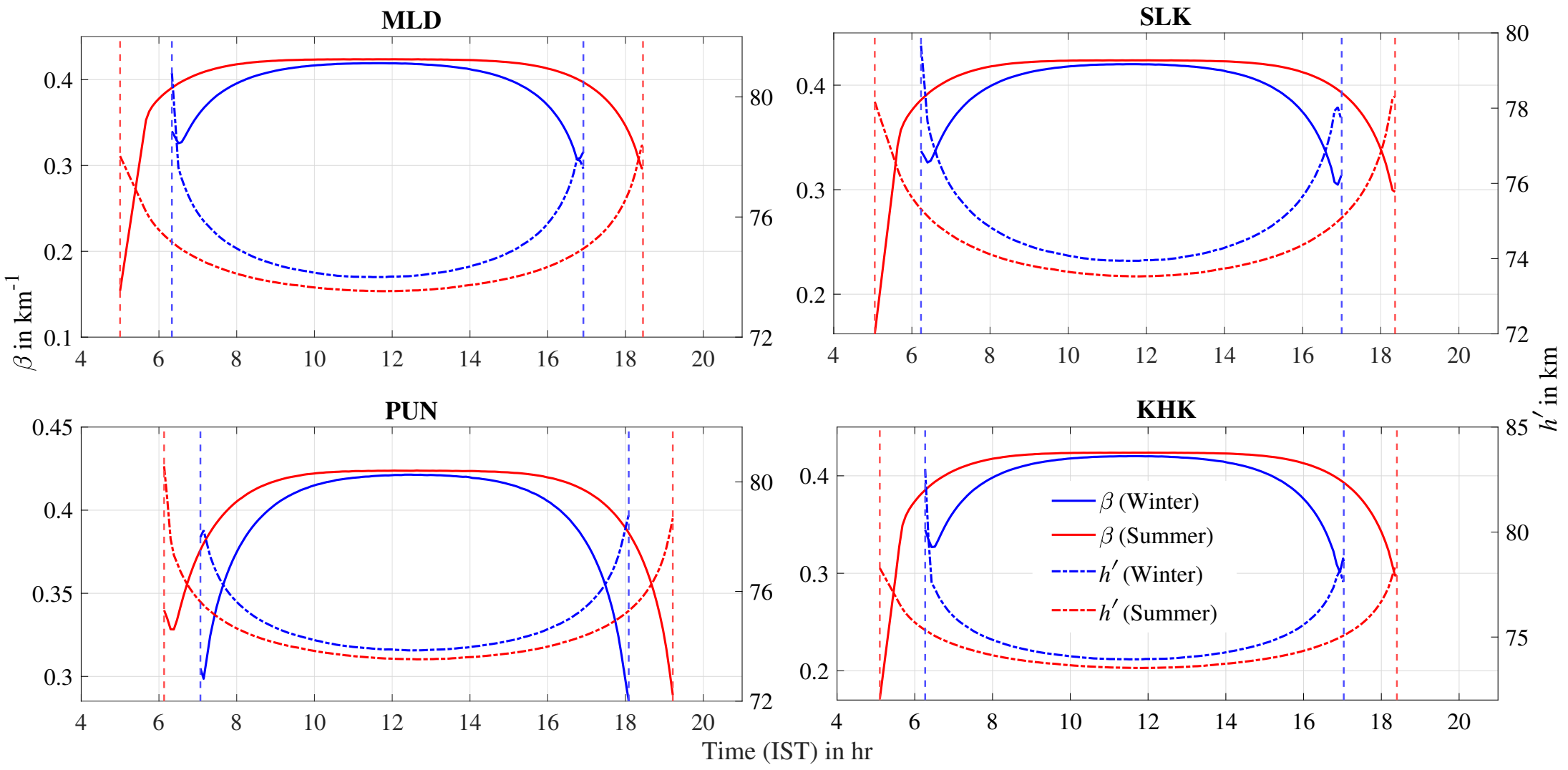

Figure 7.4: Diurnal Profiles of $h'$ & $\beta$ in common VLF receiving stations of summer and winter campaign with sunrise and sunset times for summer (red dotted lines) and winter (blue dotted lines) over respective receivers (adopted from Chakraborty et al. (2026c)).

Over some of the receivers, near the sunrise and sunset terminators, small non-systematic fluctuations are observed in both $h'$ and $\beta$. This reflects the rapid formation and decay of the D-region ionosphere during the transition between nighttime and daytime conditions. The overall consistency and realistic behavior of the derived $h'$ and $\beta$ profiles indicate that the modeled ionospheric conditions are suitable for reliable VLF propagation simulations using the LWPC model, the results of which are discussed in the next section.

## 7.5 The Diurnal Profiles of Simulated and Observed VLF Signal Amplitude

After completing the first two stages of the framework, the final step involves feeding the derived ionospheric reflection parameters $h'$ and $\beta$ into the range exponential model of the LWPC propagation framework. Using these parameters, the LWPC model simulates the VLF signal amplitude, $A_{sim}$, over the entire daytime interval from sunrise to sunset.

Since archived observational data from the ICSP multi-station VLF campaign are available, this section focuses on validating the modeled results against the observed VLF signal amplitudes ($A_{obs}$). The comparison enables an examination of the diurnal behavior of VLF signals over different geographical locations and across different seasons.

The analysis begins with those receiver stations that are common to both the summer and winter campaigns, allowing a direct annual comparison of the simulated and observed VLF amplitude profiles. Subsequently, the model performance is also evaluated for the remaining stations that participated in the individual campaign periods.

### 7.5.1 Diurnal Profiles of VLF Signal Amplitudes for Common Stations of Summer and Winter Campaigns

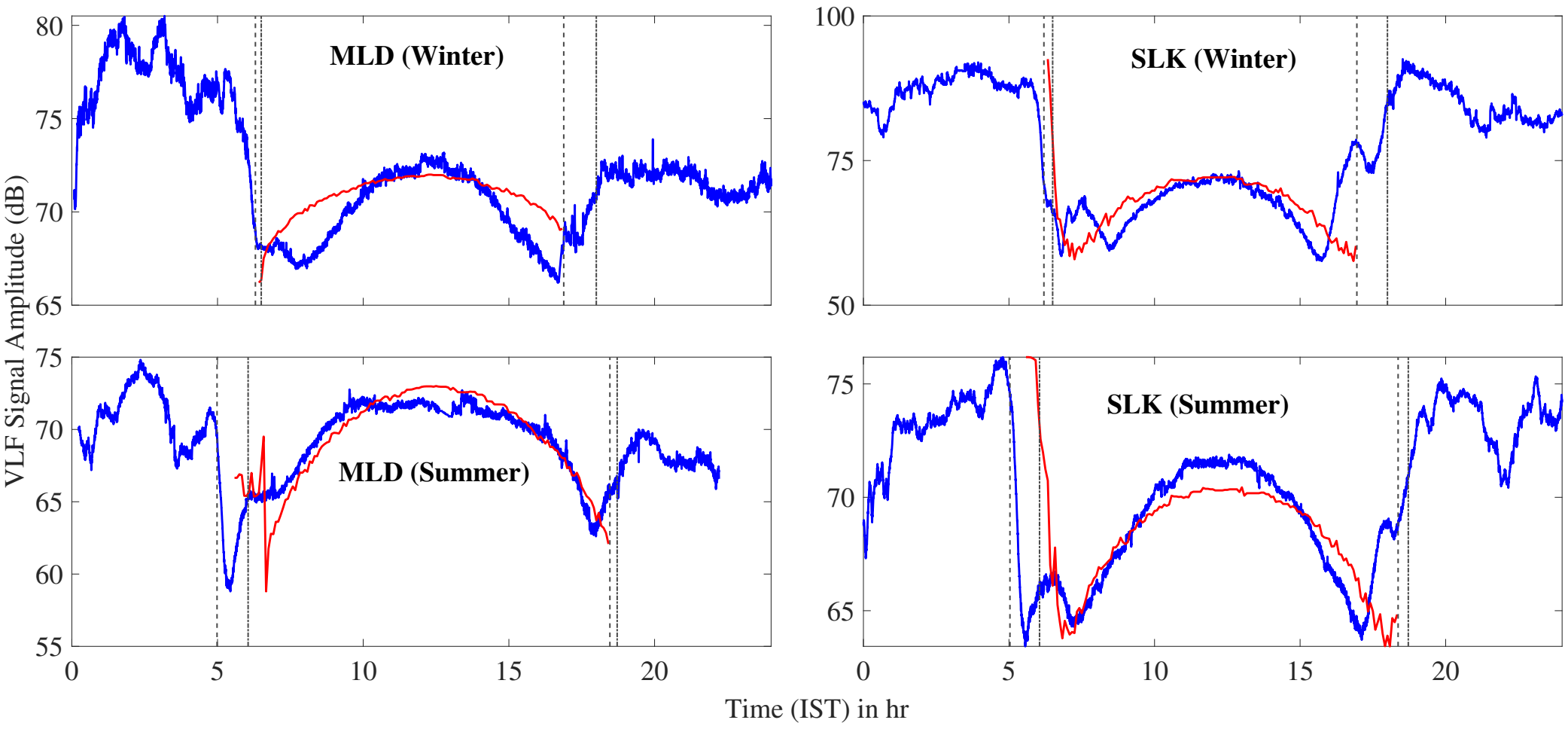

Figure 7.5: Diurnal Profiles of simulated and observed VLF signal amplitudes ($A_{sim}$ & $A_{obs}$, in red and blue lines respectively) in common VLF receiving stations of summer and winter campaigns (MLD and SLK) with sunrise and sunset times over VTX transmitter (dense dotted lines) and respective receivers (less-dense dotted lines) (adopted from Chakraborty et al. (2026c)).

Since only four stations- MLD, SLK, PUN, and KHK are common to both the summer and winter campaigns, the comparison between the simulated and observed VLF amplitudes is first carried out for these locations. For each station, the simulated amplitude $A_{sim}$ and the observed amplitude $A_{obs}$ are plotted together with the corresponding sunrise and sunset timings over the VTX transmitter and the respective receiving stations. For clarity of presentation, the results for MLD and SLK are shown in Fig. 7.5, while those for PUN and KHK are presented in Fig. 7.6.

It is noteworthy that the simulated amplitudes, $A_{sim}$, show very good agreement with the observed amplitudes, $A_{obs}$, throughout most of the daytime interval, except during the sunrise and sunset terminator periods. This discrepancy arises from the segmentation-based approach used in the model, where the VLF signal propagation is simulated using the computed $N_e$ profiles along different segments of the propagation path. When both the Tx and Rx locations experience daytime conditions simultaneously, the computation proceeds without difficulty. However, propagation paths that include partially illuminated segments, where some portions remain in nighttime conditions, are more challenging to represent accurately within the present modeling framework. This limitation occurs because the model does not compute $N_e$ when the solar zenith angle ($\chi$) becomes greater than or equal to $90^\circ$. Consequently, for those segments where $\chi \geq 90^\circ$, the corresponding $h'$ and $\beta$ values are approximated by replacing them with the nearest available computed values. This approximation introduces some degree of error during the terminator periods. Nevertheless, the overall agreement between $A_{sim}$ and $A_{obs}$ during the fully illuminated daytime interval is highly satisfactory.

Since the stations MLD and SLK are located at nearly similar longitudes, their VLF amplitude response patterns are also very similar, and the absolute amplitude values do not differ significantly between the two locations. However, a clear annual pattern is evident in both cases. In particular, from local sunrise to local midday, the VLF signal amplitude changes by approximately 10 dB in both seasons.

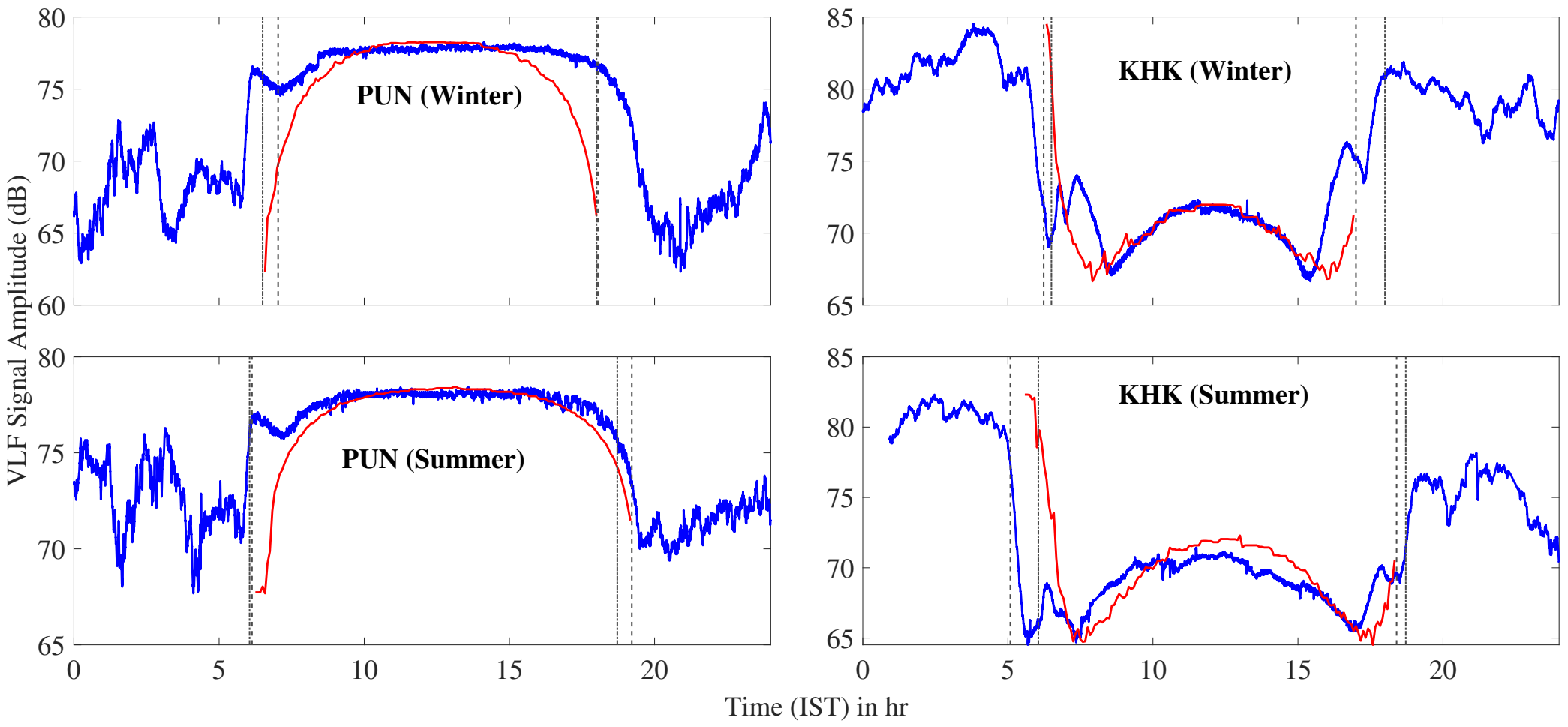

Figure 7.6: Diurnal Profiles of simulated and observed VLF signal amplitudes ($A_{sim}$ & $A_{obs}$, in red and blue lines respectively) in common VLF receiving stations of summer and winter campaigns (PUN and KHK) with sunrise and sunset times over VTX transmitter (dense dotted lines) and respective receivers (less-dense dotted lines) (adopted from Chakraborty et al. (2026c)).

In contrast to MLD and SLK, the stations PUN and KHK are separated significantly in longitude relative to the VTX transmitter. PUN lies to the west of VTX, whereas KHK is located to the east. Consequently, a clear east-west asymmetry in the VLF signal response is observed in both seasons, as evident in the corresponding figures. The diurnal signal pattern over PUN differs markedly from that over KHK. In particular, the VLF amplitude profile at PUN exhibits a more “square-like” shape, characterized by relatively sharp transitions near the sunrise and sunset terminators and an almost constant daytime amplitude, varying only within a narrow range of about 2-3 dB.

In contrast, the VLF amplitude profile over KHK displays a more oval-shaped diurnal variation, with a gradual increase in amplitude from sunrise toward local midday, followed by a similarly smooth decay toward sunset. Also the total change in amplitude from sunrise to midday at KHK remains close to 10 dB, which is consistent with the behavior observed at the stations SLK and MLD. This similarity arises because these stations are not widely separated in longitude and therefore experience comparable solar illumination conditions.

Another noteworthy feature is observed at the PUN station during the winter campaign. In this case, the observed VLF signal does not exhibit a rapid decay immediately after the local sunset. Instead, the amplitude continues to decrease gradually for nearly one additional hour after sunset. However the $A_{sim}$ showed a rapid decay just after sunset. This discrepancy highlights the need for incorporating transitional ionospheric chemistry near the solar terminator in future versions of the autonomous framework.

### 7.5.2 VLF Signal Amplitude Profiles for Other Stations of Summer and Winter Campaigns

We now extend the analysis to those stations that are not common to both the summer and winter campaigns, but nevertheless provide valuable insight into the geographical variability of VLF signal propagation. The results for the winter campaign stations are presented in Fig. 7.7, while those for the summer campaign stations are shown in Fig. 7.8. As noted earlier, the winter campaign included a larger number of stations; consequently, six additional stations are analyzed for winter, whereas two additional stations are considered for the summer campaign.

For the winter campaign (Fig. 7.7), across most of these stations, a strong agreement between $A_{sim}$ and $A_{obs}$ is evident, indicating that the model performs well under a wide range of geographical conditions. However, the stations AGR and IMP exhibit noticeable discrepancies between $A_{sim}$ and $A_{obs}$, which are likely attributable to instrumental or data acquisition issues during the campaign. A noteworthy case is the BAN station, which is located close to the skip-zone region of the VTX transmitter. In this region, ground-wave propagation becomes more dominant compared to sky-wave components, leading to a distinct VLF amplitude response compared to other stations. Here the daytime VLF amplitude behaves differently from the common VLF amplitude behaviour. This characteristic behavior is reasonably well reproduced by the model, demonstrating its capability to capture such propagation-specific effects. This station along with the response of KHK stations during winter campaign are specially analyzed in Chakraborty et al. (2026b).

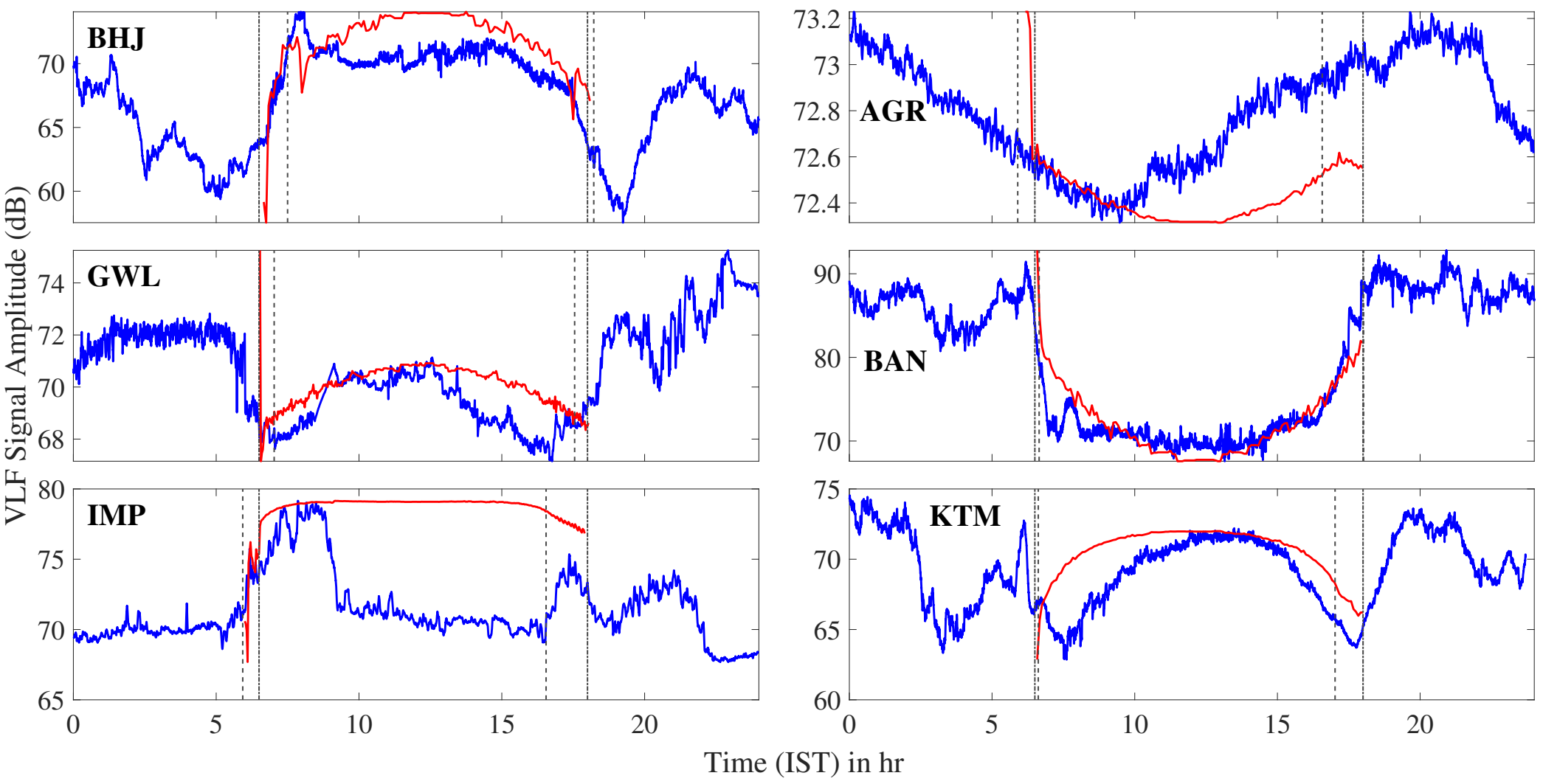

Figure 7.7: Diurnal Profiles of simulated and observed VLF signal amplitudes ($A_{sim}$ & $A_{obs}$, in red and blue lines respectively) in other VLF receiving stations (BHJ, AGR, GWL, BAN, IMP and KTM) of winter campaigns with sunrise and sunset times over VTX transmitter (dense dotted lines) and respective receivers (less-dense dotted lines) (adopted from Chakraborty et al. (2026c)).

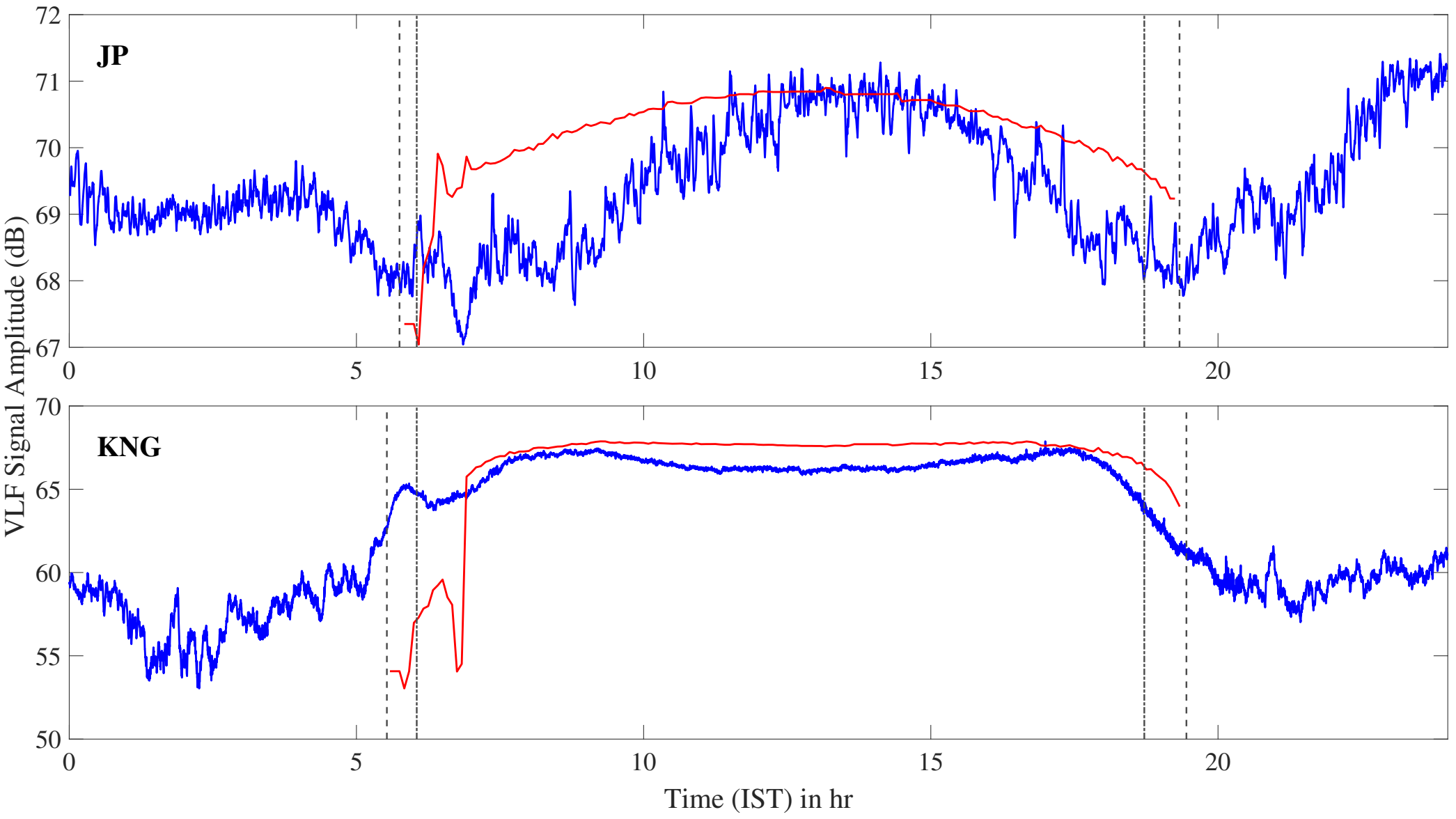

Figure 7.8: Diurnal Profiles of simulated and observed VLF signal amplitudes ($A_{sim}$ & $A_{obs}$, in red and blue lines respectively) in other VLF receiving stations (JP and KNG) of summer campaigns with sunrise and sunset times over VTX transmitter (dense dotted lines) and respective receivers (less-dense dotted lines) (adopted from Chakraborty et al. (2026c)).

For the summer campaign (Fig. 7.8), the remaining two stations, JP and KNG, also show good agreement between $A_{sim}$ and $A_{obs}$. In particular, the model successfully reproduces the sunrise terminator effects with satisfactory accuracy.

It is important to emphasize that the geographical asymmetries in VLF signal behavior reported by Chakrabarti et al. (2012) are effectively captured by the present modeling framework. Furthermore, the model successfully reproduces the observed annual variations and east-west asymmetries associated with different propagation paths, thereby demonstrating its robustness in simulating VLF signal responses under diverse ionospheric and geographical conditions.

# 8. Conclusion and Possible Future Scopes

The work carried out in this study focuses on understanding the dynamical behavior of the D-region ionosphere under varying solar and geophysical conditions through a electron continuity-based modeling and observational approach. Building upon the results obtained in the preceding chapters, this chapter summarizes the major scientific contributions of the thesis and discusses their broader implications in the context of ionospheric physics and radio wave propagation. Finally, possible extensions of the present work are identified, highlighting areas where further investigation can enhance our understanding of lower ionospheric processes.

## 8.1 Summary and Conclusion

This thesis presents a comprehensive investigation of the D-region ionosphere through a progressively developed, physics-based numerical modeling framework rooted in the solution of the D-region Electron Continuity Equation (ECE). The study begins with the analysis of solar flare-induced ionization, where solar X-ray radiation acts as the dominant ionizing source. By incorporating solar zenith angle ($\chi$) effects, the electron density ($N_e$) profiles were computed across different latitudes and annual conditions (Chakraborty and Basak 2020).

A key outcome of this work is the estimation of the time delay between the peak of solar X-ray flux and the corresponding peak in electron density, defined as the lower ionospheric D-region electron density response time delay (EDRTD) ($\Delta t$). We examine the annual behavior of $\Delta t$ for different classes of solar flares by considering a hypothetical scenario in which identical flares occur throughout the year. This analysis provides important insights into the role of $\chi$ and slant radiation effects on D-region dynamics (Chakraborty and Basak 2020).

Further, we carry out a statistical study involving 455 solar flares from different classes, selected over a multi-year period, to investigate the relationship between $\Delta t$ and the peak X-ray flux ($\phi_{xr,\text{max}}$). While earlier studies reported a negative correlation between similar parameters using limited datasets [1], the present analysis demonstrates that the relationship exhibits a dispersed negative gradient

[1] Basak and Chakrabarti (2013) analyzed the time delay in VLF signal amplitude profile for 20 solar flares

rather than a sharply defined trend. This behavior was found to be consistent across different latitudes, with variations in the slope and root-mean-square spread of $\Delta t$ values (Chakraborty et al. 2022a).

Initially, we restrict all analyses to a fixed altitude of $h = 74\,\mathrm{km}$. This limitation was subsequently overcome by extending the electron continuity-based model to include altitude-dependent profiles. We then investigate the behavior of $N_e$ and $\Delta t$ over the D-region altitude range of 60-80 km for different classes of solar flares. A notable finding was the non-monotonic variation of $\Delta t$ with altitude, showing an increase up to approximately 74-75 km followed by a decrease toward higher altitudes. We explain this behavior within the framework of ionization and recombination processes governing the D-region (Chakraborty et al. 2022b).

We further extend the study to examine the long-term influence of the 11-year solar cycle on the D-region ionosphere by considering Solar Cycle 24 (2008-2019). For the first time within this modeling framework, we incorporate the effects of solar EUV radiation. In the absence of solar flares, we find that EUV radiation, particularly the Lyman-$\alpha$ component, acts as the dominant ionizing source. Using Chapman-type ionization calculations, we obtain the temporal evolution of $N_e$ over the solar cycle. We identify a distinct dual-peak structure in the D-region electron density during the solar maximum phase (2012-2014), consistent with the well-known ‘Gnevyshev gap’ (Gnevyshev 1963) observed in solar activity indices (such as sun spot number). We further verify this feature through comparison with IRI-model outputs. To the best of our knowledge, this is the first report of such a dual-peak behavior in D-region electron density. We subsequently extend the modeling framework to include altitude-dependent annual and solar-cycle effects, where $h \approx 75\,\mathrm{km}$ consistently emerges as a critical altitude at which significant changes in ionospheric behavior are observed (Chakraborty et al. 2024).

Building upon the ionospheric modeling results, we introduce sub-ionospheric VLF radio signal propagation as an independent validation tool. We develop an integrated autonomous model by coupling the electron continuity-based electron density computation, log-linear extraction of Wait’s ionospheric parameters (Chowdhury et al. 2021a), and the LWPC propagation model (Ferguson and Snyder 1998). This framework enables us to simulate VLF signal amplitudes using only solar radiation inputs, without relying on observational tuning. The model was validated using three C-class solar flares observed over three distinct propagation paths (VTX-IERCOO, GQD-NTZ, and NSY-NTZ). In most cases, the simulated VLF amplitudes show very good agreement with observations. However, we observe certain discrepancies for specific cases, particularly over the NSY-NTZ path, where prolonged decay phases and negative amplitude perturbations cannot be fully reproduced. We attribute these differences to complex propagation effects and limitations of the present modeling assumptions (Chakraborty et al. 2026a).

Finally, we apply the autonomous modeling framework to simulate quiet-day-time VLF signal behavior by incorporating EUV ionization along with X-ray. The model successfully reproduces the diurnal VLF amplitude variations across multiple receiver locations over India from the ICSP multi-station VLF campaigns (2008-2009). We find that the model captures annual variations, east-west asymmetries, and propagation characteristics near skip-zone regions with a high degree of accuracy (Chakraborty et al. 2026c).

In summary, this thesis presents the development of a unified, physics-based modeling framework for the D-region ionosphere, starting from first-principles ionospheric science and extending to observable VLF signal propagation. The work bridges several gaps in the understanding of lower ionospheric dynamics under both disturbed and quiet solar conditions, and demonstrates the capability of an autonomous model to reliably simulate complex ionospheric phenomena.

## 8.2 Future Scope

The present work establishes a comprehensive electron continuity-based modeling framework for investigating D-region ionospheric dynamics and associated VLF signal responses. Nevertheless, several avenues remain open for further development and extension of the model, which are outlined below.

One important direction involves bridging the relationship between the time delay in peak electron density and the corresponding delay in VLF signal response during solar flare events. Although both delays originate from the ionospheric response to sudden solar energy deposition, their magnitudes and behaviors are not identical. To address this, future work will focus on developing an artificial intelligence (AI)-based framework capable of establishing a quantitative relationship between $N_e$-based and VLF-based response delays.

Another promising extension arises from the solar cycle analysis presented in this thesis. The identification of a dual-peak structure in D-region electron density during the solar maximum phase suggests that similar signatures may also be present in long-term VLF signal amplitudes. Therefore, future efforts will aim to investigate the variation of VLF signal characteristics over an entire 11-year solar cycle to examine whether such dual-peak behavior is reflected in VLF observations.

The integrated autonomous model developed in this work has demonstrated its capability to simulate VLF signal amplitudes under both solar flare and quiet-time conditions. A natural extension of this framework is to investigate VLF signal responses during solar eclipse events, where rapid and localized changes in solar radiation provide a unique opportunity to study transient ionospheric behavior. In addition, the current model is limited to daytime conditions; incorporating nighttime ionospheric processes will significantly enhance its applicability and completeness.

Although the ECE formulation used in this study is specifically tailored for the D-region ionosphere, it can, in principle, be extended to higher ionospheric layers such as the E and F-regions with appropriate modifications in chemical and physical parameters. Such an extension would enable the development of a unified modeling framework capable of investigating the entire ionospheric column.

There also exist certain limitations in the present model that warrant further investigation. These include the inability to accurately reproduce negative VLF amplitude perturbations, extended post-flare decay phases, and the complex ionospheric behavior during sunrise and sunset terminator conditions. Addressing these challenges will be essential for improving the physical realism and predictive capability of the model.

Finally, the current work focuses primarily on the simulation of VLF signal amplitudes. A valuable extension would be to incorporate the phase response of VLF signals within the same autonomous modeling framework. Simultaneous modeling of both amplitude and phase variations would provide a more complete understanding of sub-ionospheric VLF propagation and its sensitivity to ionospheric conditions.

Overall, these future directions aim to enhance the scope, accuracy, and applicability of the electron continuity-based modeling framework, paving the way for a more comprehensive understanding of ionospheric dynamics and radio wave propagation.